\documentclass[11pt,letterpaper]{article}

\usepackage[letterpaper,margin=1in]{geometry}
\usepackage{lmodern}
\usepackage{amsmath,amssymb,amsthm,mathtools}
\usepackage{booktabs,tabularx,array}
\usepackage{caption,subcaption}
\usepackage{xcolor}
\usepackage{tikz}
\usepackage{pgfplots}
\pgfplotsset{compat=1.18}
\usepackage{fancyhdr}
\usepackage{microtype}
\usepackage{cite}
\usepackage{hyperref}

\definecolor{primary}{RGB}{24,68,118}
\definecolor{accent}{RGB}{150,62,36}
\definecolor{shadecolor}{RGB}{226,238,248}
\definecolor{shadewarm}{RGB}{248,233,225}

\hypersetup{
  colorlinks=true,
  linkcolor=primary,
  citecolor=primary,
  urlcolor=primary,
  pdftitle={Thirty Conjectures in Boolean Function Analysis},
  pdfauthor={Vu Khac Ky and Anh Dang}
}

\theoremstyle{plain}
\newtheorem{conjecture}{Conjecture}
\newtheorem{theorem}{Theorem}
\newtheorem{proposition}{Proposition}

\theoremstyle{remark}

\newcommand{\E}{\mathbb{E}}
\newcommand{\Prob}{\mathbb{P}}
\newcommand{\R}{\mathbb{R}}
\newcommand{\Z}{\mathbb{Z}}
\newcommand{\F}{\mathbb{F}}
\newcommand{\1}{\mathbf{1}}
\newcommand{\sgn}{\operatorname{sgn}}
\newcommand{\dist}{\operatorname{dist}}
\newcommand{\supp}{\operatorname{supp}}
\newcommand{\Pois}{\operatorname{Pois}}
\newcommand{\dimH}{\dim_{\mathrm{H}}}
\newcommand{\Acoef}{\mathsf{A}}
\newcommand{\Bcoef}{\mathsf{B}}
\newcommand{\Ccoef}{\mathsf{C}}
\newcommand{\Dcoef}{\mathsf{D}}

\title{\bfseries\Large Thirty Conjectures in Boolean Function Analysis}
\author{%
  Vu Khac Ky\thanks{Vu Khac Ky is with FPT University, Hanoi, Vietnam (e-mail: \texttt{kyvk2@fe.edu.vn}).}
  \and
  Anh Dang\thanks{Anh Dang is an independent researcher (e-mail: \texttt{dnhatanh@gmail.com}).}
}
\date{}

\begin{document}
\maketitle
\thispagestyle{plain}

\begin{abstract}
When a binary label of independent fair bits is observed through a binary symmetric channel, its predictability depends on the posterior moments of the label given the noisy string. We formulate thirty conjectures on one-sided and symmetric posterior moments and related extremal problems on the Boolean cube, supported by partial theorems, asymptotic reductions, and certified numerical checks.

Our investigation centers on four themes. First, we propose a single convex inequality for the first-level Fourier coefficients that would determine sharp bounds across all odd majorities, together with quantitative stability estimates for recovering an odd majority. Second, we study cumulative Fourier weights at periodic densities and balanced posterior moments; at order $94$, we prove that the optimal majority size undergoes infinitely many transitions as the channel correlation varies, while leaving open whether these transitions persist among all balanced Boolean functions. Third, in the rare-event limit where the event probability and noise rate vanish together, we ask whether a single coordinate bias always optimizes the limiting moment; we prove this at order two with a complete characterization of equality, and we show that a half-order Gaussian tail comparison at all cutoffs implies Gaussian optimality at every smaller positive order. Finally, we formulate extremal conjectures for balanced multi-cell partitions and for one-bit Tsallis information with an arbitrary prior.
\end{abstract}


%======================================================================
\section{Introduction}
\label{sec:intro}
%======================================================================

Let $X$ be uniformly distributed on the discrete hypercube $\{-1,1\}^n$. A sender assigns a binary label $f(X) \in \{0,1\}$ to $X$, and a receiver observes a noisy copy $Y$ obtained by flipping each coordinate of $X$ independently with probability $\varepsilon = (1-\rho)/2$, where $\rho \in [0,1]$ is the channel correlation. Given a prescribed mean $p = \Prob(f(X)=1)$, we seek to understand which Boolean labelings are most predictable from the noisy observation $Y$.

How predictable $f(X)$ is depends on how we evaluate the posterior probability $Z_f = \Prob(f(X)=1 \mid Y) = (T_\rho f)(Y)$, where $(T_\rho f)(y) = \E[f(X) \mid Y=y]$ is the standard noise operator on the cube. Different choices of convex functionals of $Z_f$ recover central quantities in information theory and discrete Fourier analysis. For instance, when $p > 0$, the likelihood ratio between the channel output distribution conditional on $f(X)=1$ and the unconditional output distribution is $Z_f / p$. Consequently, the Hellinger affinity between these two laws equals $\E[\sqrt{Z_f}]/\sqrt{p}$, so minimizing $\E[\sqrt{Z_f}]$ is equivalent to maximizing the R\'enyi divergence of order $1/2$ between them~\cite{vanErvenHarremoes2014}. A criterion that treats both labels symmetrically involves $\E[\sqrt{Z_f} + \sqrt{1-Z_f}]$, and a crucial theme of this paper is that controlling the sum does not control the two one-sided terms separately, because a loss on one label can be offset by a gain on the other.

\subsection{Posterior Moments and Information-Theoretic Context}

A complementary interpretation arises in non-interactive correlation distillation, where $k$ receivers observe independent noisy copies of a common uniform input $X$. Conditional on $X$, the probability that all $k$ receivers agree on label one is the $k$-th power of the noise average of $f$; by exchangeability of $X$ and $Y$, the unconditional probability of unanimous one-agreement is $\E[Z_f^k]$. Including unanimous zero-agreement gives the agreement probability studied by Mossel and O'Donnell~\cite{MosselODonnell2005}. More generally, Li and M\'edard~\cite{LiMedard2021} introduced posterior moments of arbitrary real order at a fixed mean, and Yu~\cite{Yu2023,Yu2026Local} placed these problems within the broader framework of convex functionals of the noise average.

To unify maximization problems across all positive orders $q > 0$, we define the convex test function
\[
  P_q(z) =
  \begin{cases}
    -z^q, & 0 < q < 1, \\
    z \log z, & q = 1, \\
    z^q, & q > 1,
  \end{cases}
\]
with all logarithms natural unless a base is specified and $0 \log 0 = 0$. For a mixing weight $\theta \in [0,1]$ and prescribed mean $p \in (0,1)$, our central extremal problem is
\begin{equation}
  \label{eq:main_obj}
  \sup_{\E f = p} \, \E\bigl[\theta P_q(Z_f) + (1-\theta) P_q(1 - Z_f)\bigr].
\end{equation}
Setting $\theta = 1$, $\theta = 1/2$, and $\theta = 0$ yields the asymmetric (label-one), symmetric, and complementary (label-zero) objectives, respectively. At $q = 1$, where $P_1$ is obtained by differentiating $z^q$ at $q=1$, twice the symmetric objective equals the negative conditional entropy of the label; for fixed $p$, maximizing~\eqref{eq:main_obj} is therefore equivalent to maximizing the Shannon mutual information $I(f(X); Y)$.

Courtade and Kumar~\cite{CourtadeKumar2014} conjectured that a dictator (a single input bit) maximizes $I(f(X);Y)$ even when the prior mean $p$ is unrestricted. Samorodnitsky~\cite{Samorodnitsky2015} established this conjecture in the high-noise regime, and three recent preprints give proofs for all crossover probabilities~\cite{KyTran2026,ChenEtAl2026CK,MahdavifarBeirami2026}. For balanced functions ($p = 1/2$), Barnes and \"Ozg\"ur~\cite{BarnesOzgur2020} connected the Shannon comparison to symmetric moment inequalities; Javanmard, Mirrokni, and Woodruff~\cite{JavanmardEtAl2026} established the symmetric comparison for $1/2 \le q \le 9$; and Chen, Watanabe, and Yu~\cite{ChenWatanabeYu2026} gave an independent proof at $q = 1/2$. For the asymmetric one-label objective, companion preprints of the first author establish half order~\cite[Th.~1.1]{Ky2026Half} and all orders $1 < q \le q_*\approx 9.86135$~\cite[Th.~1.2]{Ky2026Higher}, where $q_*$ is the sharp critical order for dictator optimality. We invoke these bounds only where explicitly noted.

\subsection{The First Fourier Level and Its Geometry}

Throughout the paper we also permit fractional relaxations $0 \le f \le 1$, where $f(x)$ represents the conditional probability of label one given $X = x$. On the countable cube $\{-1,1\}^{\mathbb{N}}$, coordinates are independent uniform signs and all functions are assumed measurable; we freely identify a function of a uniform input with the corresponding random variable. A \emph{balanced indicator} has mean $1/2$, and a \emph{balanced sign} $g : \{-1,1\}^n \to \{-1,1\}$ has mean zero.

For any finite subset $S$ of coordinates, the Fourier coefficient and the degree-$j$ Fourier weight of $f$ are
\[
  \widehat{f}(S) = \E\!\left[f(X)\prod_{i\in S} X_i\right], \qquad W_j(f) = \sum_{|S|=j} \widehat{f}(S)^2,
\]
and we write $W_{\le d}(f) = \sum_{j=0}^d W_j(f)$ for the cumulative weight through degree $d$. Because the noise operator acts diagonally in the Fourier basis by multiplying $\widehat{f}(S)$ by $\rho^{|S|}$~\cite{ODonnell2014}, the quadratic posterior moment expands as
\begin{equation}
  \label{eq:quad_expansion}
  \E[Z_f^2] = p^2 + \rho^2 W_1(f) + \sum_{j \ge 2} \rho^{2j} W_j(f).
\end{equation}
The level-one weight $W_1(f)$ governs the leading response of the quadratic moment as the noisy observation becomes informative. It also carries a direct geometric meaning: for an indicator $f = \1_A$ of measure $p > 0$, the centroid of $A$ in $\R^n$ has squared Euclidean norm $W_1(f)/p^2$, so the expected Hamming distance between two independent uniform points of $A$ is
\[
  \frac{n}{2} - \frac{W_1(f)}{2p^2}.
\]
This identity links linear programming bounds on average code distance~\cite{YuTan2019} to the level-one Fourier weight problem~\cite{Yu2026AvgDist,FangHuang2026}. However, the scalar norm $W_1(f)$ alone does not record how the centroid is distributed across coordinates—whether it concentrates on a few bits or spreads nearly uniformly over many—a distinction that drives several of our conjectures.

\subsection{Themes, Notation, and Organization}

Three overarching questions connect the thirty conjectures in this paper:
\begin{enumerate}
  \item \emph{First-level geometry and periodic densities:} Can a single convex constraint on the first Fourier vector characterize odd majorities and yield quantitative recovery? And at prescribed densities, when do lexicographic segments maximize all cumulative Fourier weights simultaneously?
  \item \emph{Transitions in balanced functions:} How does the extremal function change as the moment order $q$ and correlation $\rho$ vary, and can the optimal number of coordinates diverge through infinitely many transitions at a fixed order such as $q = 94$?
  \item \emph{Rare-event limits and multi-cell extensions:} When the event probability $a \downarrow 0$ while $\varepsilon \log(1/a)$ remains of order one, does mixing distinct coordinate biases strictly worsen the limiting moment, and how do Gaussian comparisons govern both Boolean halfspace boundaries and balanced partitions?
\end{enumerate}

We group the thirty conjectures into four thematic sections (Sections~\ref{sec:level1}--\ref{sec:partitions}), presenting each cluster of conjectures together with its partial theorems, asymptotic reductions, and numerical certificates. Table~\ref{tab:roadmap} summarizes this organization. Throughout the paper, $\rho \in [0,1]$ denotes the channel correlation, $\varepsilon = (1-\rho)/2 \in [0,1/2]$ denotes the bit-flip probability, $p \in (0,1)$ denotes a fixed density (while $a = \Prob(A) \downarrow 0$ denotes a vanishing rare-event probability), and $\Phi$ denotes the standard normal distribution function of $G \sim \mathcal{N}(0,1)$. Short proofs appear in Appendices~\ref{app:chow}--\ref{app:partitions}; longer analytical arguments and computer-assisted certificates are collected in the companion technical supplement (available with the arXiv ancillary material; Parts~I--VI). The provisional argument in Supplement~Y is not used elsewhere.

\begin{table}[!t]
  \centering
  \caption{Thematic roadmap of the thirty conjectures and their supporting results.}
  \label{tab:roadmap}
  \small
  \setlength{\tabcolsep}{4pt}
  \begin{tabularx}{\linewidth}{@{}cl>{\raggedright\arraybackslash}Xl@{}}
    \toprule
    \textbf{Conjectures} & \textbf{Section} & \textbf{Topic} & \textbf{Supporting Results} \\
    \midrule
    1--3   & \ref{sec:chow}        & First Fourier vector \& Chow recovery          & Prop.~\ref{prop:polygonal}, Supp.~A--B, III \\
    4--6   & \ref{sec:periodic}    & Periodic densities \& cumulative weights       & Thms.~\ref{thm:periodic}--\ref{thm:binomial}, Prop.~\ref{prop:finite_red}, Table~\ref{tab:halforder} \\
    7--9   & \ref{sec:perturb}     & Density perturbations \& infinite directions   & Supp.~K--N \\
    10--12 & \ref{sec:binary}      & Binary expansions \& moment selection          & Thms.~\ref{thm:hausdorff}--\ref{thm:F_changes}, Supp.~N--O \\
    \addlinespace[3pt]
    13--14 & \ref{sec:balanced}    & Balanced envelope \& cubic asymmetry           & Props.~\ref{prop:three_bits}--\ref{prop:across_orders}, Thm.~\ref{thm:small_noise_asym}, Fig.~\ref{fig:crossings}(a) \\
    15--17 & \ref{sec:maj94}       & Majority transitions at order $94$             & Supp.~V \\
    \addlinespace[3pt]
    18--19 & \ref{sec:centroid}    & Rare-event centroid \& multi-time return       & Thm.~\ref{thm:joint_opt}, Supp.~P--S, X \\
    20--21 & \ref{sec:endpoints}   & Entropy profiles \& endpoints       & Supp.~IV \\
    22--23 & \ref{sec:single_bias} & Single bias \& transition near $q=2$ & Prop.~\ref{prop:order2}, Thm.~\ref{thm:near_two}, Table~\ref{tab:transitions} \\
    24--25 & \ref{sec:skellam}     & Skellam comparison \& sharp dispersion         & Prop.~\ref{prop:disp_const}, Supp.~U \\
    26--27 & \ref{sec:gaussian}    & Gaussian cutoffs \& halfspaces       & Prop.~\ref{prop:transfer}, Supp.~V--VI, W \\
    \addlinespace[3pt]
    28--29 & \ref{sec:bal_part}    & Balanced partitions \& Gaussian simplex        & Supp.~VI.2 \\
    30     & \ref{sec:tsallis}     & Tsallis information (arbitrary prior)  & Prop.~\ref{prop:entropy_comp}, Thm.~\ref{thm:weak_corr}, Fig.~\ref{fig:crossings}(b) \\
    \bottomrule
  \end{tabularx}
\end{table}

%======================================================================
\section{First-Level Fourier Geometry and Periodic Densities}
\label{sec:level1}
%======================================================================

We begin with problems governed primarily by the first Fourier level and its extensions to higher-degree weights. Sections~\ref{sec:chow}--\ref{sec:binary} progress from convex inequalities on the singleton Fourier vector to cumulative weights at periodic densities, local perturbations of the optimal level-one weight, and the arithmetic structure of binary expansions.

\subsection{The First Fourier Vector and Recovery of an Odd Majority}
\label{sec:chow}

By Chow's theorem, a Boolean threshold function is uniquely determined by its mean and first-level Fourier coefficients~\cite{Chow1961}, and quantitative Chow reconstruction asks how accurately a threshold function can be recovered from approximate coefficients~\cite{DeEtAl2014}. Here we consider a complementary extremal question: if a single convex functional of the first-level Fourier vector nearly attains its maximum, must the underlying function be close to an odd majority?

For a bounded function $g : \{-1,1\}^n \to [-1,1]$, let $a_i = |\E[X_i g(X)]|$ denote its absolute singleton coefficients, and call $a = (a_i)_{i=1}^n$ its \emph{first Fourier vector}. An \emph{odd majority} is the sign of a sum of $j$ distinct signed coordinates with $j$ odd. Each active coordinate of such a majority has singleton coefficient
\[
  b_j = 2^{1-j}\binom{j-1}{(j-1)/2},
\]
which equals the probability that the remaining $j-1$ signs tie. To place every odd majority on the same level set of an additive functional $\sum_{i=1}^n P(a_i)$, we set $P(0) = 0$ and $P(b_j) = 1/j$ for all odd $j \ge 1$, and define $P$ on $[0,1]$ by linear interpolation between successive knots. Because $P$ is the largest convex interpolant through these values, the conjectured bound on $\sum_i P(a_i)$ would control every nondecreasing convex test $\Psi$ on $[0,1]$ with $\Psi(0) = 0$: between consecutive knots, convexity bounds $\Psi$ by its chord, yielding the sharp comparison with odd majorities below.

\begin{conjecture}[Odd majorities]
  \label{conj:1}
  In every finite dimension $n$, every function $g : \{-1,1\}^n \to [-1,1]$ satisfies
  \[
    \sum_{i=1}^n P(a_i) \le 1,
  \]
  with equality if and only if $g$ is an odd majority.
\end{conjecture}

As shown in Proposition~\ref{prop:polygonal} below, the inequality in Conjecture~\ref{conj:1} is equivalent to the family of sharp convex bounds
\begin{equation}
  \label{eq:convex_tests}
  \sup_{n,\, |g|\le 1} \sum_{i=1}^n \Psi(a_i) = \sup_{j\text{ odd}} j \Psi(b_j)
\end{equation}
for every nondecreasing convex $\Psi$ on $[0,1]$ with $\Psi(0)=0$. For example, the threshold tests $\Psi(x) = (x-t)_+$ measure the total excess of singleton coefficients above $t$ and can distinguish vectors of equal $\ell_2$ norm; comparing all such tests for two fixed vectors defines weak majorization~\cite{MarshallOlkinArnold2011}, although the maximizing odd majority in~\eqref{eq:convex_tests} may depend on $\Psi$.

To quantify stability near equality, we introduce two complementary measures of proximity to an odd majority: one compares the \emph{direction} of $a$ with a flat vector on an odd support, while the other compares the \emph{functions} themselves. Define the polygonal deficit and the function distance by
\[
  D = 1 - \sum_{i=1}^n P(a_i), \qquad d = \frac{1}{2}\min_{M} \E|g - M|,
\]
where $M$ ranges over all odd majorities (so $d$ is the minimum disagreement probability when $g$ is sign-valued). For $C = \|a\|_2 > 0$, set $v = a/C$ and define
\[
  A = \sum_{i=1}^n v_i^4, \qquad L = \max_{j\text{ odd}} \frac{1}{j}\left(\sum_{i=1}^j v_i^{\downarrow}\right)^2,
\]
where $v^{\downarrow}$ is the nonincreasing rearrangement of $v$ padded with zeros; set $A = L = 0$ if $C = 0$. Geometrically, $L$ is the largest squared cosine between $v$ and a unit vector constant on an odd support, while, for $C>0$, $1/A$ measures the effective number of active coordinates (equaling $j$ for a flat vector on $j$ coordinates).

\begin{conjecture}[Direction of the first Fourier vector]
  \label{conj:2}
  For every $|g| \le 1$ in finite dimension,
  \begin{equation}
    \label{eq:chow_dir}
    D \ge \frac{A}{3}\,\frac{1 - L}{1 + (113/120)L}.
  \end{equation}
\end{conjecture}

\begin{conjecture}[Recovery of a majority]
  \label{conj:3}
  Under the same assumptions,
  \begin{equation}
    \label{eq:chow_rec}
    D \ge \frac{4}{3} A d^2.
  \end{equation}
\end{conjecture}

Either~\eqref{eq:chow_dir} or~\eqref{eq:chow_rec} implies Conjecture~\ref{conj:1} together with its equality cases. In particular,~\eqref{eq:chow_rec} yields $d \le \sqrt{3D/(4A)}$ whenever $A > 0$, which along sequences of increasing dimension distinguishes the quantitative recovery regime $D = o(A)$ from the weaker condition $D \to 0$.

\paragraph{Partial Results and Evidence.}
We first record the structural consequences of Conjecture~\ref{conj:1}, proved in Appendix~\ref{app:chow}.

\begin{proposition}[Consequences of the polygonal inequality]
  \label{prop:polygonal}
  Either Conjecture~\ref{conj:2} or Conjecture~\ref{conj:3} implies Conjecture~\ref{conj:1}. The inequality in Conjecture~\ref{conj:1} is equivalent to~\eqref{eq:convex_tests} for every nondecreasing convex $\Psi$ on $[0,1]$ with $\Psi(0)=0$. Moreover, it implies
  \[
    P(|\E g|) + \sum_{i=1}^n P(a_i) \le 1,
  \]
  and consequently, if $0 < t \le 1$ and $\max_i a_i \le t$, then
  \[
    W_1(g) \le \bigl(1 - P(|\E g|)\bigr)\frac{t^2}{P(t)},
  \]
  which is sharp at mean zero and $t = b_j$.
\end{proposition}

The final bound links a constraint on the full singleton vector back to the initial quadratic response in~\eqref{eq:quad_expansion}. Whereas the classical Friedgut--Kalai--Naor theorem~\cite{FriedgutKalaiNaor2002} characterizes Boolean functions whose Fourier weight concentrates on degrees zero and one, here an odd majority on many signs has $W_1 = j b_j^2 \to 2/\pi$ yet remains an exact equality case of the bound.

Three lines of evidence support Conjectures~\ref{conj:1}--\ref{conj:3}:
\begin{itemize}
  \item \emph{Smooth interpolation between the knots:} Interpolating $b_j$ smoothly in the reciprocal of the support size via
  \[
    B(u) = \frac{\Gamma(1/(2u))}{\sqrt{\pi}\,\Gamma((1/u+1)/2)} \quad (0 < u \le 1), \qquad B(0) = 0,
  \]
  yields the smooth inequality $\sum_i B^{-1}(a_i) \le 1$ with equality precisely for odd majorities (Supplement~II.17). Because $B(1/j) = b_j$ at odd integers, proving Conjecture~\ref{conj:1} reduces to paying for the excess of the chords of $P$ over $B^{-1}$. This excess is controlled analytically both when $\max_i a_i$ is sufficiently small, via the arithmetic of the approximating halfspace (Supplement~III.1.3), and when $\max_i a_i \ge 1/2$, via an interval argument (Supplement~III.10.1), including equality cases. Relatedly, Yu~\cite{Yu2026Khintchine} studies the first absolute moment of a Rademacher sum under a bound on its largest coefficient, which serves as the support function of the feasible set of first Fourier vectors (Appendix~\ref{app:chow}).
  \item \emph{Finite dimensions and a Gaussian component:} A computer-assisted argument in Supplement~B establishes both~\eqref{eq:chow_dir} and~\eqref{eq:chow_rec} for all $1 \le n \le 24$ and all $|g| \le 1$, covering the full continuum of feasible vectors. Separate integer programs in Supplement~A verify both bounds on odd parts of signs through dimension five and on $592{,}703$ partitions of odd total weight at most $49$. Furthermore, for a uniform sign $X_0$ independent of $G \sim \mathcal{N}(0,1)$, setting $|h(X_0,G)| \le 1$, $x = |\E[X_0 h]|$, $z = |\E[G h]|$, and $u = x^2/(x^2+z^2)$ (with $0/0=0$), Supplement~A proves the exact mixed comparison
  \[
    1 - P(x) - \frac{\pi}{2} z^2 \ge \frac{u^2(1-u)}{3\bigl(1 + (113/120)u\bigr)},
  \]
  with equality only for $\pm X_0$ and $\pm\sgn G$ up to null sets; the quadratic term reflects $P(t)/t^2 \to \pi/2$ as $t \downarrow 0$.
  \item \emph{Sharpness and small-coefficient asymptotics:} Examples in Supplement~A show that the leading constant $1/3$ in~\eqref{eq:chow_dir} cannot be increased for any fixed nonnegative coefficient of $L$ in the denominator, that $113/120$ cannot be reduced when $1/3$ is fixed, and that $4/3$ cannot be increased in~\eqref{eq:chow_rec}. No universal $c > 0$ gives $D \ge c A d^s$ for $0 < s < 2$, and even for balanced signs the candidate $D \ge (A/3)\sin^2(\pi d)$ can fail. When every coefficient is small, a Gaussian approximation alone overlooks the parity of integer weights; retaining this arithmetic information via a signed error expansion (Supplement~III.3--III.5) yields, for any sequence with $C > 0$, $\max_i a_i \to 0$, and no odd majority,
  \[
    \liminf \frac{3D}{A\max\{1-L,\,\sin^2(\pi d)\}} \ge 1,
  \]
  and, when $D = o(A)$, the sharper local bound
  \[
    \liminf \frac{D}{A\max\{2(1-L),\, 8\pi d^2\}} \ge 1.
  \]
  Both bounds are sharp along $\sgn(2X_0 + X_1 + \cdots + X_n)$ for odd $n$, whose support has even size even though its normalized Fourier vector approaches a flat vector.
\end{itemize}

%----------------------------------------------------------------------
\subsection{Cumulative Fourier Weights at Periodic Densities}
\label{sec:periodic}

In view of~\eqref{eq:quad_expansion}, maximizing the quadratic posterior moment $\E[Z_f^2]$ simultaneously at every correlation $\rho \in [0,1]$ would follow if a single event maximized every cumulative Fourier weight $W_{\le d}(f)$ simultaneously in $d \ge 1$. To test when lexicographic segments enjoy this universal property, identify $+1$ with the bit $0$ and read bits from most significant to least significant. Write $\ell_p$ for the indicator of the initial lexicographic segment of measure $p$ on the countable cube $\{-1,1\}^{\mathbb{N}}$. On $n$ signs, we preserve the mean $p$ exactly by allowing at most one fractional value: $\ell_{p,n}$ equals $1$ on the first $\lfloor 2^n p \rfloor$ vertices, equals the fractional part $\{2^n p\}$ on the next vertex, and vanishes thereafter.

The periodic densities $p_k = 1/(2^k+1)$ are distinguished by the self-similar relation $2^k p_k = 1 - p_k$: after fixing the first $k$ bits, the unique nonconstant restriction of $\ell_{p_k}$ has the complementary mean $1 - p_k$. Up to sign changes, we may therefore write
\[
  L_k = B_1\bigl(1 - B_2(1 - B_3(1 - \cdots))\bigr),
\]
where $B_i$ indicates that the $i$-th disjoint block of $k$ signs is all positive. Let $\mathcal{L}_k$ denote the orbit of $L_k$ under choices of distinct coordinates and sign flips, allowing unused coordinates.

\begin{conjecture}[Cumulative Fourier weights]
  \label{conj:4}
  For $1 \le k \le 4$, if $0 \le f \le 1$ and $\E f = p_k$, then
  \[
    W_{\le d}(f) \le W_{\le d}(L_k) \qquad \text{for every integer } d \ge 1.
  \]
\end{conjecture}

By summation by parts (Appendix~\ref{app:periodic}), Conjecture~\ref{conj:4} would optimize every nonnegative nonincreasing weighting of the Fourier levels, including $\E[Z_f^2]$ at every $\rho$. At density $p_1 = 1/3$, Parseval's identity translates the conjecture into the sharp lower bound $(2/9)3^{-d}$ on the squared $L^2$ approximation error of any mean-$1/3$ indicator by polynomials of degree at most $d$.

For general densities $p \in (0,1)$, the finite-dimensional comparison can fail near the top of the Fourier spectrum. Fixing an integer $r \ge 0$ and omitting the highest $r+1$ levels, let $A_r(N, p)$ count the dimensions $r < n \le N$ in which some $[0,1]$-valued function $f$ of mean $p$ satisfies $W_{\le n-1-r}(f) > W_{\le n-1-r}(\ell_{p,n})$.

\begin{conjecture}[Frequency of exceptional dimensions]
  \label{conj:5}
  For every fixed $r \ge 5$, there exists a constant $\kappa_r$ such that, for Lebesgue almost every $p \in (0,1)$,
  \[
    \lim_{N\to\infty} \frac{A_r(N,p)}{\log N} = \kappa_r.
  \]
  More specifically, we expect $\kappa_r = (r-3)(r-2)/256$, giving the exact logarithmic rate of exceptions even though their density among the first $N$ dimensions vanishes.
\end{conjecture}

Returning to $p = p_k$ ($1 \le k \le 4$), moving from the quadratic moment to fractional orders $0 < q < 1$ introduces a competition between $L_k$ and a Gaussian halfspace of the same measure. Given a standard normal observation $G$ at correlation $\rho$, the posterior of the Gaussian halfspace is
\[
  Y_p = \Phi\!\left(\frac{\rho G - \Phi^{-1}(1-p)}{\sqrt{1-\rho^2}}\right).
\]
For $0 < q < 1$ and $\theta \in [0,1]$, minimizing the cost $\Psi(v) = \theta v^q + (1-\theta)(1-v)^q$ leads us to compare the two candidates via
\[
  D_{q,\theta}(\varepsilon) = \E\Psi(Z_{L_k}) - \E\Psi(Y_p),
\]
where $\varepsilon = (1-\rho)/2$ and $D_{q,\theta}(\varepsilon) > 0$ favors the Gaussian halfspace.

\begin{conjecture}[Intervals of Gaussian advantage]
  \label{conj:6}
  On $0 < \varepsilon < 1/2$, the set $\{ \varepsilon : D_{q,\theta}(\varepsilon) > 0 \}$ has at most one connected component for $q \ge 1/2$ and at most two connected components for $q < 1/2$. At $q = 1/2$, $D_{1/2,\theta}(\varepsilon)$ is strictly negative for $\theta = 0$ and has a unique zero for each $\theta \in \{1/2, 1\}$.
\end{conjecture}

Note that Conjecture~\ref{conj:6} compares only $L_k$ and the Gaussian halfspace; as shown below, a third explicit Boolean event strictly improves on both at one parameter choice.

\paragraph{Partial Results and Evidence.}
The first step toward Conjecture~\ref{conj:4} is a sharp level-one bound with quantitative $L^1$ recovery. Write $\dist_1(f, \mathcal{L}_k) = \inf_{g \in \mathcal{L}_k} \E|f-g|$, and for $\psi(v) \in \{P_q(v),\, P_q(1-v),\, \tfrac{1}{2}(P_q(v)+P_q(1-v))\}$ define the optimal value $V_\psi(b) = \sup_{0\le f\le 1,\,\E f = b}\E\psi(Z_f)$ and the normalized deficit $\Delta_\psi(f) = (V_\psi(p) - \E\psi(Z_f))/\psi''(p)$, which divides the loss by the local curvature $\psi''(p)$ so that different tests are measured on the same scale.

\begin{theorem}[Periodic densities]
  \label{thm:periodic}
  Let $1 \le k \le 4$, $p = p_k$, and $0 \le f \le 1$ with $\E f = p$. Then
  \[
    W_1(f) \le M_k^2 \coloneqq \frac{k p^2}{1 - 4^{-k}}, \qquad
    \dist_1(f, \mathcal{L}_k) \le C \sqrt{M_k^2 - W_1(f)},
  \]
  with equality in the first inequality precisely on $\mathcal{L}_k$ up to null sets; the exponent $1/2$ is sharp even for indicators. Furthermore, for every compact interval $I \subset (0,\infty)$ there exists $\rho_I > 0$ such that for all $q \in I$, $0 < \rho \le \rho_I$, and each of the three tests $\psi$,
  \[
    V_\psi(p) = \E\psi(Z_{L_k}), \qquad
    \dist_1(f, \mathcal{L}_k) \le C_I \left(\frac{2\Delta_\psi(f)}{\rho^2}\right)^{\beta(\rho)}, \qquad
    \beta(\rho) = \frac{\log 2}{\log(4/(1+\rho^2))},
  \]
  and the exponent $\beta(\rho)$ is sharp at each such correlation.
\end{theorem}

The proof in Supplement~C--G excludes competing first-level vectors via a computer-assisted argument and passes to general posterior moments through the Bonami--Beckner inequality~\cite{Bonami1970,Beckner1975}, which does not yield an explicit threshold $\rho_I$. The restriction $k \le 4$ is sharp: already for $k \ge 5$, Gaussian halfspaces strictly exceed $W_1(L_k)$. By the centroid identity in Section~\ref{sec:intro}, Theorem~\ref{thm:periodic} also implies that as the density tends to $1/3$, the sharp asymptotic lower bound on average pairwise Hamming distance is $n/2 - 2/3 - o(1)$.

At higher degrees, Conjecture~\ref{conj:4} reduces cleanly to finite cubes (proved in Appendix~\ref{app:periodic}):

\begin{proposition}[Reduction to finite cubes]
  \label{prop:finite_red}
  For fixed $k$ and $d$ in Conjecture~\ref{conj:4}, a strict improvement over $L_k$ on the countable cube exists if and only if a strict improvement over $\ell_{p_k,n}$ exists for some finite $n$. At any vertex of the finite feasible polytope, the gain transfers without loss to an indicator on the countable cube.
\end{proposition}

Finite comparisons have been certified for all degrees through $n = 5$, at $n = 6$ for $k \in \{3,4\}$, and independently at $d = 1$ through $n \le 23$ for all four densities. Near the top of the spectrum, Supplement~H shows that $\ell_{p,n}$ maximizes $W_{\le n-1-r}$ for every $p$ when $0 \le r \le 3$ and $r < n$, and for $p = p_k$ ($k \ge 1$) whenever $n \ge 8r$. For unrestricted $p$ and $r \ge 4$, however, exceptions occur infinitely often: for Lebesgue almost every $p$,
\[
  \frac{(r-3)(r-2)}{256}
  \le \liminf_{N\to\infty}\frac{A_r(N,p)}{\log N}
  \le \limsup_{N\to\infty}\frac{A_r(N,p)}{\log N}
  \le 16 r(r+2),
\]
with the exact limit $1/128$ at $r = 4$ (the proposed matching upper bound for $r \ge 5$ in Supplement~Y remains provisional).

For Conjecture~\ref{conj:6}, Supplement~I establishes that for $1 \le k \le 4$ and $\theta \in \{1/2,1\}$, $D_{1/2,\theta}(\varepsilon)$ is positive near $\varepsilon = 0$ and negative near $\varepsilon = 1/2$; for $q > 1/2$ sufficiently close to $1/2$, $D_{q,\theta}$ is negative near both endpoints and positive somewhere between; and for $k \in \{3,4\}$ there exists $\theta \in (0,1/2)$ where the sign pattern across four increasing flip probabilities is $+,-,+,-$ for $q < 1/2$ close to $1/2$, confirming that two components are necessary in Conjecture~\ref{conj:6}. At half order and small $\varepsilon > 0$, the two candidates tie at a unique weight $\theta_k(\varepsilon) = a_k + b_k\sqrt{\varepsilon} + O_k(\varepsilon)$; Table~\ref{tab:halforder} reports certified intervals for $a_k$ alongside numerical crossing locations (which do not certify uniqueness of the zeros).

\begin{table}[!htbp]
  \centering
  \caption{Half-order comparison between $L_k$ and the Gaussian halfspace at the four periodic densities.}
  \label{tab:halforder}
  \begin{tabular}{@{}cccc@{}}
    \toprule
    $p$ & Certified $a_k$ & Numerical $\varepsilon$ at $\theta = 1$ & Numerical $\varepsilon$ at $\theta = 1/2$ \\
    \midrule
    $1/3$  & $(0.488,\, 0.491)$ & $0.0299962$ & $0.00002604$ \\
    $1/5$  & $(0.447,\, 0.451)$ & $0.1070093$ & $0.0129739\phantom{0}$ \\
    $1/9$  & $(0.400,\, 0.403)$ & $0.2105286$ & $0.1750468\phantom{0}$ \\
    $1/17$ & $(0.359,\, 0.363)$ & $0.3663380$ & $0.3625390\phantom{0}$ \\
    \bottomrule
  \end{tabular}
\end{table}

Crucially, neither candidate is globally optimal across all parameters: at $p = 1/17$, $\rho = 7/25$, and $q = 1/2$, ordering length-$15$ strings by increasing Hamming weight (breaking ties lexicographically) and accepting the first $1927$ strings plus a fraction $9/17$ of the next—realized via a lexicographic event on fresh coordinates—achieves certified cost reductions exceeding $5 \cdot 10^{-6}$ at $\theta = 1$ and $3 \cdot 10^{-6}$ at $\theta = 1/2$ over both $L_4$ and the Gaussian halfspace (Supplement~I).

Finally, if one replaces the sharp degree cutoff in Conjecture~\ref{conj:4} by binomial weights counting $d$-subsets of each Fourier level, a comparison holds at \emph{every} density $p \in (0,1)$:

\begin{theorem}[Binomial moments]
  \label{thm:binomial}
  For every indicator $f$ of mean $p \in (0,1)$ and every integer $d \ge 1$,
  \[
    \sum_{j \ge d} \binom{j}{d} W_j(f) \ge \sum_{j \ge d} \binom{j}{d} W_j(\ell_p).
  \]
\end{theorem}

The proof in Supplement~J builds inductively on the classical edge-isoperimetric inequality at $d = 1$~\cite{Harper1964,EllisKellerLifshitz2018}. At $p = 1/3$, Theorem~\ref{thm:binomial} implies the tail lower bound $(2/9)3^{-d}$ along arbitrarily large degrees $d$ depending on $f$ (Appendix~\ref{app:periodic}), though a uniform bound at every $d$ remains open. In the spirit of the Fourier tail theorem of Dinur, Friedgut, Kindler, and O'Donnell~\cite{DinurEtAl2007}, Supplement~J also establishes a sharp recovery threshold for integer-valued outputs under noise: defining $u_q > 1$ for $1 \le q < \infty$ by
\[
  \frac{1}{2}\left[\left(\frac{1+u_q}{2}\right)^q + \left(\frac{u_q-1}{2}\right)^q\right] = 1,
\]
every integer-valued output $T_{1/u}h$ with $h \in L^q$ depends on finitely many signs whenever $u \ge u_q$, whereas for $1 \le u < u_q$ an indicator depending on infinitely many signs occurs at every mean $p \in (0,1)$. At $q = 2$, $u_2 = \sqrt{3}$, so for integer-valued $g \in L^2$ finiteness of $\sum_j 3^j W_j(g)$ is equivalent to finite junta dependence, while any smaller base admits infinite-dependence indicators at every mean.

%----------------------------------------------------------------------
\subsection{Density Perturbations, Relative Deficits, and Infinite Directions}
\label{sec:perturb}

We next study how the optimal level-one weight $\mathcal{M}(b) = \sup_{0\le f\le 1,\,\E f = b} W_1(f)$ behaves under small perturbations of the mean around a periodic density $p = p_k$ ($1 \le k \le 4$). Set $B = 2^k$. In the recursive definition of $L_k$, replacing the tail by an event of mean $p - Bx$ changes the overall mean from $p$ to $p + x$. Because each recursion step reverses the sign of the perturbation, $\mathcal{M}(p+x)$ oscillates on a logarithmic scale around $p$: with linear slope $s_k = 2kpB/(B+1)$, Supplement~K--L derives the expansion
\begin{equation}
  \label{eq:M_expansion}
  \mathcal{M}(p+x) - \mathcal{M}(p) - s_k x = x^2 \log_2(1/|x|) + x^2 \mathcal{A}_k(x) + o(x^2),
\end{equation}
where $\mathcal{A}_k$ is continuous on $\R\setminus\{0\}$ and satisfies $\mathcal{A}_k(-Bx) = \mathcal{A}_k(x)$. Consequently, $t \mapsto \mathcal{A}_k(B^t)$ has period two, and shifting $t$ by one interchanges the two sides of $p$.

\begin{conjecture}[Odd harmonics]
  \label{conj:7}
  For each $1 \le k \le 4$, the first Fourier coefficient of the $2$-periodic function $t \mapsto \mathcal{A}_k(B^t)$ is nonzero, and infinitely many of its odd Fourier coefficients are nonzero.
\end{conjecture}

The first claim would establish that $2$ is the minimal positive period of $t \mapsto \mathcal{A}_k(B^t)$, while the second would rule out any finite trigonometric polynomial for the asymmetry between the two sides of $p$.

A second perturbation question fixes the mean at $p = p_k$ and compares the cost of a small deviation from $\mathcal{L}_k$ across different posterior tests $\psi(v) \in \{P_q(v),\, P_q(1-v),\, \tfrac{1}{2}(P_q(v)+P_q(1-v))\}$. Recall the normalized deficit $\Delta_\psi(f) = (V_\psi(p) - \E\psi(Z_f))/\psi''(p)$, which puts each test on the same quadratic scale at $p$. Uniformly over $f \notin \mathcal{L}_k$ of mean $p$, replacing $\Delta_\psi(f)$ by the quadratic deficit $\Delta_{P_2}(f)$ incurs a relative error of order $O(\rho^2)$. To isolate the leading coefficient of this relative error along a sequence of indicators $f_n \notin \mathcal{L}_k$ of mean $p$ converging to $L_k$ in $L^1$, set, for $t > 0$ and large $n$,
\[
  R_n(t) = \rho^{-2}\!\left(\frac{\Delta_\psi(f_n)}{\Delta_{P_2}(f_n)} - 1\right)\Bigg|_{\rho = \sqrt{t/n}}.
\]
By Theorem~\ref{thm:periodic}, the denominator is positive for all sufficiently large $n$, locally uniformly in $t$. Computing the response to perturbations in distant blocks suggests the reference constant
\[
  D_\psi = 2kBp^2 \frac{\psi'''(p)}{\psi''(p)} + \frac{M_k^2}{2}\frac{\psi^{(4)}(p)}{\psi''(p)},
\]
where $M_k^2 = kp^2/(1-B^{-2}) = W_1(L_k)$.

\begin{conjecture}[Relative deficits]
  \label{conj:8}
  Every locally uniform subsequential limit $R$ of $R_n$ on $(0,\infty)$ satisfies, for all $0 < s < t$,
  \[
    \bigl(R(t) - D_\psi\bigr)\bigl(R(s) - D_\psi\bigr) \ge 0, \qquad
    |R(t) - D_\psi| \le |R(s) - D_\psi|.
  \]
\end{conjecture}

Thus $R(t)$ would remain on a single side of $D_\psi$ with nonincreasing distance from it, without fixing its limit as $t \to \infty$.

At arbitrary densities $p \in (0,1)$, maximizing $W_1$ introduces a compactness subtlety: a maximizing sequence of linear forms on increasingly many signs may retain infinitely many discrete coordinates or accumulate into a Gaussian component. To capture both discrete coordinates and a possible Gaussian limit in a single space, we study unit-variance linear forms
\[
  S = \sum_{i \ge 1} a_i X_i + \sigma G, \qquad \sum_{i \ge 1} a_i^2 + \sigma^2 = 1,
\]
with $a_1 \ge a_2 \ge \cdots \ge 0$, $\sigma \ge 0$, and $G \sim \mathcal{N}(0,1)$ independent of $(X_i)$. The integral of $S$ over its upper $p$-quantile (allowing fractional mass at ties) is
\[
  H_p(S) = \inf_{u\in\R} \bigl\{pu + \E[(S-u)_+]\bigr\},
\]
whose supremum over all such $S$ equals $\sqrt{\mathcal{M}(p)}$. We call a maximizing direction \emph{infinite} if $a_i > 0$ for infinitely many $i$.

\begin{conjecture}[Exceptional densities]
  \label{conj:9}
  The set of densities $p \in (0,1)$ admitting an infinite maximizing direction for $H_p$ has Lebesgue measure zero. Moreover, every infinite maximizing direction satisfies $\sum_{i \ge 1} a_i < \infty$.
\end{conjecture}

The first assertion would reduce the level-one optimization problem at almost every density to finitely many signs plus at most one Gaussian component.

\paragraph{Partial Results and Evidence.}
For Conjecture~\ref{conj:7}, Supplement~K--L proves that the expansion~\eqref{eq:M_expansion} holds with remainder $O_N(|x|^N)$ for every fixed $N > 2$, and certifies strict asymmetry $\mathcal{A}_k(u) - \mathcal{A}_k(-u) > \delta$ at the following points:
\[
  (k, u, \delta) \in \bigl\{(1, \tfrac{1}{30}, 0.089),\; (2, \tfrac{1}{40}, 0.297),\; (3, \tfrac{1}{72}, 0.264),\; (4, -\tfrac{1}{272}, 3.4)\bigr\}.
\]
In particular, at least one odd harmonic is nonzero for each $1 \le k \le 4$, and at successive distances $h = |u|B^{-n}$ the sign of $\mathcal{M}(p+h) - \mathcal{M}(p-h) - 2s_k h$ alternates for all large $n$. This oscillation persists across posterior tests in the high-noise regime: for $q$ in a compact interval $I \subset (0,\infty)$ and sufficiently small fixed $\rho > 0$, the leading term beyond the tangent to $V_\psi$ at $p$ is $c_\psi |x|^{2-\log_2(1+\rho^2)}\mathcal{A}_{k,\rho}(x)$, where $c_\psi > 0$, the same positive function $\mathcal{A}_{k,\rho}$ with $\mathcal{A}_{k,\rho}(-Bx) = \mathcal{A}_{k,\rho}(x)$ works for all three tests and all $q \in I$, and the exponent is the reciprocal of the recovery exponent $\beta(\rho)$ in Theorem~\ref{thm:periodic}.

For Conjecture~\ref{conj:8}, Supplement~M proves the uniform bound $|\Delta_\psi(f)/\Delta_{P_2}(f) - 1| \le C_I \rho^2$ for sufficiently small $\rho > 0$ and all $f \notin \mathcal{L}_k$ of mean $p$, with sharp exponent $2$. At $p = 1/5$ and $\psi(v) = -\sqrt{v}$, an explicit sequence of indicators converging to $L_2$ in $L^1$ realizes the limit
\[
  R(t) = \frac{-(4/5)e^{2t} + 6(213/1105)}{e^{2t} + 6},
\]
which changes sign once; analogous sign-reversing examples exist at all four periodic densities.

For Conjecture~\ref{conj:9}, Supplement~N shows that every infinite maximizing direction at any $p \in (0,1)$ must have $\sigma = 0$ and satisfy
\[
  \liminf_{u\to\infty} u \sum_{a_i \le 1/u} a_i^2 = 0, \qquad
  \mathcal{M}(p)\sum_{i > n} a_i^2 \ge 4^{-n}\mathcal{M}(\{2^n p\}) \quad (n \ge 1).
\]
Although the first condition still allows irregular nonsummable sequences, at the four periodic densities restricting to at most $d$ signs plus an arbitrary Gaussian component lowers the maximum of $H_p^2$ by $\Theta_k(4^{-d})$.

%----------------------------------------------------------------------
\subsection{Binary Expansions and Moment-Order Selection}
\label{sec:binary}

Fixing the first $m$ coordinates of a lexicographic segment $\ell_p$ leaves at most one nonconstant restriction, whose mean is the fractional part $\{2^m p\}$. Because a suboptimal restriction at a suffix density $\{2^m p\}$ propagates upward to $p$, lexicographic optimality and uniqueness are governed by forbidden words in the binary expansion of $p$. Define $X_*$ and $X_{\mathrm{u}}$ to be the sets of densities $p \in (0,1)$ whose binary expansions avoid the corresponding forbidden words:
\[
  X_*: \;\; 0000,\; 1111,\; 00010,\; 11101; \qquad\qquad
  X_{\mathrm{u}}: \;\; 000,\; 111,\; 0101,\; 1010.
\]
Neither set contains any dyadic rational. Writing $\|x\|_{\Z}$ for the distance from $x$ to the nearest integer, we propose that $X_*$ and $X_{\mathrm{u}}$ govern lexicographic optimality and uniqueness, respectively.

\begin{conjecture}[Lexicographic optimality]
  \label{conj:10}
  For every $p \in X_*$ and every $[0,1]$-valued function $f$ of mean $p$ on a finite or countable cube,
  \[
    W_1(f) \le W_1(\ell_p) = \sum_{i \ge 0} 4^{-i} \|2^i p\|_{\Z}^2.
  \]
\end{conjecture}

\begin{conjecture}[Uniqueness]
  \label{conj:11}
  For every $p \in X_{\mathrm{u}}$, the only maximizers of $W_1$ at mean $p$ on the countable cube are copies of $\ell_p$, up to null sets, choices of distinct coordinates, and sign changes.
\end{conjecture}

Together, Conjectures~\ref{conj:10} and~\ref{conj:11} predict distinct Hausdorff dimensions for the sets of densities where $\ell_p$ is optimal versus uniquely optimal; moreover, since every singleton coefficient of $\ell_p$ is nonzero for nondyadic $p$, the exceptional set in Conjecture~\ref{conj:9} could have positive Hausdorff dimension.

When multiple events share the exact same first-level weight, higher posterior moments break the tie in a way that can depend sensitively on the moment order $q$. To exhibit this phenomenon explicitly, fix the periodic density $p = 3/31 = 0.\overline{00011}_2$ and define a family $\mathcal{F}$ of recursive events, each stage consuming ten fresh coordinates. Before sampling, choose a rule $L$ or $H$ for the first six bits of each stage:
\begin{itemize}
  \item Under rule $L$, accept binary labels $0, \dots, 5$ and continue to the next sub-step at label $6$.
  \item Under rule $H$, accept the Hamming ball of radius one around $0$ except for label $32$, at which we continue.
\end{itemize}
All other $6$-bit labels are rejected. Upon continuation, accept labels $0, 1, 2$ of the remaining four bits, advance to the next stage at label $3$, and reject all larger labels. Because the conditional mean upon continuation is $6/31$, every infinite word in $\{L, H\}^{\mathbb{N}}$ specifies an event of mean $3/31$ in $\mathcal{F}$ with the exact same first-level weight as $\ell_{3/31}$.

\begin{conjecture}[Successive changes at large orders]
  \label{conj:12}
  For every sufficiently small fixed $\rho > 0$, as $q$ increases from $2$, the maximizers of $\E[Z_f^q]$ over $\mathcal{F}$ appear in the exact sequence
  \[
    L^\infty, \quad HL^\infty, \quad H^2 L^\infty, \quad \dots,
  \]
  with ties occurring only between adjacent words at transition orders $q_j(\rho)$ satisfying
  \[
    \lim_{j\to\infty} \frac{q_{j+1}(\rho)}{q_j(\rho)} = \frac{2^{10}}{(1+\rho)^7(1-\rho)^3}.
  \]
\end{conjecture}

Intuitively, for the all-positive input, the proposed asymptotic ratio is the reciprocal of the probability of reaching the next stage under rule $H$.

\paragraph{Partial Results and Evidence.}
Let $\mathcal{D}_{\mathrm{lex}}$ denote the set of densities at which $\ell_p$ maximizes $W_1$, and let $\mathcal{U}_{\mathrm{lex}} \subseteq \mathcal{D}_{\mathrm{lex}}$ denote those densities at which fewer than continuum many distinct multisets of absolute singleton coefficients occur among maximizers (which includes uniqueness up to cube symmetries). Supplement~N establishes upper bounds on their Hausdorff dimensions matching $X_*$ and $X_{\mathrm{u}}$:

\begin{theorem}[Hausdorff dimension]
  \label{thm:hausdorff}
  Let $\lambda$ be the largest real root of $x^4 - x^3 - x^2 - x + 1 = 0$, and let $b > 1$ solve $b^3 = b + 1$. Then
  \[
    \dimH \mathcal{D}_{\mathrm{lex}} \le \dimH X_* = \log_2 \lambda = 0.784155\ldots, \qquad
    \dimH \mathcal{U}_{\mathrm{lex}} \le \dimH X_{\mathrm{u}} = \log_2 b = 0.405685\ldots.
  \]
  Equality in the first bound is equivalent to Conjecture~\ref{conj:10}, even when restricted to purely periodic expansions in $X_*$.
\end{theorem}

The proof relies on computer-assisted comparisons: for every $n$-bit word avoiding the forbidden blocks of $X_*$, the fractional segment $\ell_{p,n}$ maximizes $W_1$ on $n$ signs throughout the closed dyadic interval specified by the word for all $n \le 15$, while for $X_{\mathrm{u}}$ uniqueness up to symmetries holds on the corresponding open intervals for all $n \le 13$.

At $p = 3/31$, every event in $\mathcal{F}$ achieves $W_1(\ell_{3/31})$ with continuum many distinct multisets of singleton coefficients (global level-one optimality would follow from Conjecture~\ref{conj:10}). At sufficiently small $\rho > 0$, $HL^\infty$ already achieves strictly lower cost than $L^\infty$ in both half-order tests, whereas $L^\infty$ has the larger second moment. For large orders $q$, Supplement~N confirms infinitely many transitions within $\mathcal{F}$:

\begin{theorem}[Changes within $\mathcal{F}$]
  \label{thm:F_changes}
  Fix a sufficiently small $\rho > 0$. On every compact subinterval of $[2,\infty)$, only finitely many words in $\mathcal{F}$ can maximize $\E[Z_f^q]$. Every maximizing word is eventually $L$, and the length of the initial run of $H$ tends to infinity as $q \to \infty$.
\end{theorem}

On each fixed bounded order interval with endpoints away from limiting ties, the exact ordering in Conjecture~\ref{conj:12} holds for all sufficiently small $\rho$ (depending on the interval), and the limiting transition ratios $q_{j+1}(0+)/q_j(0+)$ tend to $2^{10}$; reversing the order of limits to fix $\rho > 0$ first remains open.

Near a dyadic density $2^{-k}$, the local geometry of $W_1$ undergoes a phase transition governed by the Curie--Weiss--Potts model (Supplement~O). At mean $2^{-k} + \eta$ ($\eta \downarrow 0$), restricting to a sufficiently small $L^1$ neighborhood of a codimension-$k$ subcube for $k \ge 2$, any event within $o(\eta^2)$ of the local supremum of $W_1$ allocates all but $o(\eta)$ of the excess mass to the $k$ adjacent cells in proportions approaching maximizers of
\[
  4\sum_{i=1}^k z_i^2 - 2\sum_{i=1}^k z_i \log z_i, \qquad z_i \ge 0,\quad \sum_{i=1}^k z_i = 1
\]
(see~\cite[Th.~2.3]{GandolfoRuizWouts2010}), via Yu's small-density Gaussian comparison~\cite[Th.~5]{Yu2026AvgDist}. One cell captures a strictly larger share for $2 \le k \le 5$, whereas the limiting allocation is uniform for $k \ge 6$. For $k \in \{2,3,4\}$, the unrestricted level-one problem yields a stronger structural conclusion: at every mean sufficiently close to and distinct from $2^{-k}$, every maximizing direction has exactly $k$ nonzero sign coefficients together with a nonzero Gaussian component.

%======================================================================
\section{Balanced Functions and Majority Transitions}
\label{sec:balanced_all}
%======================================================================

We now specialize to unbiased labels ($\E f = 1/2$, equivalently balanced signs $g = 2f-1$ with $\E g = 0$). Here we compare dictators against small-dimensional majorities and Gaussian halfspaces. At moderate orders ($2 \le q \le 10$), we study an upper envelope determined by dictators and three-bit majorities, while at order $q = 94$ we analyze an infinite sequence of transitions in the optimal majority size.

\subsection{Balanced Posterior Moments and Cubic Asymmetry}
\label{sec:balanced}

Consider the one-sided posterior moment $M_q(f) = \E[Z_f^q]$ for $q \ge 2$ and balanced indicators $f$ ($\E f = 1/2$). Even on three bits, two symmetric families compete: the set $\mathcal{D}$ of dictators $(1 \pm X_i)/2$, and the set $\mathcal{H}$ of three-bit majority indicators on three distinct signed coordinates. By symmetry, $M_q$ is constant on each family. Recall $\varepsilon = (1-\rho)/2$; the dictator value and the upper envelope of the two families are
\[
  D_q = \frac{1}{2}\bigl(\varepsilon^q + (1-\varepsilon)^q\bigr), \qquad
  U_q = \max\bigl\{D_q,\, M_q(\mathcal{H})\bigr\}.
\]
Near a crossing where $D_q$ and $M_q(\mathcal{H})$ coincide, a quantitative stability bound must account for both the Hamming distance to a family and the gap between that family's value and $U_q$. We therefore set
\[
  \dist(f,\mathcal{C}) = \min_{h\in\mathcal{C}} \Prob(f \neq h), \qquad
  R_q(f) = \min_{\mathcal{C}\in\{\mathcal{D},\mathcal{H}\}} \bigl\{\dist(f,\mathcal{C}) + U_q - M_q(\mathcal{C})\bigr\}.
\]

\begin{conjecture}[The balanced envelope]
  \label{conj:13}
  For $n \ge 3$, $2 \le q \le 10$, and $0 < \rho < 1$, every balanced indicator $f$ satisfies $M_q(f) \le U_q$. Moreover, for each compact $K \subset (0,1)$ there exist constants $0 < c_K \le C_K < \infty$ such that, uniformly in $\rho \in K$, $q \in [2,10]$, and $n \ge 3$,
  \begin{equation}
    \label{eq:bal_env}
    c_K R_q(f) \le U_q - M_q(f) \le C_K R_q(f).
  \end{equation}
\end{conjecture}

Thus a deficit of $\epsilon$ forces $f$ within distance $\epsilon/c_K$ of a $3$-junta in $\mathcal{D} \cup \mathcal{H}$, and whenever $|D_q - M_q(\mathcal{H})| > \epsilon/c_K$ only the strictly better family can achieve the minimum in $R_q(f)$. Averaging Conjecture~\ref{conj:13} over $f$ and $1-f$ immediately bounds the symmetric moment by $U_q$, since both $\mathcal{D}$ and $\mathcal{H}$ are closed under complementation.

However, averaging conceals potential asymmetry between the two labels. To measure this asymmetry at cubic order $q = 3$, set $g = 2f-1$, $W = T_\rho g$, $t = \rho^2$, and
\[
  \delta = t - \E[W^2] = \sum_{j \ge 2} (t - t^j) W_j(g),
\]
which measures the quadratic loss coming from higher Fourier levels. Writing $d_1(q) = D_q - M_q(f)$ and $d_0(q) = D_q - M_q(1-f)$, expanding $(1 \pm W)^3$ gives $8 d_1(3) = 3\delta - \E[W^3]$ and $8 d_0(3) = 3\delta + \E[W^3]$.

\begin{conjecture}[Cubic asymmetry]
  \label{conj:14}
  In every finite dimension, for every balanced sign $g$ and every $\rho \in [0,1]$,
  \begin{equation}
    \label{eq:cubic_asym}
    |\E[W^3]| \le t\delta.
  \end{equation}
\end{conjecture}

For $0 < \rho < 1$ and $f \notin \mathcal{D}$,~\eqref{eq:cubic_asym} yields $|d_1(3) - d_0(3)| / (d_1(3) + d_0(3)) \le t/3$, so neither label's deficit can exceed twice the other's. At weak correlation, matching terms of order $t^2$ in~\eqref{eq:cubic_asym} produces a necessary two-level Fourier inequality: with $a_i = \widehat{g}(\{i\})$,
\[
  6\left|\sum_{i < j} a_i a_j \widehat{g}(\{i,j\})\right| \le 1 - W_1(g)
\]
(Supplement~II.12 and~II.20).

\paragraph{Partial Results and Evidence.}
The recent companion preprint~\cite[Thms.~1.2--1.4]{Ky2026Higher} establishes the value bound in Conjecture~\ref{conj:13} for $2\le q\le q_*$, including sharp equality cases and quantitative stability estimates below and at the contact. The comparison with arbitrary balanced functions above $q_*$ and the full two-sided estimate on $[2,10]$ remain the subject of the conjecture.

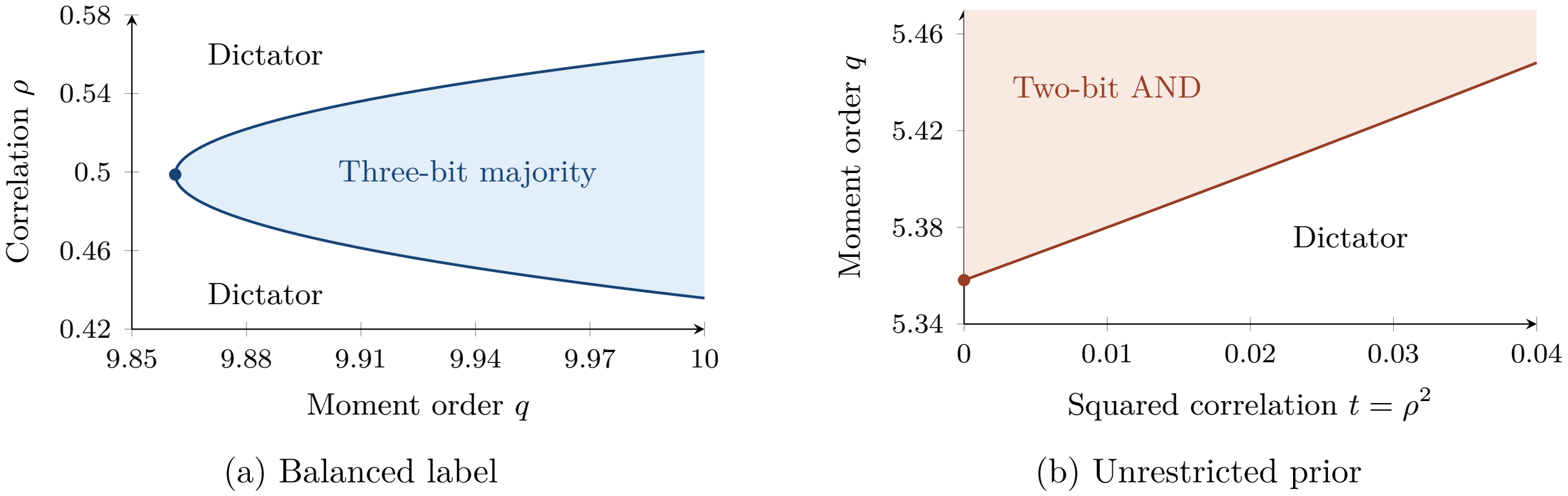
\begin{figure}[!htbp]
  \centering
  \begin{subfigure}[t]{0.48\linewidth}
    \centering
    \begin{tikzpicture}
      \begin{axis}[
        width=0.94\linewidth, height=4.8cm,
        xmin=9.85, xmax=10.00, ymin=0.42, ymax=0.58,
        xlabel={Moment order $q$}, ylabel={Correlation $\rho$},
        xtick={9.85,9.88,9.91,9.94,9.97,10.00},
        ytick={0.42,0.46,0.50,0.54,0.58},
        tick label style={font=\scriptsize},
        label style={font=\footnotesize},
        axis lines=left,
        clip=true
      ]
        \addplot[draw=none, fill=shadecolor] coordinates {
          (10.0000000000,0.4358058725) (9.9984637232,0.4361502101) (9.9969360050,0.4364946341) (9.9954168455,0.4368391438) (9.9939062446,0.4371837389)
          (9.9924042023,0.4375284188) (9.9909107187,0.4378731831) (9.9894257938,0.4382180313) (9.9879494275,0.4385629629) (9.9864816198,0.4389079774)
          (9.9850223708,0.4392530743) (9.9835716804,0.4395982532) (9.9821295487,0.4399435136) (9.9806959756,0.4402888550) (9.9792709612,0.4406342768)
          (9.9778545054,0.4409797787) (9.9764466082,0.4413253602) (9.9750472697,0.4416710206) (9.9736564899,0.4420167597) (9.9722742687,0.4423625768)
          (9.9709006061,0.4427084715) (9.9695355022,0.4430544433) (9.9681789569,0.4434004918) (9.9668309703,0.4437466163) (9.9654915423,0.4440928165)
          (9.9641606729,0.4444390918) (9.9628383622,0.4447854418) (9.9615246102,0.4451318659) (9.9602194168,0.4454783637) (9.9589227820,0.4458249347)
          (9.9576347059,0.4461715783) (9.9563551885,0.4465182942) (9.9550842296,0.4468650817) (9.9538218295,0.4472119405) (9.9525679879,0.4475588700)
          (9.9513227050,0.4479058696) (9.9500859808,0.4482529390) (9.9488578152,0.4486000776) (9.9476382082,0.4489472850) (9.9464271599,0.4492945605)
          (9.9452246703,0.4496419038) (9.9440307393,0.4499893144) (9.9428453669,0.4503367917) (9.9416685532,0.4506843352) (9.9405002981,0.4510319444)
          (9.9393406017,0.4513796189) (9.9381894639,0.4517273581) (9.9370468847,0.4520751616) (9.9359128642,0.4524230288) (9.9347874024,0.4527709592)
          (9.9336704992,0.4531189524) (9.9325621546,0.4534670078) (9.9314623687,0.4538151249) (9.9303711414,0.4541633033) (9.9292884728,0.4545115424)
          (9.9282143628,0.4548598417) (9.9271488115,0.4552082007) (9.9260918188,0.4555566189) (9.9250433847,0.4559050959) (9.9240035093,0.4562536310)
          (9.9229721926,0.4566022239) (9.9219494345,0.4569508739) (9.9209352350,0.4572995807) (9.9199295942,0.4576483436) (9.9189325120,0.4579971621)
          (9.9179439885,0.4583460359) (9.9169640236,0.4586949643) (9.9159926174,0.4590439468) (9.9150297698,0.4593929830) (9.9140754808,0.4597420724)
          (9.9131297505,0.4600912143) (9.9121925789,0.4604404084) (9.9112639659,0.4607896540) (9.9103439115,0.4611389508) (9.9094324158,0.4614882981)
          (9.9085294787,0.4618376956) (9.9076351003,0.4621871426) (9.9067492805,0.4625366386) (9.9058720193,0.4628861832) (9.9050033168,0.4632357758)
          (9.9041431730,0.4635854159) (9.9032915878,0.4639351030) (9.9024485612,0.4642848366) (9.9016140933,0.4646346162) (9.9007881840,0.4649844413)
          (9.8999708334,0.4653343113) (9.8991620414,0.4656842258) (9.8983618081,0.4660341842) (9.8975701334,0.4663841859) (9.8967870174,0.4667342306)
          (9.8960124600,0.4670843177) (9.8952464612,0.4674344466) (9.8944890211,0.4677846169) (9.8937401397,0.4681348280) (9.8929998169,0.4684850794)
          (9.8922680527,0.4688353707) (9.8915448472,0.4691857012) (9.8908302003,0.4695360705) (9.8901241120,0.4698864780) (9.8894265825,0.4702369233)
          (9.8887376115,0.4705874058) (9.8880571992,0.4709379250) (9.8873853456,0.4712884804) (9.8867220506,0.4716390715) (9.8860673142,0.4719896977)
          (9.8854211365,0.4723403585) (9.8847835174,0.4726910534) (9.8841544570,0.4730417820) (9.8835339552,0.4733925436) (9.8829220121,0.4737433378)
          (9.8823186276,0.4740941640) (9.8817238017,0.4744450217) (9.8811375345,0.4747959104) (9.8805598260,0.4751468296) (9.8799906760,0.4754977788)
          (9.8794300848,0.4758487574) (9.8788780522,0.4761997649) (9.8783345782,0.4765508008) (9.8777996629,0.4769018646) (9.8772733062,0.4772529557)
          (9.8767555081,0.4776040737) (9.8762462687,0.4779552180) (9.8757455880,0.4783063881) (9.8752534659,0.4786575835) (9.8747699024,0.4790088036)
          (9.8742948976,0.4793600479) (9.8738284515,0.4797113160) (9.8733705639,0.4800626072) (9.8729212351,0.4804139212) (9.8724804648,0.4807652572)
          (9.8720482532,0.4811166149) (9.8716246003,0.4814679937) (9.8712095060,0.4818193931) (9.8708029704,0.4821708125) (9.8704049933,0.4825222514)
          (9.8700155750,0.4828737094) (9.8696347153,0.4832251859) (9.8692624142,0.4835766803) (9.8688986718,0.4839281922) (9.8685434880,0.4842797210)
          (9.8681968629,0.4846312662) (9.8678587964,0.4849828273) (9.8675292885,0.4853344037) (9.8672083393,0.4856859950) (9.8668959488,0.4860376005)
          (9.8665921169,0.4863892199) (9.8662968436,0.4867408525) (9.8660101290,0.4870924979) (9.8657319730,0.4874441555) (9.8654623757,0.4877958248)
          (9.8652013370,0.4881475052) (9.8649488570,0.4884991964) (9.8647049356,0.4888508976) (9.8644695729,0.4892026084) (9.8642427688,0.4895543283)
          (9.8640245233,0.4899060568) (9.8638148365,0.4902577933) (9.8636137083,0.4906095374) (9.8634211388,0.4909612884) (9.8632371279,0.4913130459)
          (9.8630616757,0.4916648093) (9.8628947821,0.4920165781) (9.8627364472,0.4923683519) (9.8625866709,0.4927201300) (9.8624454532,0.4930719119)
          (9.8623127942,0.4934236972) (9.8621886939,0.4937754854) (9.8620731522,0.4941272757) (9.8619661691,0.4944790679) (9.8618677447,0.4948308613)
          (9.8617778789,0.4951826554) (9.8616965718,0.4955344497) (9.8616238233,0.4958862437) (9.8615596335,0.4962380368) (9.8615040023,0.4965898285)
          (9.8614569297,0.4969416184) (9.8614184158,0.4972934058) (9.8613884606,0.4976451903) (9.8613670639,0.4979969714) (9.8613542260,0.4983487484)
          (9.8613499467,0.4987005210) (9.8613542260,0.4990522885) (9.8613670639,0.4994040505) (9.8613884606,0.4997558064) (9.8614184158,0.5001075557)
          (9.8614569297,0.5004592980) (9.8615040023,0.5008110325) (9.8615596335,0.5011627590) (9.8616238233,0.5015144767) (9.8616965718,0.5018661853)
          (9.8617778789,0.5022178842) (9.8618677447,0.5025695728) (9.8619661691,0.5029212507) (9.8620731522,0.5032729172) (9.8621886939,0.5036245720)
          (9.8623127942,0.5039762145) (9.8624454532,0.5043278442) (9.8625866709,0.5046794605) (9.8627364472,0.5050310629) (9.8628947821,0.5053826510)
          (9.8630616757,0.5057342241) (9.8632371279,0.5060857818) (9.8634211388,0.5064373236) (9.8636137083,0.5067888488) (9.8638148365,0.5071403572)
          (9.8640245233,0.5074918480) (9.8642427688,0.5078433208) (9.8644695729,0.5081947750) (9.8647049356,0.5085462102) (9.8649488570,0.5088976259)
          (9.8652013370,0.5092490214) (9.8654623757,0.5096003964) (9.8657319730,0.5099517502) (9.8660101290,0.5103030824) (9.8662968436,0.5106543924)
          (9.8665921169,0.5110056798) (9.8668959488,0.5113569440) (9.8672083393,0.5117081845) (9.8675292885,0.5120594008) (9.8678587964,0.5124105923)
          (9.8681968629,0.5127617586) (9.8685434880,0.5131128992) (9.8688986718,0.5134640135) (9.8692624142,0.5138151010) (9.8696347153,0.5141661612)
          (9.8700155750,0.5145171935) (9.8704049933,0.5148681976) (9.8708029704,0.5152191728) (9.8712095060,0.5155701187) (9.8716246003,0.5159210348)
          (9.8720482532,0.5162719204) (9.8724804648,0.5166227752) (9.8729212351,0.5169735986) (9.8733705639,0.5173243900) (9.8738284515,0.5176751491)
          (9.8742948976,0.5180258752) (9.8747699024,0.5183765679) (9.8752534659,0.5187272266) (9.8757455880,0.5190778509) (9.8762462687,0.5194284402)
          (9.8767555081,0.5197789941) (9.8772733062,0.5201295120) (9.8777996629,0.5204799934) (9.8783345782,0.5208304377) (9.8788780522,0.5211808446)
          (9.8794300848,0.5215312135) (9.8799906760,0.5218815438) (9.8805598260,0.5222318352) (9.8811375345,0.5225820870) (9.8817238017,0.5229322987)
          (9.8823186276,0.5232824700) (9.8829220121,0.5236326001) (9.8835339552,0.5239826888) (9.8841544570,0.5243327353) (9.8847835174,0.5246827393)
          (9.8854211365,0.5250327003) (9.8860673142,0.5253826177) (9.8867220506,0.5257324910) (9.8873853456,0.5260823198) (9.8880571992,0.5264321034)
          (9.8887376115,0.5267818415) (9.8894265825,0.5271315336) (9.8901241120,0.5274811790) (9.8908302003,0.5278307774) (9.8915448472,0.5281803282)
          (9.8922680527,0.5285298310) (9.8929998169,0.5288792851) (9.8937401397,0.5292286902) (9.8944890211,0.5295780458) (9.8952464612,0.5299273512)
          (9.8960124600,0.5302766061) (9.8967870174,0.5306258100) (9.8975701334,0.5309749622) (9.8983618081,0.5313240625) (9.8991620414,0.5316731101)
          (9.8999708334,0.5320221048) (9.9007881840,0.5323710458) (9.9016140933,0.5327199329) (9.9024485612,0.5330687654) (9.9032915878,0.5334175429)
          (9.9041431730,0.5337662649) (9.9050033168,0.5341149309) (9.9058720193,0.5344635404) (9.9067492805,0.5348120929) (9.9076351003,0.5351605879)
          (9.9085294787,0.5355090250) (9.9094324158,0.5358574036) (9.9103439115,0.5362057232) (9.9112639659,0.5365539834) (9.9121925789,0.5369021837)
          (9.9131297505,0.5372503235) (9.9140754808,0.5375984025) (9.9150297698,0.5379464200) (9.9159926174,0.5382943757) (9.9169640236,0.5386422691)
          (9.9179439885,0.5389900995) (9.9189325120,0.5393378667) (9.9199295942,0.5396855700) (9.9209352350,0.5400332090) (9.9219494345,0.5403807832)
          (9.9229721926,0.5407282922) (9.9240035093,0.5410757354) (9.9250433847,0.5414231124) (9.9260918188,0.5417704226) (9.9271488115,0.5421176657)
          (9.9282143628,0.5424648411) (9.9292884728,0.5428119483) (9.9303711414,0.5431589869) (9.9314623687,0.5435059564) (9.9325621546,0.5438528563)
          (9.9336704992,0.5441996861) (9.9347874024,0.5445464454) (9.9359128642,0.5448931336) (9.9370468847,0.5452397504) (9.9381894639,0.5455862952)
          (9.9393406017,0.5459327675) (9.9405002981,0.5462791669) (9.9416685532,0.5466254929) (9.9428453669,0.5469717450) (9.9440307393,0.5473179228)
          (9.9452246703,0.5476640258) (9.9464271599,0.5480100535) (9.9476382082,0.5483560054) (9.9488578152,0.5487018811) (9.9500859808,0.5490476801)
          (9.9513227050,0.5493934020) (9.9525679879,0.5497390462) (9.9538218295,0.5500846123) (9.9550842296,0.5504300998) (9.9563551885,0.5507755083)
          (9.9576347059,0.5511208373) (9.9589227820,0.5514660863) (9.9602194168,0.5518112549) (9.9615246102,0.5521563426) (9.9628383622,0.5525013489)
          (9.9641606729,0.5528462734) (9.9654915423,0.5531911157) (9.9668309703,0.5535358751) (9.9681789569,0.5538805514) (9.9695355022,0.5542251440)
          (9.9709006061,0.5545696525) (9.9722742687,0.5549140764) (9.9736564899,0.5552584152) (9.9750472697,0.5556026686) (9.9764466082,0.5559468359)
          (9.9778545054,0.5562909169) (9.9792709612,0.5566349110) (9.9806959756,0.5569788177) (9.9821295487,0.5573226367) (9.9835716804,0.5576663674)
          (9.9850223708,0.5580100095) (9.9864816198,0.5583535623) (9.9879494275,0.5586970256) (9.9894257938,0.5590403989) (9.9909107187,0.5593836817)
          (9.9924042023,0.5597268735) (9.9939062446,0.5600699739) (9.9954168455,0.5604129824) (9.9969360050,0.5607558987) (9.9984637232,0.5610987222)
          (10.0000000000,0.5614414526)
        } -- cycle;
        \addplot[thick, primary] coordinates {
          (10.0000000000,0.4358058725) (9.9984637232,0.4361502101) (9.9969360050,0.4364946341) (9.9954168455,0.4368391438) (9.9939062446,0.4371837389)
          (9.9924042023,0.4375284188) (9.9909107187,0.4378731831) (9.9894257938,0.4382180313) (9.9879494275,0.4385629629) (9.9864816198,0.4389079774)
          (9.9850223708,0.4392530743) (9.9835716804,0.4395982532) (9.9821295487,0.4399435136) (9.9806959756,0.4402888550) (9.9792709612,0.4406342768)
          (9.9778545054,0.4409797787) (9.9764466082,0.4413253602) (9.9750472697,0.4416710206) (9.9736564899,0.4420167597) (9.9722742687,0.4423625768)
          (9.9709006061,0.4427084715) (9.9695355022,0.4430544433) (9.9681789569,0.4434004918) (9.9668309703,0.4437466163) (9.9654915423,0.4440928165)
          (9.9641606729,0.4444390918) (9.9628383622,0.4447854418) (9.9615246102,0.4451318659) (9.9602194168,0.4454783637) (9.9589227820,0.4458249347)
          (9.9576347059,0.4461715783) (9.9563551885,0.4465182942) (9.9550842296,0.4468650817) (9.9538218295,0.4472119405) (9.9525679879,0.4475588700)
          (9.9513227050,0.4479058696) (9.9500859808,0.4482529390) (9.9488578152,0.4486000776) (9.9476382082,0.4489472850) (9.9464271599,0.4492945605)
          (9.9452246703,0.4496419038) (9.9440307393,0.4499893144) (9.9428453669,0.4503367917) (9.9416685532,0.4506843352) (9.9405002981,0.4510319444)
          (9.9393406017,0.4513796189) (9.9381894639,0.4517273581) (9.9370468847,0.4520751616) (9.9359128642,0.4524230288) (9.9347874024,0.4527709592)
          (9.9336704992,0.4531189524) (9.9325621546,0.4534670078) (9.9314623687,0.4538151249) (9.9303711414,0.4541633033) (9.9292884728,0.4545115424)
          (9.9282143628,0.4548598417) (9.9271488115,0.4552082007) (9.9260918188,0.4555566189) (9.9250433847,0.4559050959) (9.9240035093,0.4562536310)
          (9.9229721926,0.4566022239) (9.9219494345,0.4569508739) (9.9209352350,0.4572995807) (9.9199295942,0.4576483436) (9.9189325120,0.4579971621)
          (9.9179439885,0.4583460359) (9.9169640236,0.4586949643) (9.9159926174,0.4590439468) (9.9150297698,0.4593929830) (9.9140754808,0.4597420724)
          (9.9131297505,0.4600912143) (9.9121925789,0.4604404084) (9.9112639659,0.4607896540) (9.9103439115,0.4611389508) (9.9094324158,0.4614882981)
          (9.9085294787,0.4618376956) (9.9076351003,0.4621871426) (9.9067492805,0.4625366386) (9.9058720193,0.4628861832) (9.9050033168,0.4632357758)
          (9.9041431730,0.4635854159) (9.9032915878,0.4639351030) (9.9024485612,0.4642848366) (9.9016140933,0.4646346162) (9.9007881840,0.4649844413)
          (9.8999708334,0.4653343113) (9.8991620414,0.4656842258) (9.8983618081,0.4660341842) (9.8975701334,0.4663841859) (9.8967870174,0.4667342306)
          (9.8960124600,0.4670843177) (9.8952464612,0.4674344466) (9.8944890211,0.4677846169) (9.8937401397,0.4681348280) (9.8929998169,0.4684850794)
          (9.8922680527,0.4688353707) (9.8915448472,0.4691857012) (9.8908302003,0.4695360705) (9.8901241120,0.4698864780) (9.8894265825,0.4702369233)
          (9.8887376115,0.4705874058) (9.8880571992,0.4709379250) (9.8873853456,0.4712884804) (9.8867220506,0.4716390715) (9.8860673142,0.4719896977)
          (9.8854211365,0.4723403585) (9.8847835174,0.4726910534) (9.8841544570,0.4730417820) (9.8835339552,0.4733925436) (9.8829220121,0.4737433378)
          (9.8823186276,0.4740941640) (9.8817238017,0.4744450217) (9.8811375345,0.4747959104) (9.8805598260,0.4751468296) (9.8799906760,0.4754977788)
          (9.8794300848,0.4758487574) (9.8788780522,0.4761997649) (9.8783345782,0.4765508008) (9.8777996629,0.4769018646) (9.8772733062,0.4772529557)
          (9.8767555081,0.4776040737) (9.8762462687,0.4779552180) (9.8757455880,0.4783063881) (9.8752534659,0.4786575835) (9.8747699024,0.4790088036)
          (9.8742948976,0.4793600479) (9.8738284515,0.4797113160) (9.8733705639,0.4800626072) (9.8729212351,0.4804139212) (9.8724804648,0.4807652572)
          (9.8720482532,0.4811166149) (9.8716246003,0.4814679937) (9.8712095060,0.4818193931) (9.8708029704,0.4821708125) (9.8704049933,0.4825222514)
          (9.8700155750,0.4828737094) (9.8696347153,0.4832251859) (9.8692624142,0.4835766803) (9.8688986718,0.4839281922) (9.8685434880,0.4842797210)
          (9.8681968629,0.4846312662) (9.8678587964,0.4849828273) (9.8675292885,0.4853344037) (9.8672083393,0.4856859950) (9.8668959488,0.4860376005)
          (9.8665921169,0.4863892199) (9.8662968436,0.4867408525) (9.8660101290,0.4870924979) (9.8657319730,0.4874441555) (9.8654623757,0.4877958248)
          (9.8652013370,0.4881475052) (9.8649488570,0.4884991964) (9.8647049356,0.4888508976) (9.8644695729,0.4892026084) (9.8642427688,0.4895543283)
          (9.8640245233,0.4899060568) (9.8638148365,0.4902577933) (9.8636137083,0.4906095374) (9.8634211388,0.4909612884) (9.8632371279,0.4913130459)
          (9.8630616757,0.4916648093) (9.8628947821,0.4920165781) (9.8627364472,0.4923683519) (9.8625866709,0.4927201300) (9.8624454532,0.4930719119)
          (9.8623127942,0.4934236972) (9.8621886939,0.4937754854) (9.8620731522,0.4941272757) (9.8619661691,0.4944790679) (9.8618677447,0.4948308613)
          (9.8617778789,0.4951826554) (9.8616965718,0.4955344497) (9.8616238233,0.4958862437) (9.8615596335,0.4962380368) (9.8615040023,0.4965898285)
          (9.8614569297,0.4969416184) (9.8614184158,0.4972934058) (9.8613884606,0.4976451903) (9.8613670639,0.4979969714) (9.8613542260,0.4983487484)
          (9.8613499467,0.4987005210) (9.8613542260,0.4990522885) (9.8613670639,0.4994040505) (9.8613884606,0.4997558064) (9.8614184158,0.5001075557)
          (9.8614569297,0.5004592980) (9.8615040023,0.5008110325) (9.8615596335,0.5011627590) (9.8616238233,0.5015144767) (9.8616965718,0.5018661853)
          (9.8617778789,0.5022178842) (9.8618677447,0.5025695728) (9.8619661691,0.5029212507) (9.8620731522,0.5032729172) (9.8621886939,0.5036245720)
          (9.8623127942,0.5039762145) (9.8624454532,0.5043278442) (9.8625866709,0.5046794605) (9.8627364472,0.5050310629) (9.8628947821,0.5053826510)
          (9.8630616757,0.5057342241) (9.8632371279,0.5060857818) (9.8634211388,0.5064373236) (9.8636137083,0.5067888488) (9.8638148365,0.5071403572)
          (9.8640245233,0.5074918480) (9.8642427688,0.5078433208) (9.8644695729,0.5081947750) (9.8647049356,0.5085462102) (9.8649488570,0.5088976259)
          (9.8652013370,0.5092490214) (9.8654623757,0.5096003964) (9.8657319730,0.5099517502) (9.8660101290,0.5103030824) (9.8662968436,0.5106543924)
          (9.8665921169,0.5110056798) (9.8668959488,0.5113569440) (9.8672083393,0.5117081845) (9.8675292885,0.5120594008) (9.8678587964,0.5124105923)
          (9.8681968629,0.5127617586) (9.8685434880,0.5131128992) (9.8688986718,0.5134640135) (9.8692624142,0.5138151010) (9.8696347153,0.5141661612)
          (9.8700155750,0.5145171935) (9.8704049933,0.5148681976) (9.8708029704,0.5152191728) (9.8712095060,0.5155701187) (9.8716246003,0.5159210348)
          (9.8720482532,0.5162719204) (9.8724804648,0.5166227752) (9.8729212351,0.5169735986) (9.8733705639,0.5173243900) (9.8738284515,0.5176751491)
          (9.8742948976,0.5180258752) (9.8747699024,0.5183765679) (9.8752534659,0.5187272266) (9.8757455880,0.5190778509) (9.8762462687,0.5194284402)
          (9.8767555081,0.5197789941) (9.8772733062,0.5201295120) (9.8777996629,0.5204799934) (9.8783345782,0.5208304377) (9.8788780522,0.5211808446)
          (9.8794300848,0.5215312135) (9.8799906760,0.5218815438) (9.8805598260,0.5222318352) (9.8811375345,0.5225820870) (9.8817238017,0.5229322987)
          (9.8823186276,0.5232824700) (9.8829220121,0.5236326001) (9.8835339552,0.5239826888) (9.8841544570,0.5243327353) (9.8847835174,0.5246827393)
          (9.8854211365,0.5250327003) (9.8860673142,0.5253826177) (9.8867220506,0.5257324910) (9.8873853456,0.5260823198) (9.8880571992,0.5264321034)
          (9.8887376115,0.5267818415) (9.8894265825,0.5271315336) (9.8901241120,0.5274811790) (9.8908302003,0.5278307774) (9.8915448472,0.5281803282)
          (9.8922680527,0.5285298310) (9.8929998169,0.5288792851) (9.8937401397,0.5292286902) (9.8944890211,0.5295780458) (9.8952464612,0.5299273512)
          (9.8960124600,0.5302766061) (9.8967870174,0.5306258100) (9.8975701334,0.5309749622) (9.8983618081,0.5313240625) (9.8991620414,0.5316731101)
          (9.8999708334,0.5320221048) (9.9007881840,0.5323710458) (9.9016140933,0.5327199329) (9.9024485612,0.5330687654) (9.9032915878,0.5334175429)
          (9.9041431730,0.5337662649) (9.9050033168,0.5341149309) (9.9058720193,0.5344635404) (9.9067492805,0.5348120929) (9.9076351003,0.5351605879)
          (9.9085294787,0.5355090250) (9.9094324158,0.5358574036) (9.9103439115,0.5362057232) (9.9112639659,0.5365539834) (9.9121925789,0.5369021837)
          (9.9131297505,0.5372503235) (9.9140754808,0.5375984025) (9.9150297698,0.5379464200) (9.9159926174,0.5382943757) (9.9169640236,0.5386422691)
          (9.9179439885,0.5389900995) (9.9189325120,0.5393378667) (9.9199295942,0.5396855700) (9.9209352350,0.5400332090) (9.9219494345,0.5403807832)
          (9.9229721926,0.5407282922) (9.9240035093,0.5410757354) (9.9250433847,0.5414231124) (9.9260918188,0.5417704226) (9.9271488115,0.5421176657)
          (9.9282143628,0.5424648411) (9.9292884728,0.5428119483) (9.9303711414,0.5431589869) (9.9314623687,0.5435059564) (9.9325621546,0.5438528563)
          (9.9336704992,0.5441996861) (9.9347874024,0.5445464454) (9.9359128642,0.5448931336) (9.9370468847,0.5452397504) (9.9381894639,0.5455862952)
          (9.9393406017,0.5459327675) (9.9405002981,0.5462791669) (9.9416685532,0.5466254929) (9.9428453669,0.5469717450) (9.9440307393,0.5473179228)
          (9.9452246703,0.5476640258) (9.9464271599,0.5480100535) (9.9476382082,0.5483560054) (9.9488578152,0.5487018811) (9.9500859808,0.5490476801)
          (9.9513227050,0.5493934020) (9.9525679879,0.5497390462) (9.9538218295,0.5500846123) (9.9550842296,0.5504300998) (9.9563551885,0.5507755083)
          (9.9576347059,0.5511208373) (9.9589227820,0.5514660863) (9.9602194168,0.5518112549) (9.9615246102,0.5521563426) (9.9628383622,0.5525013489)
          (9.9641606729,0.5528462734) (9.9654915423,0.5531911157) (9.9668309703,0.5535358751) (9.9681789569,0.5538805514) (9.9695355022,0.5542251440)
          (9.9709006061,0.5545696525) (9.9722742687,0.5549140764) (9.9736564899,0.5552584152) (9.9750472697,0.5556026686) (9.9764466082,0.5559468359)
          (9.9778545054,0.5562909169) (9.9792709612,0.5566349110) (9.9806959756,0.5569788177) (9.9821295487,0.5573226367) (9.9835716804,0.5576663674)
          (9.9850223708,0.5580100095) (9.9864816198,0.5583535623) (9.9879494275,0.5586970256) (9.9894257938,0.5590403989) (9.9909107187,0.5593836817)
          (9.9924042023,0.5597268735) (9.9939062446,0.5600699739) (9.9954168455,0.5604129824) (9.9969360050,0.5607558987) (9.9984637232,0.5610987222)
          (10.0000000000,0.5614414526)
        };
        \addplot[only marks, mark=*, mark size=1.6pt, primary] coordinates {
          (9.8613499467,0.4987005210)
        };
        \node[font=\footnotesize, primary] at (axis cs:9.938,0.499) {Three-bit majority};
        \node[font=\footnotesize] at (axis cs:9.885,0.560) {Dictator};
        \node[font=\footnotesize] at (axis cs:9.885,0.438) {Dictator};
      \end{axis}
    \end{tikzpicture}
    \caption{Balanced label}
  \end{subfigure}
  \hfill
  \begin{subfigure}[t]{0.48\linewidth}
    \centering
    \begin{tikzpicture}
      \begin{axis}[
        width=0.94\linewidth, height=4.8cm,
        xmin=0.00, xmax=0.04, ymin=5.34, ymax=5.47,
        xlabel={Squared correlation $t = \rho^2$}, ylabel={Moment order $q$},
        xtick={0.00,0.01,0.02,0.03,0.04},
        scaled x ticks=false,
        xticklabel style={/pgf/number format/fixed, /pgf/number format/precision=2},
        ytick={5.34,5.38,5.42,5.46},
        tick label style={font=\scriptsize},
        label style={font=\footnotesize},
        axis lines=left,
        clip=true
      ]
        \addplot[draw=none, fill=shadewarm] coordinates {
          (0.0000000000,5.3581485985) (0.0002222222,5.3586296879) (0.0004444444,5.3591109780) (0.0006666667,5.3595924689) (0.0008888889,5.3600741608)
          (0.0011111111,5.3605560537) (0.0013333333,5.3610381477) (0.0015555556,5.3615204429) (0.0017777778,5.3620029395) (0.0020000000,5.3624856375)
          (0.0022222222,5.3629685370) (0.0024444444,5.3634516382) (0.0026666667,5.3639349412) (0.0028888889,5.3644184461) (0.0031111111,5.3649021529)
          (0.0033333333,5.3653860618) (0.0035555556,5.3658701729) (0.0037777778,5.3663544862) (0.0040000000,5.3668390020) (0.0042222222,5.3673237203)
          (0.0044444444,5.3678086412) (0.0046666667,5.3682937648) (0.0048888889,5.3687790912) (0.0051111111,5.3692646206) (0.0053333333,5.3697503530)
          (0.0055555556,5.3702362885) (0.0057777778,5.3707224273) (0.0060000000,5.3712087694) (0.0062222222,5.3716953150) (0.0064444444,5.3721820642)
          (0.0066666667,5.3726690171) (0.0068888889,5.3731561737) (0.0071111111,5.3736435343) (0.0073333333,5.3741310988) (0.0075555556,5.3746188674)
          (0.0077777778,5.3751068403) (0.0080000000,5.3755950175) (0.0082222222,5.3760833991) (0.0084444444,5.3765719852) (0.0086666667,5.3770607760)
          (0.0088888889,5.3775497715) (0.0091111111,5.3780389719) (0.0093333333,5.3785283773) (0.0095555556,5.3790179877) (0.0097777778,5.3795078033)
          (0.0100000000,5.3799978242) (0.0102222222,5.3804880505) (0.0104444444,5.3809784823) (0.0106666667,5.3814691198) (0.0108888889,5.3819599629)
          (0.0111111111,5.3824510119) (0.0113333333,5.3829422668) (0.0115555556,5.3834337277) (0.0117777778,5.3839253949) (0.0120000000,5.3844172682)
          (0.0122222222,5.3849093480) (0.0124444444,5.3854016342) (0.0126666667,5.3858941270) (0.0128888889,5.3863868265) (0.0131111111,5.3868797329)
          (0.0133333333,5.3873728461) (0.0135555556,5.3878661663) (0.0137777778,5.3883596937) (0.0140000000,5.3888534284) (0.0142222222,5.3893473704)
          (0.0144444444,5.3898415198) (0.0146666667,5.3903358768) (0.0148888889,5.3908304415) (0.0151111111,5.3913252140) (0.0153333333,5.3918201944)
          (0.0155555556,5.3923153827) (0.0157777778,5.3928107792) (0.0160000000,5.3933063840) (0.0162222222,5.3938021970) (0.0164444444,5.3942982185)
          (0.0166666667,5.3947944486) (0.0168888889,5.3952908873) (0.0171111111,5.3957875348) (0.0173333333,5.3962843911) (0.0175555556,5.3967814565)
          (0.0177777778,5.3972787310) (0.0180000000,5.3977762147) (0.0182222222,5.3982739077) (0.0184444444,5.3987718101) (0.0186666667,5.3992699221)
          (0.0188888889,5.3997682438) (0.0191111111,5.4002667752) (0.0193333333,5.4007655164) (0.0195555556,5.4012644677) (0.0197777778,5.4017636291)
          (0.0200000000,5.4022630006) (0.0202222222,5.4027625825) (0.0204444444,5.4032623748) (0.0206666667,5.4037623777) (0.0208888889,5.4042625912)
          (0.0211111111,5.4047630155) (0.0213333333,5.4052636506) (0.0215555556,5.4057644967) (0.0217777778,5.4062655539) (0.0220000000,5.4067668223)
          (0.0222222222,5.4072683021) (0.0224444444,5.4077699932) (0.0226666667,5.4082718959) (0.0228888889,5.4087740103) (0.0231111111,5.4092763364)
          (0.0233333333,5.4097788744) (0.0235555556,5.4102816243) (0.0237777778,5.4107845864) (0.0240000000,5.4112877607) (0.0242222222,5.4117911473)
          (0.0244444444,5.4122947463) (0.0246666667,5.4127985579) (0.0248888889,5.4133025821) (0.0251111111,5.4138068191) (0.0253333333,5.4143112690)
          (0.0255555556,5.4148159318) (0.0257777778,5.4153208078) (0.0260000000,5.4158258970) (0.0262222222,5.4163311995) (0.0264444444,5.4168367155)
          (0.0266666667,5.4173424450) (0.0268888889,5.4178483881) (0.0271111111,5.4183545451) (0.0273333333,5.4188609160) (0.0275555556,5.4193675008)
          (0.0277777778,5.4198742998) (0.0280000000,5.4203813130) (0.0282222222,5.4208885405) (0.0284444444,5.4213959825) (0.0286666667,5.4219036391)
          (0.0288888889,5.4224115103) (0.0291111111,5.4229195964) (0.0293333333,5.4234278973) (0.0295555556,5.4239364133) (0.0297777778,5.4244451444)
          (0.0300000000,5.4249540908) (0.0302222222,5.4254632525) (0.0304444444,5.4259726297) (0.0306666667,5.4264822225) (0.0308888889,5.4269920310)
          (0.0311111111,5.4275020553) (0.0313333333,5.4280122955) (0.0315555556,5.4285227518) (0.0317777778,5.4290334242) (0.0320000000,5.4295443129)
          (0.0322222222,5.4300554180) (0.0324444444,5.4305667396) (0.0326666667,5.4310782778) (0.0328888889,5.4315900328) (0.0331111111,5.4321020045)
          (0.0333333333,5.4326141933) (0.0335555556,5.4331265991) (0.0337777778,5.4336392221) (0.0340000000,5.4341520624) (0.0342222222,5.4346651201)
          (0.0344444444,5.4351783953) (0.0346666667,5.4356918882) (0.0348888889,5.4362055989) (0.0351111111,5.4367195274) (0.0353333333,5.4372336739)
          (0.0355555556,5.4377480385) (0.0357777778,5.4382626214) (0.0360000000,5.4387774225) (0.0362222222,5.4392924422) (0.0364444444,5.4398076804)
          (0.0366666667,5.4403231372) (0.0368888889,5.4408388129) (0.0371111111,5.4413547075) (0.0373333333,5.4418708211) (0.0375555556,5.4423871538)
          (0.0377777778,5.4429037058) (0.0380000000,5.4434204772) (0.0382222222,5.4439374681) (0.0384444444,5.4444546785) (0.0386666667,5.4449721087)
          (0.0388888889,5.4454897588) (0.0391111111,5.4460076287) (0.0393333333,5.4465257188) (0.0395555556,5.4470440290) (0.0397777778,5.4475625596)
          (0.0400000000,5.4480813105) (0.0400000000,5.4700000000) (0.0000000000,5.4700000000)
        } -- cycle;
        \addplot[thick, accent] coordinates {
          (0.0000000000,5.3581485985) (0.0002222222,5.3586296879) (0.0004444444,5.3591109780) (0.0006666667,5.3595924689) (0.0008888889,5.3600741608)
          (0.0011111111,5.3605560537) (0.0013333333,5.3610381477) (0.0015555556,5.3615204429) (0.0017777778,5.3620029395) (0.0020000000,5.3624856375)
          (0.0022222222,5.3629685370) (0.0024444444,5.3634516382) (0.0026666667,5.3639349412) (0.0028888889,5.3644184461) (0.0031111111,5.3649021529)
          (0.0033333333,5.3653860618) (0.0035555556,5.3658701729) (0.0037777778,5.3663544862) (0.0040000000,5.3668390020) (0.0042222222,5.3673237203)
          (0.0044444444,5.3678086412) (0.0046666667,5.3682937648) (0.0048888889,5.3687790912) (0.0051111111,5.3692646206) (0.0053333333,5.3697503530)
          (0.0055555556,5.3702362885) (0.0057777778,5.3707224273) (0.0060000000,5.3712087694) (0.0062222222,5.3716953150) (0.0064444444,5.3721820642)
          (0.0066666667,5.3726690171) (0.0068888889,5.3731561737) (0.0071111111,5.3736435343) (0.0073333333,5.3741310988) (0.0075555556,5.3746188674)
          (0.0077777778,5.3751068403) (0.0080000000,5.3755950175) (0.0082222222,5.3760833991) (0.0084444444,5.3765719852) (0.0086666667,5.3770607760)
          (0.0088888889,5.3775497715) (0.0091111111,5.3780389719) (0.0093333333,5.3785283773) (0.0095555556,5.3790179877) (0.0097777778,5.3795078033)
          (0.0100000000,5.3799978242) (0.0102222222,5.3804880505) (0.0104444444,5.3809784823) (0.0106666667,5.3814691198) (0.0108888889,5.3819599629)
          (0.0111111111,5.3824510119) (0.0113333333,5.3829422668) (0.0115555556,5.3834337277) (0.0117777778,5.3839253949) (0.0120000000,5.3844172682)
          (0.0122222222,5.3849093480) (0.0124444444,5.3854016342) (0.0126666667,5.3858941270) (0.0128888889,5.3863868265) (0.0131111111,5.3868797329)
          (0.0133333333,5.3873728461) (0.0135555556,5.3878661663) (0.0137777778,5.3883596937) (0.0140000000,5.3888534284) (0.0142222222,5.3893473704)
          (0.0144444444,5.3898415198) (0.0146666667,5.3903358768) (0.0148888889,5.3908304415) (0.0151111111,5.3913252140) (0.0153333333,5.3918201944)
          (0.0155555556,5.3923153827) (0.0157777778,5.3928107792) (0.0160000000,5.3933063840) (0.0162222222,5.3938021970) (0.0164444444,5.3942982185)
          (0.0166666667,5.3947944486) (0.0168888889,5.3952908873) (0.0171111111,5.3957875348) (0.0173333333,5.3962843911) (0.0175555556,5.3967814565)
          (0.0177777778,5.3972787310) (0.0180000000,5.3977762147) (0.0182222222,5.3982739077) (0.0184444444,5.3987718101) (0.0186666667,5.3992699221)
          (0.0188888889,5.3997682438) (0.0191111111,5.4002667752) (0.0193333333,5.4007655164) (0.0195555556,5.4012644677) (0.0197777778,5.4017636291)
          (0.0200000000,5.4022630006) (0.0202222222,5.4027625825) (0.0204444444,5.4032623748) (0.0206666667,5.4037623777) (0.0208888889,5.4042625912)
          (0.0211111111,5.4047630155) (0.0213333333,5.4052636506) (0.0215555556,5.4057644967) (0.0217777778,5.4062655539) (0.0220000000,5.4067668223)
          (0.0222222222,5.4072683021) (0.0224444444,5.4077699932) (0.0226666667,5.4082718959) (0.0228888889,5.4087740103) (0.0231111111,5.4092763364)
          (0.0233333333,5.4097788744) (0.0235555556,5.4102816243) (0.0237777778,5.4107845864) (0.0240000000,5.4112877607) (0.0242222222,5.4117911473)
          (0.0244444444,5.4122947463) (0.0246666667,5.4127985579) (0.0248888889,5.4133025821) (0.0251111111,5.4138068191) (0.0253333333,5.4143112690)
          (0.0255555556,5.4148159318) (0.0257777778,5.4153208078) (0.0260000000,5.4158258970) (0.0262222222,5.4163311995) (0.0264444444,5.4168367155)
          (0.0266666667,5.4173424450) (0.0268888889,5.4178483881) (0.0271111111,5.4183545451) (0.0273333333,5.4188609160) (0.0275555556,5.4193675008)
          (0.0277777778,5.4198742998) (0.0280000000,5.4203813130) (0.0282222222,5.4208885405) (0.0284444444,5.4213959825) (0.0286666667,5.4219036391)
          (0.0288888889,5.4224115103) (0.0291111111,5.4229195964) (0.0293333333,5.4234278973) (0.0295555556,5.4239364133) (0.0297777778,5.4244451444)
          (0.0300000000,5.4249540908) (0.0302222222,5.4254632525) (0.0304444444,5.4259726297) (0.0306666667,5.4264822225) (0.0308888889,5.4269920310)
          (0.0311111111,5.4275020553) (0.0313333333,5.4280122955) (0.0315555556,5.4285227518) (0.0317777778,5.4290334242) (0.0320000000,5.4295443129)
          (0.0322222222,5.4300554180) (0.0324444444,5.4305667396) (0.0326666667,5.4310782778) (0.0328888889,5.4315900328) (0.0331111111,5.4321020045)
          (0.0333333333,5.4326141933) (0.0335555556,5.4331265991) (0.0337777778,5.4336392221) (0.0340000000,5.4341520624) (0.0342222222,5.4346651201)
          (0.0344444444,5.4351783953) (0.0346666667,5.4356918882) (0.0348888889,5.4362055989) (0.0351111111,5.4367195274) (0.0353333333,5.4372336739)
          (0.0355555556,5.4377480385) (0.0357777778,5.4382626214) (0.0360000000,5.4387774225) (0.0362222222,5.4392924422) (0.0364444444,5.4398076804)
          (0.0366666667,5.4403231372) (0.0368888889,5.4408388129) (0.0371111111,5.4413547075) (0.0373333333,5.4418708211) (0.0375555556,5.4423871538)
          (0.0377777778,5.4429037058) (0.0380000000,5.4434204772) (0.0382222222,5.4439374681) (0.0384444444,5.4444546785) (0.0386666667,5.4449721087)
          (0.0388888889,5.4454897588) (0.0391111111,5.4460076287) (0.0393333333,5.4465257188) (0.0395555556,5.4470440290) (0.0397777778,5.4475625596)
          (0.0400000000,5.4480813105)
        };
        \addplot[only marks, mark=*, mark size=1.6pt, accent] coordinates {
          (0.0000000000,5.3581485985)
        };
        \node[font=\footnotesize, accent] at (axis cs:0.010,5.438) {Two-bit AND};
        \node[font=\footnotesize] at (axis cs:0.027,5.376) {Dictator};
      \end{axis}
    \end{tikzpicture}
    \caption{Unrestricted prior}
  \end{subfigure}
  \caption{Numerical comparisons between two explicit candidates. (a)~Shaded region where the three-bit majority exceeds the dictator in the one-sided balanced moment $M_q$. (b)~Shaded region where the two-bit AND exceeds the dictator in Tsallis information $I_q$ (Section~\ref{sec:tsallis}); the point at $t=0$ is the limiting crossing $\tau \approx 5.35815$ as $t \downarrow 0$ (at $t=0$ itself all labels yield zero information). Neither plot compares these candidates against other functions.}
  \label{fig:crossings}
\end{figure}

For three-bit majority, the two posterior values above $1/2$ are $v = \tfrac{1}{4}(2+3\rho-\rho^3)$ (multiplicity $1$) and $w = \tfrac{1}{4}(2+\rho+\rho^3)$ (multiplicity $3$), giving
\[
  M_q(\mathcal{H}) = \frac{1}{8}\bigl(B_q^{\mathrm{sym}}(v) + 3 B_q^{\mathrm{sym}}(w)\bigr), \qquad B_q^{\mathrm{sym}}(z) = z^q + (1-z)^q.
\]
The fact that $\mathcal{H}$ beats dictators at $q = 10$ goes back to Mossel and O'Donnell~\cite{MosselODonnell2005}: at $q = 10$ and $\rho = 1/2$, the exact excess is $M_{10}(\mathcal{H}) - D_{10} = 298{,}847{,}279{,}985 / 1{,}125{,}899{,}906{,}842{,}624 > 0$. The companion preprint~\cite[Th.~1.2]{Ky2026Higher} certifies the critical tangency $G = \partial_\rho G = 0$ for $G(q,\rho) = D_q - M_q(\mathcal{H})$ at $(q_*,\rho_3) \approx (9.861349946653405,\, 0.498700520986930)$, illustrated in Figure~\ref{fig:crossings}(a).

In dimension three, all other balanced competitors can be excluded analytically, while the upper bound in~\eqref{eq:bal_env} holds in every dimension from $L^1$ contraction of $T_\rho$ and the Lipschitz constant $q \le 10$ of $z \mapsto z^q$ on $[0,1]$ (Appendix~\ref{app:orders}).

\begin{proposition}[Three input bits]
  \label{prop:three_bits}
  For every strictly convex $\Psi$ on $[0,1]$ and every $0 < \rho < 1$, each maximizer of $\E\Psi(Z_f)$ over balanced indicators on three bits belongs to $\mathcal{D} \cup \mathcal{H}$. In particular, Conjecture~\ref{conj:13} holds for $n = 3$.
\end{proposition}

Moreover, for any fixed competitor $f \notin \mathcal{D}$, the orders $q$ at which $f$ does not beat a dictator always form a single interval containing $2$ (Appendix~\ref{app:orders}). Let $V$ assign mass $1/2$ to each of $\varepsilon = (1-\rho)/2$ and $1-\varepsilon$, and take $U = Z_f$ (one-sided test) or $U \in \{Z_f, 1-Z_f\}$ with an independent fair coin (symmetric test).

\begin{proposition}[Comparison across orders]
  \label{prop:across_orders}
  Fix $0 < \rho < 1$ and a balanced indicator $f \notin \mathcal{D}$ on a finite cube. For either choice of $U$, the set of $q > 0$ satisfying $\E P_q(U) \le \E P_q(V)$ is an interval containing $2$ in its interior. Its upper endpoint is finite if and only if $\max U > 1 - \varepsilon$, in which case it is the unique equality order above $2$.
\end{proposition}

Following the interpolation questions of~\cite{Yu2023,Yu2026Local,BarnesOzgur2020,JavanmardEtAl2026}, the proof in Appendix~\ref{app:orders} uses the integrated upper tails $\E[(U-v)_+]$ and $\E[(V-v)_+]$ characterizing convex order~\cite{ShakedShanthikumar2007}: because their difference is convex on $[\varepsilon, 1-\varepsilon]$ and nonnegative outside, integrating against $v^{q-2}$ severely restricts sign changes.

For Conjecture~\ref{conj:14}, an exhaustive integer calculation in Supplement~II.12 over all $4{,}620{,}821$ balanced completions in dimension $n = 5$ (without assuming monotonicity) establishes the sharp bound $|\E[W^3]| \le \frac{27}{34} t\delta$ for $n \le 5$ and $0 \le t \le 1$. In arbitrary dimension, however, the constant must rise to $1$, as shown by the small-noise theorem in Supplement~II.11:

\begin{theorem}[Asymmetry at small noise]
  \label{thm:small_noise_asym}
  For each fixed $q > 1$, both deficits $d_1(q)$ and $d_0(q)$ are strictly positive for $\rho$ sufficiently close to $1$, uniformly over all balanced indicators $f \notin \mathcal{D}$ in all dimensions. Furthermore,
  \[
    \lim_{\rho \uparrow 1}\sup_{n,\, f \notin \mathcal{D}} \frac{|d_1(q) - d_0(q)|}{d_1(q) + d_0(q)} = \frac{|q-2|}{q}.
  \]
  Along any sequence of balanced indicators with $t \uparrow 1$ and $n(1-t) \to m < \infty$,
  \[
    \limsup \frac{|\E[W^3]|}{t\delta} \le 1 - e^{-m}.
  \]
\end{theorem}

At $q = 3$, the first limit shows that the constant $1$ in~\eqref{eq:cubic_asym} cannot be improved uniformly in dimension, while the second shows that approaching equality as $t \uparrow 1$ requires $n(1-t) \to \infty$.

%----------------------------------------------------------------------
\subsection{Infinite Dimension Transitions at Order 94}
\label{sec:maj94}

We now ask whether the number of relevant coordinates of an optimal balanced function can grow without bound as the correlation $\rho$ varies at a fixed moment order $q$. For a balanced sign $g$, rescale the moment by setting
\[
  V_q(g, \rho) = \E\bigl[(1 + T_\rho g)^q\bigr] = 2^q M_q\bigl((1+g)/2\bigr).
\]
For odd $j$, let $V_{q,j}(\rho)$ denote $V_q(g,\rho)$ for the majority on $j$ signs, and define the Gaussian comparison value and the majority envelope by
\[
  V_{q,\infty}(\rho) = \E\!\left[\left(2\Phi\!\left(\frac{\rho G}{\sqrt{1-\rho^2}}\right)\right)^q\right], \qquad
  U_q^{\mathrm{maj}}(\rho) = \sup_{j \in \{1,3,5,\dots,\infty\}} V_{q,j}(\rho),
\]
where $G \sim \mathcal{N}(0,1)$ and $V_{q,j}(\rho) \to V_{q,\infty}(\rho)$ as $j \to \infty$ through odd integers for every integer $q \ge 1$.

\begin{conjecture}[Majorities at order $94$]
  \label{conj:15}
  There exist $\epsilon > 0$ and $\rho_*$ satisfying
  \begin{equation}
    \label{eq:rstar}
    0.0245648729516223 < \rho_* < 0.0245648729516224
  \end{equation}
  such that the supremum over all finite cubes and all balanced signs satisfies
  \[
    \sup_{n, g} V_{94}(g, \rho) =
    \begin{cases}
      U_{94}^{\mathrm{maj}}(\rho), & \rho_* - \epsilon < \rho < \rho_*, \\
      V_{94,\infty}(\rho), & \rho_* < \rho < \rho_* + \epsilon.
    \end{cases}
  \]
  On $(\rho_* - \epsilon, \rho_*)$, every maximizer is a majority on an odd subset of signed coordinates.
\end{conjecture}

The mechanism behind an infinite sequence of dimension transitions lies in the asymptotic expansion of $V_{q,j}(\rho)$ as $j \to \infty$. Near $\rho_*$, the leading $O(j^{-1})$ correction to the Gaussian limit vanishes, while the second-order $O(j^{-2})$ correction is negative, favoring a finite optimal size $j_{\mathrm{opt}}(\rho)$ that diverges as $\rho \uparrow \rho_*$. More precisely, for integer $q \ge 2$ and odd $j \to \infty$, Lemma~V.1.1 of the Supplement gives
\[
  V_{q,j}(\rho) - V_{q,\infty}(\rho) = \frac{\Acoef_q(\rho)}{j} + \frac{\Bcoef_q(\rho)}{j^2} + \frac{\Ccoef_q(\rho)}{j^3} + \frac{\Dcoef_q(\rho)}{j^4} + O(j^{-5}),
\]
uniformly on compact subintervals of $(0,1)$ and remaining valid after one derivative in $\rho$ (for $q = 1$, both sides vanish identically; Supplement~II.16 gives the Gaussian limit and finite-majority recurrence). For real $q$ near $94.692$, $\Acoef_q(\rho)$ and $\Bcoef_q(\rho)$ extend via the Gaussian integrals in Supplement~II.19, and we define the third-order coefficient by
\[
  \Ccoef_q(\rho) = \lim_{\substack{j\to\infty \\ j\text{ odd}}} j^3\!\left(V_{q,j}(\rho) - V_{q,\infty}(\rho) - \frac{\Acoef_q(\rho)}{j} - \frac{\Bcoef_q(\rho)}{j^2}\right)
\]
whenever the limit exists.

\begin{conjecture}[Critical real order]
  \label{conj:16}
  The system $\Acoef_q(\rho) = \Bcoef_q(\rho) = 0$ has a unique solution $(q_\dagger, \rho_\dagger)$ near $(94.69194,\, 0.024373743)$. Along the nearby branch $\rho_0(q)$ where $\Acoef_q$ crosses zero with negative slope in $\rho$, $\Bcoef_q(\rho_0(q))$ changes sign from negative to positive as $q$ increases through $q_\dagger$. At $(q_\dagger,\rho_\dagger)$, $\Ccoef_{q_\dagger}(\rho_\dagger)$ exists and is strictly negative, and at order $q_\dagger$ any optimal majority size satisfies
  \[
    j_{\mathrm{opt}}(\rho) \sim c_\dagger (\rho_\dagger - \rho)^{-1/2} \qquad \text{as } \rho \uparrow \rho_\dagger, \quad c_\dagger > 0.
  \]
\end{conjecture}

The exponent $-1/2$ arises from balancing the first and third terms of the expansion when $\Bcoef$ vanishes, whereas at order $q = 94$ the nonvanishing second term $\Bcoef_{94}(\rho_*) < 0$ produces the scaling $(\rho_* - \rho)^{-1}$. To compare arbitrary balanced signs at this second-order scale, recall that $\mathcal{D}_4(g) = \sum_i (a_i/\|a\|_2)^4$ (for $a \neq 0$) equals $1/j$ for a $j$-bit majority, so its reciprocal measures the effective number of first-level coordinates.

\begin{conjecture}[Second-order rigidity]
  \label{conj:17}
  Along every sequence of balanced signs $g$ with $\|a\|_2 \to \sqrt{2/\pi}$ and $\|a\|_\infty \to 0$,
  \[
    \limsup \frac{V_{94}(g, \rho_*) - V_{94,\infty}(\rho_*)}{\mathcal{D}_4(g)^2} \le \Bcoef_{94}(\rho_*) < 0.
  \]
  If the quotient converges to $\Bcoef_{94}(\rho_*)$, then there exist odd majorities $h_j$ on $j$ signed coordinates such that $j\mathcal{D}_4(g) \to 1$ and $\Prob(g \neq h_j) = o(\mathcal{D}_4(g)^{3/2})$.
\end{conjecture}

Equality to second order would thus recover both the support size $j$ and the majority function itself, whereas a first-order limit leaves all sufficiently large odd sizes indistinguishable.

\paragraph{Partial Results and Evidence.}
Within the majority family, Theorem~V.0.1 of the Supplement locates a zero $\rho_*$ of $\Acoef_{94}$ in~\eqref{eq:rstar}, proves that every finite odd majority is strictly below $V_{94,\infty}(\rho_*)$ at $\rho_*$, and establishes that immediately to the left of $\rho_*$, each sufficiently large odd size $j$ is the unique maximizer among all majorities on a nonempty interval, with transitions from $j$ to $j+2$ occurring at $\rho_j$ satisfying
\[
  \rho_* - \rho_j \sim \frac{2\Bcoef_{94}(\rho_*)}{\Acoef_{94}'(\rho_*)\, j}.
\]
Conjecture~\ref{conj:15} would therefore force the number of relevant coordinates of any balanced optimizer to scale as a positive constant times $(\rho_* - \rho)^{-1}$ (Supplement~II.20). Moreover, the interval arithmetic bounds in Supplement~V.2 show that $\Bcoef_q$ changes sign between orders $94$ and $95$: on $J_{94} = [0.024564872951,\, 0.024564872952]$ and $J_{95} = [0.024289604403,\, 0.024289604404]$, one has $-320 < \Acoef_k' < -290$, with $\Bcoef_{94} < -0.00146$ on $J_{94}$ and $\Bcoef_{95} > 0.00064$ on $J_{95}$ (which excludes all sufficiently large finite majorities at order $95$ near the zero of $\Acoef_{95}$). The real-order contact $(q_\dagger, \rho_\dagger)$ in Conjecture~\ref{conj:16} comes from numerical quadrature; neither uniqueness nor the sign of $\Ccoef_{q_\dagger}(\rho_\dagger)$ follows from the two integer-order bounds.

Beyond the majority family, two partial results support Conjectures~\ref{conj:15} and~\ref{conj:17}:
\begin{itemize}
  \item For $0.02450 \le \rho \le 0.02465$ and $n \le 8$, all order-$94$ maximizers among balanced signs are signed odd majorities (Supplement, Proposition~V.5.3).
  \item For any fixed bandwidth $b$ and sufficiently large $n$, every balanced sign $g(x,z)$ that agrees with $\sgn(\sum_{i=1}^n x_i)$ whenever $|\sum_{i=1}^n x_i| > b$ (and may use any finite number of auxiliary signs $z$ on the middle layers) satisfies $V_{94}(g,\rho) \le U_{94}^{\mathrm{maj}}(\rho)$ in a neighborhood of $\rho_*$ (Supplement, Theorem~V.5.1), and also satisfies the second-order rigidity conclusion of Conjecture~\ref{conj:17} (Supplement~V.5). Handling bandwidths $b$ growing with $n$ remains the key open barrier.
\end{itemize}

%======================================================================
\section{Rare Events, Single-Bias Limits, and Gaussian Comparisons}
\label{sec:rare}
%======================================================================

We now turn to the rare-event regime, in which the measure $a = \Prob(A)$ of a Boolean event $A \subset \{-1,1\}^n$ vanishes ($a \downarrow 0$) while the bit-flip probability $\varepsilon$ scales inversely with the entropy deficit $L = \log(1/a)$, so that $\varepsilon L$ converges to a positive constant. In this limit, subcubes, Hamming balls, and Gaussian halfspaces exhibit sharply distinct centroid norms and return probabilities, leading to a unified variational problem over \emph{entropy profiles}.

\subsection{Centroid--Return Trade-offs and Multi-Time Observations}
\label{sec:centroid}

At small prescribed measure $a = \Prob(A) \downarrow 0$ with $L = \log(1/a)$ and arbitrary dimension $n$, a subcube and a Hamming ball can have markedly different centroids. To study how strongly a constraint on the centroid governs the probability of returning to $A$ under noise, define, for fixed $t > 0$,
\[
  B(A) = \frac{W_1(\1_A)}{a^2 L}, \qquad
  R_t(A) = \frac{\E\bigl[(T_{1-2t/L}\1_A)^2\bigr]}{a}.
\]
In terms of the conditional coordinate means $m_i = \E[X_i \mid A]$, we have $B(A) = L^{-1}\sum_i m_i^2$. By the semigroup property of $T_\rho$, $R_t(A)$ is the probability of returning to $A$ from a uniform point in $A$ after independently flipping each sign with probability $2(t/L)(1-t/L)$ (retaining the exact flip probability $t/L$ in $T_{1-2t/L}$ matters for the finite-density correction below). The normalization of $B(A)$ matches Chang's level-one inequality~\cite{Chang2002,Yu2026AvgDist}: writing
\[
  J(y) = \frac{1}{2}\bigl[(1+y)\log(1+y) + (1-y)\log(1-y)\bigr]
\]
for the relative entropy of a sign of mean $y \in [0,1]$ relative to a fair sign, the entropy chain rule and convexity give $\sum_i J(|m_i|) \le L$. Since $J(y) \ge y^2/2$, it follows that $B(A) \le 2$. While refined hypercontractive bounds~\cite{PolyanskiySamorodnitsky2019,LevhariSamorodnitsky2022} also control noise averages of concentrated sets, our goal here is a sharp joint bound coupling $B(A)$ and $R_t(A)$ for the same event.

A canonical family of test events is given by Hamming balls on $N$ coordinates containing at least $\lceil N(1+y)/2\rceil$ positive signs, where $0 < y < 1$. For such a ball, each coordinate has conditional mean approaching $y$ and $L/N \to J(y)$, so $B(A)$ converges to $W(y) = y^2/J(y)$ (extended continuously by $W(0)=2$). Meanwhile, the numbers of positive and negative signs flipped in the return experiment converge to independent Poisson variables $N_\pm \sim \Pois(t(1\pm y)/J(y))$, and averaging over the initial distance to the boundary yields the limiting return probability
\[
  F_t(y) = \Prob(N_+ = N_-) + 2\Prob(N_+ < N_-),
\]
with continuous endpoints $F_t(0) = 2\Phi(-2\sqrt{t})$ (Gaussian halfspace) and $F_t(1) = e^{-2t/\log 2}$ (subcube).

Introducing a Lagrange multiplier $\gamma > 0$ for the centroid defines the scalar objective $U_{t,\gamma}(y) = F_t(y) + \gamma W(y)$, whose maximum over $y \in [0,1]$ determines the leading optimum over rare events (Theorem~\ref{thm:joint_opt} below). Conjecture~\ref{conj:18} predicts the sharp rate at which finite-density Boolean events can approach this limit.

\begin{conjecture}[First correction at finite density]
  \label{conj:18}
  Fix $t, \gamma > 0$, and suppose $U_{t,\gamma}$ has a unique global maximizer $y \in (0,1)$ with $U_{t,\gamma}''(y) < 0$. Then every sequence of rare events $A$ with $a = \Prob(A) \downarrow 0$ satisfies
  \[
    \liminf_{a \downarrow 0} \frac{L}{\log L}\Bigl[U_{t,\gamma}(y) - R_t(A) - \gamma B(A)\Bigr]
    \ge \frac{1}{2}\Bigl[\gamma W(y) + t\,\partial_t F_t(y)\Bigr].
  \]
\end{conjecture}

The proposed right-hand side is attained by Hamming balls; because its two terms have opposite signs, an upper bound on the centroid alone does not preclude a larger return probability at the $(\log L)/L$ scale.

Alternatively, an interior bias $y \in (0,1)$ can be selected without a centroid reward ($\gamma = 0$) by observing the same event at several distinct noise levels $t_1 < \cdots < t_k$.

\begin{conjecture}[Number of interior maxima]
  \label{conj:19}
  For every integer $k \ge 1$, every $0 < t_1 < \cdots < t_k$, and all weights $c_1, \dots, c_k > 0$, the function
  \[
    y \longmapsto \sum_{i=1}^k c_i F_{t_i}(y)
  \]
  has at most $k - 1$ distinct local maxima in $(0,1)$.
\end{conjecture}

\paragraph{Partial Results and Evidence.}
Even when the optimal bias differs across observation times $t_1, \dots, t_k$, a single bias suffices to achieve the limiting joint optimum (Supplement~P):

\begin{theorem}[Joint optimum and centroid]
  \label{thm:joint_opt}
  Fix $t_i, c_i > 0$ for $1 \le i \le k$ and $\gamma \ge 0$. Over all sequences of events $(A_n)$ with $\Prob(A_n) \to 0$,
  \[
    \sup_{(A_n)}\limsup_{n\to\infty}\left[\gamma B(A_n) + \sum_{i=1}^k c_i R_{t_i}(A_n)\right]
    = \max_{0\le y\le 1}\left[\gamma W(y) + \sum_{i=1}^k c_i F_{t_i}(y)\right].
  \]
  Moreover, if $\gamma > 0$ and the objective converges to this maximum, then every subsequence has a further subsequence along which
  \[
    \frac{1}{L}\sum_i J(|m_i|)\,\delta_{|m_i|} \Longrightarrow \delta_{y_*}
  \]
  for some maximizing $y_* \in [0,1]$, where $L$ and $m_i$ refer to $A_n$.
\end{theorem}

Thus a positive centroid reward forces the empirical bias distribution of the centroid to concentrate at a single point mass even when multiple biases tie (though different subsequences may select different maximizers). For a single time ($k=1$), a computer-assisted comparison in Supplement~P identifies a critical time $t_0 \in (0.314628651438745,\, 0.314628651438746)$ such that an interior optimum occurs for some $\gamma > 0$ if and only if $0 < t < t_0$; in that range, as $\gamma$ increases past $2t F_t(1)$, the maximizing bias decreases continuously from $1$ until a second threshold where a positive bias ties $0$, above which $y=0$ is uniquely optimal.

The $(\log L)/L$ correction scale in Conjecture~\ref{conj:18} stems from the entropy penalty of maintaining many nonzero coordinate means: if at least $cL$ of the $|m_i|$ lie in $[d, 1-d]$ for fixed $c > 0$ and $0 < d < 1/2$, then $L - \sum_i J(|m_i|) \ge \tfrac{1}{2}\log L - O_{c,d}(1)$. Setting $b_L = (\log L)/(2L)$, Supplement~P expands Hamming balls of fixed bias $y \in (0,1)$ as
\[
  B(A) = (1 - b_L) W(y) + O_y(L^{-1}), \qquad
  R_t(A) = F_t(y) - b_L t\,\partial_t F_t(y) + O_{y,t}(L^{-1}),
\]
confirming sharpness of Conjecture~\ref{conj:18} on balls while leaving the second-order term for arbitrary near-maximizers open.

For Conjecture~\ref{conj:19}, Supplement~R proves via interval covering that for $k = 2$ every positive combination $c_1 F_{t_1} + c_2 F_{t_2}$ has at most one interior local maximum (with strictly negative second derivative when it exists). Conversely, Supplement~Q constructs, for every $k \ge 2$, $k$ distinct times and positive weights where at least $k-1$ interior points and both endpoints maximize the same sum, proving sharpness of the bound $k-1$. Finite grids in Supplement~X test larger $k$ without excluding extrema between grid points. Finally, finiteness of the sum is essential: Supplement~S constructs a continuous probability density $w$ with $w(0) > 0$ such that $\int_0^\infty F_{rt}(y)w(t)\,dt$ changes maximizers infinitely often as $r \downarrow 1$, with exactly two interior biases tying at each transition and both tending to $0$.

%----------------------------------------------------------------------
\subsection{Entropy Profiles and Endpoint Comparisons for Rare Labels}
\label{sec:endpoints}

Unlike the quadratic case, general posterior moments of a rare event cannot be described by a single global coordinate bias: an event of measure $a = \Prob(A) \downarrow 0$ may combine strongly biased coordinates (like a subcube) with many weakly biased ones (like a Hamming ball or Gaussian halfspace). Let the bit-flip probability $\varepsilon$ scale so that $\varepsilon L \to \lambda \in (0,\infty)$, and write $Z = T_{1-2\varepsilon}\1_A$. Already at half order, the two label orientations behave differently: for the complementary label,
\[
  \E[\sqrt{1-Z}] = 1 - \frac{a}{2} - \E[H(Z)], \qquad H(z) = 1 - \frac{z}{2} - \sqrt{1-z},
\]
so minimizing $\E[\sqrt{1-Z}]$ maximizes the convex functional $\E[H(Z)]$, whereas for the rare label we minimize $\E[\sqrt{Z}]$ directly; the two objectives need not share the same extremizer.

To track how the total entropy deficit $L = \log(1/a)$ is distributed across coordinate bias scales, sample uniformly from $A$, reveal the signs sequentially in a fixed order, and let $y_i$ be the absolute conditional mean of sign $i$ given the preceding signs. By the entropy chain rule, $\E[\sum_i J(y_i) \mid A] = L$. When a sign of bias $y \in (0,1)$ is flipped, the log-likelihood shifts by $\pm h(y)$, where
\[
  h = h(y) = \log\frac{1+y}{1-y}, \qquad h(1) = \infty
\]
is the log-odds. Grouping the normalized entropy weights $J(y_i)/L$ according to $h(y_i)$ yields a probability measure $\mu$ on $[0,\infty]$, called an \emph{entropy profile} (chosen arbitrarily if all weights vanish). In the scaling limit $\varepsilon L \to \lambda$, each atom of a finite atomic profile $\mu$ contributes an independent log-likelihood loss $D_\mu$:
\begin{itemize}
  \item an interior mass $d$ at $0 < h < \infty$ (with $y = \tanh(h/2)$) contributes a compound Poisson jump $h(P_+ - P_-)$, where $P_\pm \sim \Pois\bigl(\lambda d(1\pm y)/(2J(y))\bigr)$ are independent;
  \item mass $d$ at $h = 0$ corresponds to infinitely many tiny biases and contributes a Gaussian variable $\mathcal{N}(4\lambda d,\, 8\lambda d)$;
  \item mass $d$ at $h = \infty$ corresponds to fixed coordinates, where any flip destroys the event, setting the loss to $+\infty$ with probability $1 - e^{-\lambda d/\log 2}$ and $0$ otherwise (\emph{killing}).
\end{itemize}
General profiles are defined by weak limits (Supplement~IV, Theorem~IV.1.6). Write $F_\mu(v) = \Prob(D_\mu \le v)$ for $v \in \R$. For any continuous convex test $\Psi$ on $[0,1]$ with $\Psi(0) = \Psi'_+(0) = 0$, define
\[
  \mathcal{R}_{\Psi,\lambda}(\mu) = \int_{\R} e^{-v}\,\Psi\bigl(F_\mu(v)\bigr)\,dv.
\]
Let $U_\lambda = \Phi(G - \sqrt{8\lambda})$ for $G \sim \mathcal{N}(0,1)$ and $b_\lambda = e^{-\lambda/\log 2}$. As evaluated in Appendix~\ref{app:rare}, $\Psi(b_\lambda)$ and $\E[\Psi'(U_\lambda)]$ are precisely the values of $\mathcal{R}_{\Psi,\lambda}$ at the two endpoint profiles $\delta_\infty$ (subcube) and $\delta_0$ (Gaussian halfspace).

\begin{conjecture}[Two endpoints for convex tests]
  \label{conj:20}
  For every $\lambda > 0$ and every profile $\mu$, for $\Psi = H$ and separately for each power $\Psi(z) = z^q$ with $q > 2$,
  \begin{equation}
    \label{eq:two_endpoints}
    \mathcal{R}_{\Psi,\lambda}(\mu) \le \max\bigl\{\Psi(b_\lambda),\, \E[\Psi'(U_\lambda)]\bigr\}.
  \end{equation}
\end{conjecture}

Conjecture~\ref{conj:20} would yield the sharp first-order loss for the complementary label (while permitting a third profile to tie the better endpoint). For power tests of order $q > 0$, $q \neq 1$, we define
\[
  J_q(\mu) =
  \begin{cases}
    +\infty, & 0 < q < 1 \text{ and } \mu(\{\infty\}) > 0, \\
    \displaystyle\int_{\R} e^{-v} F_\mu(v)^q\,dv, & \text{otherwise.}
  \end{cases}
\]
The separate killing convention for $q < 1$ is indispensable: on a subcube, the normalized Boolean moment $\E[Z^q]/a$ diverges for $q < 1$ (Appendix~\ref{app:rare}), whereas plugging its finite-loss distribution blindly into the integral would return the finite value $b_\lambda^q$.

\begin{conjecture}[The rare label at and below half order]
  \label{conj:21}
  For every $\lambda > 0$ and every $0 < q \le 1/2$, the Gaussian profile $\delta_0$ is the unique minimizer of $J_q$. In particular,
  \begin{equation}
    \label{eq:rare_half}
    \min_\mu J_q(\mu) = J_q(\delta_0) = q\,\E[U_\lambda^{q-1}].
  \end{equation}
\end{conjecture}

\paragraph{Partial Results and Evidence.}
Both rare-event problems reduce to bounding the threshold functional $\E[(Z-s)_+] = \max_B\{\Prob(X\in A, Y\in B) - s\Prob(Y\in B)\}$ for $0 < s < 1$. Along a subsequence, a single random profile controls the limiting normalized overlap simultaneously across all $s$; integrating yields the convex upper bound, while writing $\min(Z,s) = Z - (Z-s)_+$ and applying Fatou's lemma yields the concave lower bound, both attained by weighted thresholds (Supplement~IV, Theorems~IV.1.6 and~IV.8.1). Over all sequences $(A_n,\varepsilon_n)$ with $a_n = \Prob(A_n) \to 0$, $\varepsilon_n \log(1/a_n) \to \lambda > 0$, and $Z_n = T_{1-2\varepsilon_n}\1_{A_n}$, one obtains the exact variational identities
\[
  \sup_{(A_n,\varepsilon_n)} \limsup_{n\to\infty}\frac{\E\Psi(Z_n)}{a_n} = \max_\mu \mathcal{R}_{\Psi,\lambda}(\mu), \qquad
  \inf_{(A_n,\varepsilon_n)} \liminf_{n\to\infty}\frac{\E[Z_n^q]}{a_n} = \min_\mu J_q(\mu) \quad (0 < q < 1).
\]
By lower semicontinuity and compactness, uniqueness of the minimizer in Conjecture~\ref{conj:21} would force $\liminf_{a\downarrow 0}\E[Z^q]/a \ge q\,\E[U_\lambda^{q-1}]$ and compel the conditional entropy profiles of any asymptotically optimal sequence to converge in probability to $\delta_0$ under every deterministic reveal order (Supplement~II.3).

At order $q = 2$, the first identity gives the sharp bound $\max\{e^{-2\lambda/\log 2},\, 2\Phi(-2\sqrt{\lambda})\}$, whose two branches cross at $\lambda \simeq 1.366692077$; for $\Psi = H$, the two endpoint candidates in~\eqref{eq:two_endpoints} cross at $\lambda \simeq 1.272455418$, where global optimality over all profiles remains open (Supplement~IV, Theorems~IV.1.3 and~IV.1.7). Supporting Conjecture~\ref{conj:21}, every fixed profile $\nu \neq \delta_0$ satisfies the strict directional derivative bound
\[
  \liminf_{\eta \downarrow 0} \frac{J_q((1-\eta)\delta_0 + \eta\nu) - J_q(\delta_0)}{\eta} > 0
\]
for all $\lambda > 0$ and $0 < q \le 1/2$ (Supplement~IV, Proposition~IV.8.3). Asymptotically, $\delta_0$ uniquely minimizes $J_q$ for sufficiently large $\lambda$ at every $0 < q < 1$, and for each fixed convex test in Conjecture~\ref{conj:20}, $\delta_\infty$ is uniquely optimal for sufficiently small $\lambda$ while $\delta_0$ is uniquely optimal for sufficiently large $\lambda$ (Supplement~IV, Theorems~IV.10.1, IV.10.3, and~IV.11.1), though without explicit thresholds. Finally,~\eqref{eq:two_endpoints} cannot be extended by positive linear combinations: at $\lambda = 1/250$, the point mass at $h = \log(7/3)$ strictly beats both endpoints for $\Psi(z) = z^2 + 0.17 z^{500}$ (Supplement~IV, Proposition~IV.1.11), so even proving~\eqref{eq:two_endpoints} for every power $z^q$ leaves $H$ to be handled separately.

%----------------------------------------------------------------------
\subsection{Single-Bias Optimality and Discontinuous Transitions}
\label{sec:single_bias}

We now separate two distinct questions in the rare-event variational problem: whether mixing multiple biases within a single profile can ever help, and which single bias is optimal. For $q > 0$, $q \neq 1$, define the normalized logarithmic objective
\[
  L_q(\mu) = \frac{\log J_q(\mu)}{1 - q}, \qquad L_q(h) = L_q(\delta_h),
\]
suppressing the dependence on $\lambda$. Because $1-q$ changes sign at $q = 1$, minimizing $L_q$ is equivalent to minimizing $J_q$ for $0 < q < 1$ and maximizing $J_q$ for $q > 1$.

\begin{conjecture}[Single-bias inequality]
  \label{conj:22}
  For every $\lambda > 0$, every $q \in (0,1) \cup (1,2]$, and every entropy profile $\mu$,
  \begin{equation}
    \label{eq:single_bias}
    L_q(\mu) \ge \int_{[0,\infty]} L_q(h)\,d\mu(h),
  \end{equation}
  with equality (when both sides are finite) if and only if $\mu$ is a point mass.
\end{conjecture}

Inequality~\eqref{eq:single_bias} reduces the variational problem over all measures $\mu$ to a one-dimensional optimization $\inf_h L_q(h)$: even when two biases tie, splitting entropy between them incurs a strict penalty. In particular, for $0 < q \le 1/2$, proving $J_q(\delta_h) > q\,\E[U_\lambda^{q-1}]$ for all $0 < h < \infty$ would immediately deduce Conjecture~\ref{conj:21}.

For $1/2 < q < 1$ and fixed $0 < h < \infty$, the first Poisson jumps yield $J_q(\delta_h) - 1 = O_{q,h}(\lambda^q)$ as $\lambda \downarrow 0$, beating the Gaussian excess of order $\sqrt{\lambda}$ (Supplement~T). Conjecture~\ref{conj:23} predicts that this finite-bias advantage disappears via a single discontinuous jump back to the Gaussian profile.

\begin{conjecture}[One discontinuous transition]
  \label{conj:23}
  For each $1/2 < q < 2$, $q \neq 1$, there exists a unique critical time $\lambda_*(q) > 0$ such that
  \[
    \arg\min_\mu L_q(\mu) =
    \begin{cases}
      \{\delta_{h_q(\lambda)}\}, & \lambda < \lambda_*(q), \\
      \{\delta_{h_*},\, \delta_0\}, & \lambda = \lambda_*(q), \\
      \{\delta_0\}, & \lambda > \lambda_*(q),
    \end{cases}
  \]
  where $0 < h_q(\lambda) < \infty$ for $0 < \lambda < \lambda_*(q)$ and $h_q(\lambda) \to h_* \in (0,\infty)$ as $\lambda \uparrow \lambda_*(q)$.
\end{conjecture}

The strictly positive left limit $h_* > 0$ marks a genuine first-order phase transition rather than a continuous drift to $h = 0$. At $\lambda = \lambda_*(q)$, a sequence of events may alternate between the two optimal point masses while any nontrivial mixture suffers a strict loss.

\paragraph{Partial Results and Evidence.}
At order $q = 2$, representing $J_2(\mu)$ via an auxiliary standard Cauchy variable decouples $\max(D, D')$ into a product of exponential transforms, enabling a direct application of Jensen's inequality (Appendix~\ref{app:rare}):

\begin{proposition}[Single-bias optimality at order two]
  \label{prop:order2}
  For every $\lambda > 0$ and $0 \le y \le 1$, $J_2(\delta_{h(y)}) = F_\lambda(y)$, and Conjecture~\ref{conj:22} holds at $q = 2$, including its equality characterization.
\end{proposition}

Extending this bound to a neighborhood of $q = 2$ requires uniformity in both $\lambda$ and $\mu$. Combining the quadratic comparison (Theorem~IV.1.5) with a uniform large-time estimate (Theorem~IV.10.1), Supplement~T proves:

\begin{theorem}[Orders near two]
  \label{thm:near_two}
  There exists an absolute constant $\varepsilon_0 > 0$ such that~\eqref{eq:single_bias} and its equality characterization hold for all $2 - \varepsilon_0 \le q \le 2$ and all $\lambda > 0$. For $2 - \varepsilon_0 < q < 2$, Conjecture~\ref{conj:23} holds. For $2 \le q < 2 + \varepsilon_0$, the only minimizers of $L_q$ are $\delta_\infty$ below the unique crossing of the endpoint values, $\delta_0$ above it, and precisely these two profiles at the crossing.
\end{theorem}

The proof yields no explicit numerical value for $\varepsilon_0$. For every fixed $1 < q < 2$ and $\lambda > 0$, every minimizing profile has bounded support in $[0,\infty)$, and for sufficiently small $\lambda$ the minimizer is unique and supported at a single $h \in (0,\infty)$ (Supplement~T). Notably, local stability of the Gaussian profile does not detect the transition: there exists $q_0 \in (1/2,1)$ such that for every $1/2 < q \le q_0$, $h = 0$ is a strict local minimum of $L_q(h)$ at \emph{every} $\lambda > 0$, yet ties a strictly positive $h$ for the global minimum among point masses at some positive time. Table~\ref{tab:transitions} lists numerical estimates (without interval certificates) from Supplement~T, where a zero local threshold indicates universal local stability of the Gaussian; separately, interval arithmetic certifies strict inequality in~\eqref{eq:single_bias} across $3{,}352$ specified profiles in the conjectured range and $1{,}746$ comparisons above order two. Above $q = 2$, the logarithmic inequality~\eqref{eq:single_bias} eventually fails: at each fixed $\lambda > 0$ and all sufficiently large $q$, an equal mixture of two log-odds near $\log 2$ violates~\eqref{eq:single_bias}, although its $J_q$ remains strictly smaller than the better individual endpoint, leaving Conjecture~\ref{conj:20} intact.

\begin{table}[!htbp]
  \centering
  \caption{Estimated local-stability thresholds and discontinuous transition points among point masses (Supplement~T).}
  \label{tab:transitions}
  \begin{tabular}{@{}cccc@{}}
    \toprule
    $q$ & Local threshold & Candidate $\lambda_*$ & Candidate $h_*$ \\
    \midrule
    $0.60$ & $0$           & $0.00253723$ & $\phantom{0}0.55084$ \\
    $0.90$ & $0.04674170$  & $0.08716559$ & $\phantom{0}1.43749$ \\
    $1.50$ & $0.55668857$  & $0.71573509$ & $\phantom{0}4.74133$ \\
    $1.75$ & $0.69324441$  & $1.12297950$ & $12.42904$ \\
    \bottomrule
  \end{tabular}
\end{table}

%----------------------------------------------------------------------
\subsection{Mixing Jump Sizes and Skellam Comparisons}
\label{sec:skellam}

To isolate the core mechanism behind Conjecture~\ref{conj:22} for $0 < q \le 1/2$, we zoom into the small-time limit $\lambda \downarrow 0$. Set $s = \sqrt{8\lambda}$ and scale the log-odds as $h = s a$ with $a > 0$ fixed. Since $J(\tanh(h/2)) \sim h^2/8$, both Poisson means approach $1/(2a^2)$, and a jump in $D_\mu / s$ has size $a$, while vanishingly small jumps coalesce into a Gaussian component.

We encode the variance allocation across jump sizes by a probability measure $M$ on $[0,\infty)$ via the symmetric finite-variance L\'evy--Khintchine representation~\cite{Sato1999}: let $W_M$ be the infinitely divisible random variable with characteristic exponent
\[
  \log\E[e^{iu W_M}] = \int_{[0,\infty)} k_u(a)\,dM(a), \qquad
  k_u(a) =
  \begin{cases}
    (\cos(au) - 1)/a^2, & a > 0, \\
    -u^2/2, & a = 0.
  \end{cases}
\]
Then $\E[W_M^2] = 1$, $W_{\delta_0}$ is standard normal, and for $a > 0$, $W_{\delta_a}$ is $a$ times a symmetric Skellam variable~\cite{Skellam1946} (the difference of two independent $\Pois(1/(2a^2))$ variables). Crucially, mixing $M$ averages characteristic exponents (i.e., convolves laws) rather than averaging probability distributions. For any real random variable $X$ with distribution function $F_X$ and $0 < q < 1$, define the nonnegative cost
\[
  \Xi_q(X) = \int_{\R} \bigl(F_X(x)^q - F_X(x)\bigr)\,dx,
\]
and write $B_q(a) = \Xi_q(W_{\delta_a})$ and $G_q = B_q(0) = \Xi_q(G)$. By Theorem~IV.9.1 of the Supplement, for $0 < q \le 1/2$,
\[
  \min_\mu J_q(\mu) = 1 + s \inf_M \Xi_q(W_M) + o(s) \qquad \text{as } s \downarrow 0.
\]
Thus the small-time rare-event problem reduces to testing whether combining distinct jump sizes can ever lower $\Xi_q(W_M)$ below the $M$-average of individual costs.

\begin{conjecture}[Skellam comparison]
  \label{conj:24}
  For every probability measure $M$ on $[0,\infty)$,
  \begin{equation}
    \label{eq:skellam}
    \Xi_{1/2}(W_M) \ge \int_{[0,\infty)} B_{1/2}(a)\,dM(a),
  \end{equation}
  with equality if and only if $M$ is a point mass.
\end{conjecture}

Testing on point masses $\delta_a$ confirms that the right-hand side of~\eqref{eq:skellam} is the largest possible lower bound linear in $M$. To measure how far $M$ spreads its variance across distinct jump sizes, we compare squared jump sizes on the variance scale below $1$ and on a relative scale above $1$ via the dispersion functional
\[
  D(M) = \iint_{[0,\infty)^2} \frac{|a^2 - b^2|}{\max\{1, a^2, b^2\}}\,dM(a)\,dM(b),
\]
which measures squared jump differences on the variance scale below $1$ and on a relative scale above $1$, vanishing precisely for point masses.

\begin{conjecture}[Sharp dispersion bound]
  \label{conj:25}
  For every $0 < q \le 1/2$ and every probability measure $M$ on $[0,\infty)$,
  \begin{equation}
    \label{eq:dispersion}
    \Xi_q(W_M) \ge \int_{[0,\infty)} B_q(a)\,dM(a) + \frac{G_q}{48}\,D(M),
  \end{equation}
  and the constant $G_q/48$ is optimal at every order $0 < q \le 1/2$.
\end{conjecture}

Formulating~\eqref{eq:skellam}--\eqref{eq:dispersion} additively avoids subtracting infinite costs. While expanding~\eqref{eq:single_bias} to first order in $s$ recovers~\eqref{eq:skellam} without its equality characterization (Supplement~II.5), the dispersion term in~\eqref{eq:dispersion} would quantify the mixing loss even arbitrarily close to a point mass.

\paragraph{Partial Results and Evidence.}
For compactly supported $M$, let $M^{[s]}$ be its pushforward under $a \mapsto s a$, and let $h(M)$ denote the largest $h > 0$ with $\supp(M) \subset \{h, 2h, \dots\}$ (setting $h(M) = 0$ if no such lattice spacing exists, in particular whenever $M$ has a Gaussian component). Writing $\Delta_q(M) = \Xi_q(W_M) - \int B_q(a)\,dM(a)$ for finite costs, Supplement~U establishes the exact small-scale expansion
\begin{equation}
  \label{eq:small_scale_gap}
  \lim_{s \downarrow 0} \frac{\Delta_q(M^{[s]})}{s^2}
  = \frac{G_q}{24}\!\left(\int a^2\,dM(a) - h(M)^2\right) \qquad (0 < q < 1),
\end{equation}
where $h(M)^2$ captures the arithmetic distinction between commensurable and arbitrarily close incommensurable jump sizes. Appendix~\ref{app:dispersion} deduces the sharpness of $G_q/48$ directly from~\eqref{eq:small_scale_gap}:

\begin{proposition}[The candidate constant]
  \label{prop:disp_const}
  Assuming~\eqref{eq:small_scale_gap}, for every fixed compactly supported $M$ other than a point mass,~\eqref{eq:dispersion} holds strictly for $M^{[s]}$ whenever $s > 0$ is sufficiently small. Moreover, no coefficient larger than $G_q/48$ can hold for all two-point profiles.
\end{proposition}

For $1/2 < q < 1$, sparse-jump asymptotics in Supplement~U rule out any positive universal dispersion coefficient. Conversely, $D(M)$ does not upper-bound $\Delta_{1/2}(M)$: for $M_n = (1 - 1/n)\delta_0 + n^{-2}\sum_{j=1}^n \delta_{2^j}$, one has $D(M_n) \to 0$ whereas $\Delta_{1/2}(M_n) \to 1/\sqrt{6}$ (Supplement~U), showing that a tiny variance share spread across many large jumps can still incur a nonvanishing cost. Numerically, interval arithmetic verifies strict inequality in~\eqref{eq:dispersion} for $9{,}655$ specified profiles at each of $q = 1/2$ and $q = 1/3$, including extreme two-point mixtures such as jump sizes $1/256$ and $2/256$ with weights $32767/32768$ and $1/32768$.

%----------------------------------------------------------------------
\subsection{Cutoff Gaussian Comparisons and Boolean Halfspace Boundaries}
\label{sec:gaussian}

Instead of comparing $W_M$ with an average of its Skellam components, we can compare any symmetric infinitely divisible law directly against the standard normal variable $G$. For a symmetric random variable $X$, folding the integral at zero gives $\Xi_{1/2}(X) = H_X(0)$, where
\[
  H_X(b) = \int_b^\infty \chi\bigl(\Prob(X > x)\bigr)\,dx \quad (b \ge 0), \qquad
  \chi(u) = \sqrt{u} + \sqrt{1-u} - 1.
\]
Increasing the cutoff $b$ progressively excises the central portion of the integral; remarkably, comparing $H_X(b)$ against $H_G(b)$ at \emph{every} cutoff $b \ge 0$ automatically transfers Gaussian optimality to every lower order $0 < q \le 1/2$ (Proposition~\ref{prop:transfer}).

\begin{conjecture}[Gaussian comparison at every cutoff]
  \label{conj:26}
  Every symmetric infinitely divisible random variable $X$ with mean zero and variance one satisfies $H_X(b) \ge H_G(b)$ for all $b \ge 0$, with strict inequality at every finite $b$ unless $X$ is Gaussian.
\end{conjecture}

This probabilistic comparison has a direct Boolean consequence for the small-noise boundary cost of regular halfspaces. Consider a sequence of finite weighted sums with no ties and put
\[
  f = \1_{\{\sum_i w_i X_i > 0\}}, \qquad \sum_i w_i^2 = 1, \qquad \max_i |w_i| \to 0,
\]
so that the linear form converges to a standard normal. Letting the bit-flip probability $\varepsilon \downarrow 0$ jointly with $\max_i |w_i| \to 0$, define the normalized boundary cost
\[
  B_\varepsilon = \frac{\E\bigl[\sqrt{T_{1-2\varepsilon} f}\bigr] - 1/2}{\sqrt{\varepsilon}}, \qquad
  c_G = \sqrt{2/\pi}\, G_{1/2}.
\]
Because individual weights of size $\sqrt{\varepsilon}$ or larger already influence the posterior at this scale, we measure the aggregate contribution of large weights using $\Lambda(v) = \int_0^\infty \sqrt{\#\{i : |v_i| > s\}}\,ds$.

\begin{conjecture}[Boundary of a regular halfspace]
  \label{conj:27}
  For every sequence of regular halfspaces as above, $\liminf B_\varepsilon \ge c_G$. Moreover, $B_\varepsilon \to c_G$ if and only if, for every $\eta > 0$,
  \[
    \Lambda\bigl((w_i)_{|w_i| > \eta\sqrt{\varepsilon}}\bigr) \longrightarrow 0.
  \]
\end{conjecture}

Whereas the invariance principle for low-influence functions~\cite{MosselODonnellOleszkiewicz2010} and robust Gaussian noise stability~\cite{MosselNeeman2015} address fixed noise, the joint limit $\varepsilon \downarrow 0$ in Conjecture~\ref{conj:27} separates convergence of the linear form from convergence of its boundary cost, requiring explicit control over weights exceeding the noise scale $\sqrt{\varepsilon}$.

\paragraph{Partial Results and Evidence.}
Appendix~\ref{app:dispersion} proves the transfer from cutoff comparisons at $q = 1/2$ to all smaller orders via truncation and a concave change of variables:

\begin{proposition}[Transfer to lower orders]
  \label{prop:transfer}
  Let $X$ be symmetric about zero. If $H_X(b) \ge H_G(b)$ for all $b \ge 0$, then for every $0 < q \le 1/2$,
  \[
    \Xi_q(X) \ge G_q + c_q\bigl(\Xi_{1/2}(X) - G_{1/2}\bigr), \qquad
    c_q = 4q(1-q) 2^{1/2-q}.
  \]
\end{proposition}

Conjecture~\ref{conj:26} would therefore yield unique Gaussian optimality simultaneously across all $0 < q \le 1/2$. For a single positive jump size ($M = \delta_a$), the computer-assisted proof in Appendix~V of the Supplement establishes $H_{W_{\delta_a}}(b) > H_G(b)$ for all $b \ge 0$, and the same section proves Conjecture~\ref{conj:26} analytically for all Gaussian scale mixtures. Setting $r(M) = \int \min(a^2,1)\,dM(a)$, Supplement~W further proves strict inequality for $0 < r(M) < \eta$ at all cutoffs and for all $M \neq \delta_0$ at $b \ge b_0$ (for some $\eta > 0$ and finite $b_0$), confining any hypothetical counterexample to bounded jump sizes, $b \le b_0$, and $r(M) \ge \eta$ (though without bounding the number of jump sizes).

Connecting to Conjecture~\ref{conj:27}, Theorem~VI.1.2 of the Supplement proves $B_{1/2}(a) \ge G_{1/2} + (2^{-1/2} - G_{1/2})\min(a^2,1)$, which under Conjecture~\ref{conj:24} integrates to $\Xi_{1/2}(W_M) - G_{1/2} \ge (2^{-1/2}-G_{1/2})r(M)$. Passing to a subsequence where $\sum_i w_i^2 \delta_{|w_i|/\sqrt{\varepsilon}} \Rightarrow M + m_\infty \delta_\infty$ (with $M$ finite, possibly sub-probability), Theorem~VI.1.3 shows that whenever $M$ has positive mass and $\Xi_{1/2}(W_M) < \infty$, there exists $A_\varepsilon \to \infty$ slowly enough that
\[
  B_\varepsilon = \sqrt{2/\pi}\,\Xi_{1/2}(W_M) + \frac{\Lambda_\varepsilon}{\sqrt{\pi}} + o(1 + \Lambda_\varepsilon), \qquad
  \Lambda_\varepsilon = \Lambda\bigl((w_i)_{|w_i| > A_\varepsilon \sqrt{\varepsilon}}\bigr),
\]
from which Proposition~VI.1.4 deduces Conjecture~\ref{conj:27} conditional on Conjecture~\ref{conj:24}. Illustrating the necessity of the $\Lambda$-condition, Supplement~II.19 constructs an example with $M = \delta_0$ yet $B_\varepsilon \to c_G + 1/(2\sqrt{\pi})$; for equal-weight majorities on odd $j \to \infty$ signs, the condition reduces to $j\varepsilon \to \infty$, whereas taking $\varepsilon \downarrow 0$ first gives $\lim_{j\to\infty}\lim_{\varepsilon\downarrow 0} B_\varepsilon = 1/\sqrt{\pi} > c_G$ (Supplement~II.16).

%======================================================================
\section{Balanced Partitions and Free-Prior Information}
\label{sec:partitions}
%======================================================================

Our final three conjectures extend the binary-label framework in two directions: first from two labels to balanced multi-way partitions of the cube into $M = 2^k$ cells, and second from fixed balanced priors to one-bit Tsallis information with an arbitrary prior mean.

\subsection{Balanced Partitions and the Gaussian Simplex}
\label{sec:bal_part}

A label consisting of $k$ independent unbiased bits partitions $\{-1,1\}^n$ into $M = 2^k$ cells $\mathcal{A} = (A_i)_{i=1}^M$ of equal measure $2^{-k}$. For bit-flip probability $\varepsilon \in (0,1/2)$ and exponent $\alpha > 0$, define
\[
  Z_i = T_{1-2\varepsilon}\1_{A_i}, \qquad
  S_{\varepsilon,\alpha}(\mathcal{A}) = \sum_{i=1}^M \E[Z_i^\alpha].
\]
At $\alpha = 1/2$, $2(S_{\varepsilon,1/2} - 1)$ is the expected Tsallis entropy~\cite{Tsallis1988} of the posterior distribution over the $M$ cells. The partition constraint $\sum_{i=1}^M Z_i = 1$ couples the cells geometrically: even if one could minimize $\E[Z_i^{1/2}]$ for each cell individually, the resulting optimal sets need not tile the cube. For $k = 2$ (four cells), projecting onto two coordinates gives $S_{\varepsilon,1/2} = (\sqrt{\varepsilon} + \sqrt{1-\varepsilon})^2$ by independence.

\begin{conjecture}[Four cells]
  \label{conj:28}
  For $k = 2$, $n \ge 2$, and $0 < \varepsilon < 1/2$, every balanced $4$-partition $\mathcal{A}$ satisfies
  \[
    S_{\varepsilon,1/2}(\mathcal{A}) \ge \bigl(\sqrt{\varepsilon} + \sqrt{1-\varepsilon}\bigr)^2,
  \]
  with equality if and only if every cell is a subcube of codimension two (the pair of fixed coordinates may vary from cell to cell).
\end{conjecture}

In the small-noise limit $\varepsilon \downarrow 0$, letting $d_A(x)$ count the Hamming neighbors of $x$ in $A$ and setting $\mathcal{E}_n(A) = \sum_{x \notin A} \sqrt{d_A(x)}$, every exterior point with $d_A(x) > 0$ contributes $\sqrt{\varepsilon\, d_A(x)}$ to leading order (Appendix~\ref{app:partitions}). Conjecture~\ref{conj:28} would therefore imply the joint discrete isoperimetric inequality $\sum_{i=1}^4 \mathcal{E}_n(A_i) \ge 2^{n+1}$ (with equality for subcube tilings), linking multi-cell partitions to critical-exponent isoperimetric inequalities on the hypercube~\cite{DurcikIvanisviliRoos2024,DurcikEtAl2026}.

When the dimension $n$ grows without bound, a second geometric competitor emerges: the \emph{regular Gaussian simplex partition}, obtained by assigning $G \in \R^M$ to $\arg\max_{1\le i\le M} G_i$ for i.i.d.\ standard normals $G_i$ (the same geometry governing Gaussian noise stability~\cite{IsakssonMossel2012} and the Gaussian multi-bubble theorem~\cite{MilmanNeeman2022}). Its boundary coefficient is
\[
  B_M = 2\sqrt{\pi}\,c_G\,\E\!\left[\max_{1\le i\le M} G_i\right], \qquad
  c_G = \sqrt{2/\pi}\int_{\R}\bigl(\sqrt{\Phi(u)} - \Phi(u)\bigr)\,du,
\]
realized in the discrete limit by normalized sums on disjoint coordinate blocks. For a $k$-coordinate projection, the leading cost scales as $k\varepsilon^{\alpha_\varepsilon}$; to place coordinate projections and the Gaussian simplex on the same $\sqrt{\varepsilon}$ scale, we vary $\alpha_\varepsilon = 1/2 - \gamma/\log(1/\varepsilon)$ so that $\varepsilon^{\alpha_\varepsilon} = e^\gamma \sqrt{\varepsilon}$.

\begin{conjecture}[Transition to a Gaussian simplex]
  \label{conj:29}
  Fix an integer $k \ge 2$ and $\gamma \ge 0$, and set $\alpha_\varepsilon = 1/2 - \gamma/\log(1/\varepsilon)$. Then
  \begin{equation}
    \label{eq:simplex_trans}
    \lim_{\varepsilon \downarrow 0} \inf_{\substack{n \ge k \\ \mathcal{A}\text{ balanced}}} \frac{S_{\varepsilon,\alpha_\varepsilon}(\mathcal{A}) - 1}{\sqrt{\varepsilon}}
    = \min\bigl\{k e^\gamma,\, B_{2^k}\bigr\}.
  \end{equation}
\end{conjecture}

Both the dimension $n$ and the partition $\mathcal{A}$ may depend on $\varepsilon$. Conjecture~\ref{conj:29} would rule out hybrid partitions that beat both pure coordinate projections and the Gaussian simplex by mixing individual coordinates with large blocks, while leaving the classification of optimal sequences open.

\paragraph{Partial Results and Evidence.}
For codimension-$k$ subcube tilings, independence gives $S_{\varepsilon,\alpha} = (\varepsilon^\alpha + (1-\varepsilon)^\alpha)^k$, proving sufficiency in the equality clause of Conjecture~\ref{conj:28}; the computer-assisted proof of Theorem~VI.2.8 in the Supplement establishes the full Conjecture~\ref{conj:28} for $2 \le n \le 9$ and $0 < \varepsilon < 1/2$.

Dimension $n = 9$ also reveals why a cell-by-cell proof cannot succeed in general. Deleting two vertices of Hamming weight three from a Hamming ball of radius three around $0$ in $\{0,1\}^9$ produces a set $A$ of measure $1/4$ with $\mathcal{E}_9(A) \le 2\binom{9}{4} + 2\sqrt{3} < 256$, strictly beating a codimension-$2$ subcube (cost $256$). Yet four such modified balls cannot tile $\{0,1\}^9$: some two centers must lie at distance at most $6$, forcing the original balls to overlap in at least $20$ vertices (Supplement~II.19).

For $M = 8$ cells ($k = 3$), coordinate projection is already beaten at small noise in dimension $n = 6$: the translates of $\{0, e_1, \dots, e_6, e_1+e_2\}$ in $\F_2^6$ form a tiling with $S_{\varepsilon,1/2} = 1 + \frac{4 + 14\sqrt{2}}{8}\sqrt{\varepsilon} + O(\varepsilon)$ (Supplement~II.16), whose coefficient is strictly below the projection value $3$. Theorem~VI.2.3 of the Supplement places the unique crossover at $\varepsilon_* \approx 0.0013827568574$ (the displayed tiling wins below $\varepsilon_*$, subcubes win above $\varepsilon_*$, and both tie at $\varepsilon_*$). Because multiplying by $e^\gamma$ preserves this advantage for fixed $\gamma < 0$,~\eqref{eq:simplex_trans} cannot hold for all negative $\gamma$.

For $\gamma \ge 0$, Supplement~II.6 constructs balanced disjoint-block partitions attaining the Gaussian upper bound $B_{2^k}$, and Supplement~VI.2 (including Lemma~VI.2.10) certifies
\[
  2.0504 < B_4 < 2.0509, \qquad 2.8357 < B_8 < 2.8362,
\]
along with $B_{2M} - B_M < 1$ for all $M \ge 2$. Consequently, the conjectured minimum in~\eqref{eq:simplex_trans} transitions at $\gamma = \log(B_4/2)$ for $k = 2$, and equals $B_{2^k}$ throughout $\gamma \ge 0$ for all $k \ge 3$. Finally, Theorem~VI.2.11 of the Supplement proves~\eqref{eq:simplex_trans} on hybrid spaces $\{-1,1\}^n \times \R^d$ (product of uniform and standard Gaussian measures with coupled channel correlation $\rho = 1-2\varepsilon$) for every fixed $d \ge 2^k - 1$ and $2 \le n \le n_*(k)$, where $n_*(2) = 8$, $n_*(3) = 9$, $n_*(4) = 11$, and $n_*(k) = 15$ for $k \ge 5$; removing the upper bound on the number of discrete coordinates $n$ remains open.

%----------------------------------------------------------------------
\subsection{One-Bit Tsallis Information with an Arbitrary Prior}
\label{sec:tsallis}

When the prior mean $\mu = \E f$ is unconstrained, the prior entropy itself varies with $f$, so the natural objective is the reduction in entropy upon observing $Y$. Define
\[
  \Phi_q(v) = \frac{v^q - v}{q - 1} \quad (q \neq 1), \qquad \Phi_1(v) = v \log v,
\]
so that the binary Tsallis entropy~\cite{Tsallis1988} is $H_q^{\mathrm{bin}}(v) = -\Phi_q(v) - \Phi_q(1-v)$. For $Z_f = T_\rho f$, the one-bit Tsallis information is
\[
  I_q(f) = H_q^{\mathrm{bin}}(\mu) - \E\bigl[H_q^{\mathrm{bin}}(Z_f)\bigr],
\]
which reduces to Shannon mutual information $I(f(X);Y)$ at $q = 1$~\cite{CourtadeKumar2014}. The case $q = 1/2$ extends the balanced half-order problem to arbitrary priors~\cite[Conj.~3.11]{JavanmardEtAl2026}. To locate the upper endpoint of dictator optimality, compare a dictator against the indicator of a codimension-$2$ subcube (two-bit AND, mean $1/4$) at weak correlation $\rho \downarrow 0$: equating their leading $O(\rho^2)$ terms yields the unique root $\tau > 3$ of
\[
  \left(\frac{3}{2}\right)^{\tau-2} + \left(\frac{1}{2}\right)^{\tau-2} = 4, \qquad
  \tau = 5.358148598471486\ldots.
\]

\begin{conjecture}[Tsallis information at arbitrary bias]
  \label{conj:30}
  For every Boolean indicator $f$ on a finite cube, any dictator $d$, every $1/2 \le q \le \tau$, and every $0 \le \rho \le 1$,
  \[
    I_q(f) \le I_q(d),
  \]
  with equality for $0 < \rho < 1$ if and only if $f$ is a dictator.
\end{conjecture}

Thus maximizing $I_q$ would automatically select the balanced prior at every interior correlation, achieving
\[
  I_q(d) =
  \begin{cases}
    \dfrac{\varepsilon^q + (1-\varepsilon)^q - 2^{1-q}}{q - 1}, & q \neq 1, \\[8pt]
    \log 2 + \varepsilon\log\varepsilon + (1-\varepsilon)\log(1-\varepsilon), & q = 1,
  \end{cases}
\]
with $\varepsilon = (1-\rho)/2$ (at $\rho = 0$ all labels give zero information, and at $\rho = 1$ every balanced indicator is optimal). Notably, the two-bit AND competitor links Conjecture~\ref{conj:30} back to Conjectures~\ref{conj:1} and~\ref{conj:13}: lifting $g = 2f-1$ to the odd function $\widetilde{g}(x_0, x) = x_0 g(x_0 x)$ turns the two-bit AND into the three-bit majority $\sgn(-x_0 + x_1 + x_2)$ (Supplement~II.16).

\paragraph{Partial Results and Evidence.}
First, relative convexity of the binary entropies transfers dictator optimality across an entire interval of orders (Appendix~\ref{app:partitions}, extending~\cite[Lemma~3.8]{JavanmardEtAl2026}):

\begin{proposition}[Comparison of entropy reductions]
  \label{prop:entropy_comp}
  Let $1/2 \le a \le 1$ and $a \le q \le 5 - a$. For every Boolean indicator $f$, every dictator $d$, and every fixed correlation $\rho \in [0,1]$,
  \[
    I_a(f) \le I_a(d) \implies I_q(f) \le I_q(d),
  \]
  preserving strictness whenever the hypothesis is strict.
\end{proposition}

Setting $a = 1$ transfers the Shannon comparison~\cite{KyTran2026,ChenEtAl2026CK,MahdavifarBeirami2026} immediately to $q \in [1,4]$. The arbitrary-prior half-order bound, established in~\cite[Th.~1.2]{Ky2026Half}, now supplies $a = 1/2$ for the full correlation interval. Proposition~\ref{prop:entropy_comp} therefore establishes Conjecture~\ref{conj:30}, including interior equality cases, on $[1/2,9/2]$. The remaining interval is $(9/2,\tau]$.

Near the upper endpoint $q = \tau$ and weak correlation $t = \rho^2 \downarrow 0$, set $g = 2f-1$, $m = \E g$, and $C_q(m) = \tfrac{1}{2}\bigl((1+m)^{q-2} + (1-m)^{q-2}\bigr)$. Uniformly for $4 \le q \le 6$ and all dimensions $n$, Supplement~II.14 gives
\[
  \frac{2^q}{q} I_q(f) = t\, C_q(m) W_1(g) + O(t^2).
\]
Let $\mathcal{B}$ denote the indicators of codimension-$2$ subcubes and their complements (for which $|m| = W_1(g) = 1/2$, so $C_\tau(m)W_1(g) = 1$, tying dictators). Supplement~II.13--II.14 proves a sharp local transition theorem, plotted in Figure~\ref{fig:crossings}(b):

\begin{theorem}[The transition at weak correlation]
  \label{thm:weak_corr}
  For every indicator $f$ on a finite cube,
  \[
    1 - C_\tau(m) W_1(g) \ge \frac{1}{5000}\dist(f, \mathcal{D} \cup \mathcal{B}).
  \]
  Moreover, there exist $\eta > 0$ and a real analytic curve $q_c(t) = \tau + \lambda_* t + O(t^2)$ with $2.1644509531 < \lambda_* < 2.1644509532$ such that for all $n \ge 2$, $0 < t < \eta$, and $|q - \tau| < \eta$, the maximizers of $I_q$ are precisely $\mathcal{D}$ below $q_c(t)$, $\mathcal{B}$ above $q_c(t)$, and $\mathcal{D} \cup \mathcal{B}$ on the curve.
\end{theorem}

In particular, the positive slope $\lambda_* > 0$ breaks the tie at $q = \tau$ in favor of dictators for all sufficiently small positive $t$. Neither endpoint of $[1/2, \tau]$ can be enlarged: for every fixed $q > \tau$, a codimension-$2$ subcube beats dictators at all sufficiently small $\rho > 0$, while for every $0 < q < 1/2$ a sufficiently large odd majority beats dictators at all sufficiently small $\varepsilon > 0$ (Supplement~II.10). Finally, for $4 \le q \le \tau$ and $n \le 8$, a certificate in Supplement~II.15—compressing the search to $16{,}175{,}190$ upper sets and using integer Bernstein polynomials over whole intervals—establishes Conjecture~\ref{conj:30} for all $0 \le \rho \le 1$. Combined with uniform estimates near $\rho = 0$ and $\rho = 1$ (Supplement~II.14 and~II.11), any counterexample in $q \in (9/2, \tau]$ must use at least $n \ge 9$ variables and lie in a fixed compact subinterval of $(0,1)$ (with no explicit endpoints currently known).

%======================================================================
\section{Concluding Remarks}
\label{sec:conclusion}
%======================================================================

Across the thirty conjectures, the central lesson is that each regime demands structural information well beyond the leading extremal bound. For Chow vectors, a sharp convex inequality yields the optimal value across all convex tests, yet recovering an odd majority requires quantitative deficit control at the scale of the inverse support size $A$. For rare events, ruling out mixtures of biases still leaves the problem of selecting the optimal single bias—and while the quadratic proof exploits a clean Cauchy factorization of two independent losses, extending that mechanism to fractional orders $q \neq 2$ remains a major analytical challenge. Finally, the majority problem at order $q = 94$ illustrates an even subtler obstruction: because the Gaussian limit already saturates the leading value while the infinite sequence of dimension transitions is driven by the next two asymptotic corrections, a complete proof must compare arbitrary balanced Boolean functions at that second-order scale while retaining the discrete parity constraint on odd majority sizes.

%======================================================================
\appendix
\section{From the Chow Inequality to Sharp Convex Bounds}
\label{app:chow}
%======================================================================

\begin{proof}[Proof of Proposition~\ref{prop:polygonal}]
We proceed in four steps: (i)~characterize extreme points of the feasible first Fourier vectors, (ii)~deduce Conjecture~\ref{conj:1} and its equality cases from either Conjecture~\ref{conj:2} or Conjecture~\ref{conj:3}, (iii)~establish the equivalence between Conjecture~\ref{conj:1} and~\eqref{eq:convex_tests}, and (iv)~derive the mean-dependent level-one bound.

\emph{Step 1 (Contact points).} For any weight vector $w \in \R^n$ and any bounded function $|g| \le 1$, we have
\[
  \sum_{i=1}^n w_i \E[g(X) X_i] = \E\bigl[g(X)(w \cdot X)\bigr] \le \E|w \cdot X|.
\]
Equality is attained by choosing $g(x) = \sgn(w \cdot x)$ wherever $w \cdot x \neq 0$. In particular, if $w \cdot X$ never vanishes on $\{-1,1\}^n$, then equality uniquely forces $g = \sgn(w \cdot X)$.

\emph{Step 2 (Implication from Conjectures~\ref{conj:2} and~\ref{conj:3}).} Either~\eqref{eq:chow_dir} or~\eqref{eq:chow_rec} immediately implies $D = 1 - \sum_i P(a_i) \ge 0$. Suppose now that $D = 0$. Then $a$ cannot be the zero vector, so $C = \|a\|_2 > 0$ and $A = \sum_i v_i^4 > 0$.
\begin{itemize}
  \item Under~\eqref{eq:chow_rec}, $0 = D \ge \frac{4}{3} A d^2$ with $A > 0$ forces $d = 0$, so $g$ coincides with an odd majority.
  \item Under~\eqref{eq:chow_dir}, $0 = D \ge \frac{A}{3}\frac{1-L}{1+(113/120)L}$ with $A > 0$ forces $L = 1$. By definition of $L$, there is an odd integer $j \ge 1$ such that $\frac{1}{j}(\sum_{i=1}^j v_i^{\downarrow})^2 = 1 = \sum_{i=1}^n (v_i^{\downarrow})^2$. By the equality condition of Cauchy--Schwarz, the unit vector $v^{\downarrow}$ must vanish outside its first $j$ coordinates and be constant on those $j$ coordinates; hence $a$ is constant on an odd support $S$ of size $j$ and zero outside $S$. Since $D = 0$ gives $j P(a_i) = 1 = j P(b_j)$ for $i \in S$ and $P$ is strictly increasing (verified in Step~3), we obtain $a_i = b_j$ for all $i \in S$. Define $w \in \{-1,0,1\}^n$ by setting $w_i = \sgn(\E[g X_i])$ for $i \in S$ and $w_i = 0$ for $i \notin S$. Then the $j$-bit odd majority $M(X) = \sgn(w \cdot X)$ satisfies $\E|w \cdot X| = j b_j = \sum_{i\in S} w_i \E[g X_i]$. Because $w \cdot X$ is a sum of $j$ signs with $j$ odd, it never vanishes; Step~1 therefore forces $g = M$.
\end{itemize}
Conversely, every odd majority on $j$ signs has $a_i = b_j$ on its support and $a_i = 0$ elsewhere, giving $\sum_i P(a_i) = j(1/j) = 1$, i.e., $D = 0$.

\emph{Step 3 (Equivalence with~\eqref{eq:convex_tests}).} Let $\Psi$ be nondecreasing and convex on $[0,1]$ with $\Psi(0) = 0$, and put $K = \sup_{j\text{ odd}} j\Psi(b_j)$. Testing~\eqref{eq:convex_tests} on odd majorities gives $\sup_{n,|g|\le 1}\sum_i \Psi(a_i) \ge K$ (including when $K = \infty$). Assume $K < \infty$ and Conjecture~\ref{conj:1} holds. At every odd knot $b_j$, we have $\Psi(b_j) \le K/j = K P(b_j)$, and at $0$ we have $\Psi(0) = 0 = K P(0)$. On each interval $[b_{j+2}, b_j]$, $\Psi$ is convex while $P$ is affine, so $\Psi(x) \le K P(x)$ holds on all of $[0,1]$. Summing over $i$ and applying Conjecture~\ref{conj:1} yields $\sum_i \Psi(a_i) \le K \sum_i P(a_i) \le K$, proving~\eqref{eq:convex_tests}.

For the converse, we verify that $P$ itself is a valid test function. Using the central-binomial recurrence $b_{j+2} = j b_j / (j+1)$, the slope of $P$ on $[b_{j+2}, b_j]$ is
\[
  s_j = \frac{1/j - 1/(j+2)}{b_j - b_{j+2}} = \frac{2(j+1)}{j(j+2)b_j},
\]
and the linear interpolant on $[b_{j+2}, b_j]$ is $P(x) = s_j x - \frac{1}{j+2}$. For every odd $j \ge 3$, the ratio of consecutive slopes is
\[
  \frac{s_{j-2}}{s_j} = \frac{j(j+2)b_j}{(j-2)(j+1)b_{j-2}}\cdot\frac{j-1}{j} = \frac{j+2}{j+1} > 1,
\]
where we used $b_j/b_{j-2} = (j-2)/(j-1)$. Thus $s_j$ decreases as $j$ increases (i.e., increases as $x$ increases), showing that $P$ is strictly increasing and convex on $[0,1]$. Taking $\Psi = P$ in~\eqref{eq:convex_tests} yields $\sum_i P(a_i) \le \sup_{j\text{ odd}} j P(b_j) = 1$, which is Conjecture~\ref{conj:1}.

\emph{Step 4 (Incorporating the mean and bounding $W_1$).} Given $g : \{-1,1\}^n \to [-1,1]$, introduce an independent uniform sign $X_0$ and define $\widetilde{g}(X_0, X) = X_0 g(X_0 X)$. Because the map $(X_0, X) \mapsto (X_0, X_0 X)$ is a bijection preserving the uniform distribution on $\{-1,1\}^{n+1}$, we have $\E[X_0 \widetilde{g}(X_0, X)] = \E[g(X)]$ and $\E[X_i \widetilde{g}(X_0, X)] = \E[X_i g(X)]$ for all $1 \le i \le n$. Applying Conjecture~\ref{conj:1} to $\widetilde{g}$ directly gives $P(|\E g|) + \sum_{i=1}^n P(a_i) \le 1$.

Finally, on each interval $(b_{j+2}, b_j)$ we differentiate $P(x)/x^2$:
\[
  \frac{d}{dx}\left(\frac{P(x)}{x^2}\right) = \frac{2/(j+2) - s_j x}{x^3} \le 0,
\]
where the inequality holds because $x \ge b_{j+2}$ and $s_j b_{j+2} = 2/(j+2)$. By continuity at the knots, $x \mapsto P(x)/x^2$ is nonincreasing on $(0,1]$. Therefore, whenever $0 < a_i \le t \le 1$, we have $P(a_i)/a_i^2 \ge P(t)/t^2$, or equivalently $a_i^2 \le t^2 P(a_i)/P(t)$ (which also holds trivially for $a_i = 0$). Summing over $i$ yields
\[
  W_1(g) = \sum_{i=1}^n a_i^2 \le \frac{t^2}{P(t)} \sum_{i=1}^n P(a_i) \le \bigl(1 - P(|\E g|)\bigr)\frac{t^2}{P(t)},
\]
with equality attained by a $j$-bit odd majority when $\E g = 0$ and $t = b_j$.
\end{proof}

%======================================================================
\section{Finite Tests for Cumulative Fourier Weights}
\label{app:periodic}
%======================================================================

\begin{proof}[Proof of Proposition~\ref{prop:finite_red}]
Fix $p = p_k$ and $d \ge 1$.

\emph{Necessity.} Suppose $f$ on the countable cube satisfies $W_{\le d}(f) > W_{\le d}(\ell_p)$. Define the finite-dimensional projections $f_n = \E[f \mid X_1,\dots,X_n]$ and note that $\ell_{p,n} = \E[\ell_p \mid X_1,\dots,X_n]$. By martingale convergence, $f_n \to f$ and $\ell_{p,n} \to \ell_p$ in $L^2$ as $n \to \infty$. Because $h \mapsto W_{\le d}(h)$ is the squared $L^2$ norm of the orthogonal projection onto polynomials of degree at most $d$, it is continuous in $L^2$; consequently $W_{\le d}(f_n) > W_{\le d}(\ell_{p,n})$ for all sufficiently large $n$.

\emph{Sufficiency and transfer to an indicator.} Conversely, suppose some $[0,1]$-valued function of mean $p$ on $\{-1,1\}^n$ strictly improves on $\ell_{p,n}$. The feasible set $\mathcal{K}_{p,n} = \{h : \{-1,1\}^n \to [0,1],\; \E h = p\}$ is a compact convex polytope, and $h \mapsto W_{\le d}(h)$ is convex (as the squared norm of a linear map). Hence the maximum of $W_{\le d}$ over $\mathcal{K}_{p,n}$ is attained at an extreme point $g$ with $W_{\le d}(g) > W_{\le d}(\ell_{p,n})$. If $g$ took values in $(0,1)$ at two distinct vertices, adding $+\eta$ at one and $-\eta$ at the other for small $|\eta|$ would produce two feasible perturbations averaging to $g$, contradicting extremality. Thus $g$ has at most one fractional entry; because $p = p_k = 1/(2^k+1)$ is nondyadic, $2^n p$ is not an integer, so $g$ has a unique fractional vertex $x_0$ with value $u = \{2^n p\} \in (0,1)$.

To lift $g$ to a $\{0,1\}$-valued indicator on the countable cube without changing the gain over $\ell_{p,n}$, introduce fresh independent uniform signs $Y$ and set
\[
  F(X,Y) = g(X) + \1_{\{X=x_0\}}\bigl(\ell_u(Y) - u\bigr).
\]
By construction, $F(X,Y) = g(X) \in \{0,1\}$ for $X \neq x_0$ and $F(x_0,Y) = \ell_u(Y) \in \{0,1\}$, so $F$ is an indicator with $\E[F] = \E[g] + 2^{-n}(\E[\ell_u] - u) = p$. Applying the same filling to $\ell_{p,n}$ (whose fractional vertex also has value $u$) produces $\ell_p$. Because $\E[\ell_u(Y) - u \mid X] = 0$, every Fourier coefficient supported on $S \subseteq \{1,\dots,n\}$ is unchanged: $\widehat{F}(S) = \widehat{g}(S)$. For any $S \subseteq \{1,\dots,n\}$ and any nonempty finite subset $T$ of the $Y$-coordinates, independence of $X$ and $Y$ gives
\[
  \widehat{F}(S \cup T) = \E\!\left[\1_{\{X=x_0\}}\prod_{i\in S} X_i\right] \widehat{\ell_u}(T) = \pm 2^{-n} \widehat{\ell_u}(T),
\]
whose square $4^{-n}\widehat{\ell_u}(T)^2$ does not depend on $x_0$. Therefore the lifts of $g$ and $\ell_{p,n}$ add the exact same Fourier weight at every degree, yielding $W_{\le d}(F) - W_{\le d}(\ell_p) = W_{\le d}(g) - W_{\le d}(\ell_{p,n}) > 0$.
\end{proof}

\paragraph{Consequences of Conjecture~\ref{conj:4} and Theorem~\ref{thm:binomial}.}
For any nonincreasing nonnegative weights $(c_j)_{j\ge 0}$ and any cutoff $m \ge 1$, summation by parts rewrites the truncated weighted sum in terms of cumulative weights:
\[
  \sum_{j=0}^m c_j W_j(f) = c_m W_{\le m}(f) + \sum_{j=0}^{m-1}(c_j - c_{j+1}) W_{\le j}(f).
\]
Every coefficient on the right is nonnegative, and $W_0(f) = p^2$ is fixed by the mean constraint. Assuming Conjecture~\ref{conj:4}, we may replace $W_{\le j}(f)$ by $W_{\le j}(L_k)$ term by term and let $m \to \infty$ by monotone convergence, obtaining $\sum_{j\ge 0} c_j W_j(f) \le \sum_{j\ge 0} c_j W_j(L_k)$; choosing $c_j = \rho^{2j}$ yields the quadratic posterior moment bound for all $\rho \in [0,1]$.

At $p = 1/3$, define the Fourier generating function $S(z) = \sum_{j\ge 0} W_j(L_1) z^j$. In the recursion $L_1 = B_1(1 - L_1')$, the indicator $B_1(x_1) = (1+x_1)/2$ and the independent copy $L_1'$ depend on disjoint coordinates, so their Fourier generating functions multiply. Using $W_0(1-L_1') = (1-p)^2 = 1 - 2p + p^2$ and $W_j(1-L_1') = W_j(L_1')$ for $j \ge 1$, together with $\frac{1}{4}(1+z)$ for $B_1$, we obtain
\[
  S(z) = \frac{1+z}{4}\bigl(1 - 2p + S(z)\bigr) \implies S(z) = \frac{1+z}{3(3-z)} = \frac{1}{9} + \sum_{j\ge 1} \frac{4}{9}\, 3^{-j} z^j.
\]
Hence the Fourier tail above degree $d$ is $\sum_{j>d} W_j(L_1) = (2/9)3^{-d}$. Because Parseval's identity fixes $\sum_{j\ge 0} W_j(f) = \E[f^2] = p$ for every indicator of mean $p$, the upper bound $W_{\le d}(f) \le W_{\le d}(L_1)$ in Conjecture~\ref{conj:4} is equivalent to the sharp lower bound $\sum_{j>d} W_j(f) \ge (2/9)3^{-d}$ on the squared $L^2$ error of degree-$d$ polynomial approximation.

Finally, to deduce the subsequential tail bound from Theorem~\ref{thm:binomial}, set $T_m(f) = \sum_{j>m} W_j(f)$. Applying the hockey-stick identity $\binom{j}{d} = \sum_{m=d-1}^{j-1}\binom{m}{d-1}$ and exchanging the order of summation (all terms are nonnegative) gives
\[
  \sum_{j\ge d}\binom{j}{d} W_j(f) = \sum_{m \ge d-1}\binom{m}{d-1} T_m(f).
\]
If $T_m(f) < (2/9)3^{-m} = T_m(L_1)$ held for all $m \ge m_0$, then taking $d = m_0 + 1$ would make the right-hand side strictly smaller than the corresponding convergent sum for $L_1$, contradicting Theorem~\ref{thm:binomial}.

%======================================================================
\section{Endpoint Values and the Quadratic Rare-Event Profile}
\label{app:rare}
%======================================================================

\subsection*{Evaluation at the Two Endpoints}

For the subcube profile $\mu = \delta_\infty$, the loss $D_{\delta_\infty}$ equals $0$ with probability $b_\lambda = e^{-\lambda/\log 2}$ and $+\infty$ otherwise, so $F_{\delta_\infty}(v) = b_\lambda \1_{\{v\ge 0\}}$. Integrating $\int_0^\infty e^{-v}\Psi(b_\lambda)\,dv$ immediately gives $\mathcal{R}_{\Psi,\lambda}(\delta_\infty) = \Psi(b_\lambda)$ in~\eqref{eq:two_endpoints}. To see why $0 < q < 1$ requires the separate killing convention $J_q(\mu) = +\infty$ whenever $\mu(\{\infty\}) > 0$, consider a subcube of codimension $m$ (measure $a = 2^{-m}$). By independence across the $m$ fixed bits,
\[
  \frac{\E[Z^q]}{a} = \bigl[(1-\varepsilon)^q + \varepsilon^q\bigr]^m.
\]
Since $m\varepsilon \to \lambda/\log 2$ as $\varepsilon \downarrow 0$ while $\log\bigl((1-\varepsilon)^q + \varepsilon^q\bigr) \sim \varepsilon^q$, the exponent $m\varepsilon^q \sim (\lambda/\log 2)\varepsilon^{q-1}$ diverges to $+\infty$ for every $0 < q < 1$.

For the Gaussian profile $\mu = \delta_0$, set $s = \sqrt{8\lambda}$; then $D_{\delta_0} \sim \mathcal{N}(s^2/2, s^2)$ has distribution function $F(v) = \Phi\bigl((v - s^2/2)/s\bigr)$. Let $\Psi$ be $H$ or $z^q$ ($q > 0$). Since $\Psi(0) = 0$ and $\Psi' \ge 0$, we write $\Psi(F(v)) = \int_{-\infty}^v \Psi'(F(x)) F'(x)\,dx$ and apply Tonelli's theorem to integrate $e^{-v}$ over $v \ge x$ first:
\[
  \int_{\R} e^{-v}\Psi(F(v))\,dv = \int_{\R} e^{-x}\Psi'(F(x)) F'(x)\,dx = \E\bigl[\Psi'(\Phi(G - s))\bigr],
\]
where the second equality uses the density tilt $e^{-x} \cdot \mathcal{N}(s^2/2, s^2)(dx) = \mathcal{N}(-s^2/2, s^2)(dx)$, under which $(X - s^2/2)/s \overset{d}{=} G - s$ with $G \sim \mathcal{N}(0,1)$. The resulting expectation is finite: for $0 < q < 1$ the singularity as $G \to -\infty$ is $\Phi(G-s)^{q-1}$, while for $H$ the singularity as $G \to +\infty$ is $(1 - \Phi(G-s))^{-1/2}$; in both cases the Gaussian tail bound $\Phi(-x) \asymp x^{-1} e^{-x^2/2}$ ensures integrability against the Gaussian density. This evaluates the Gaussian candidate in~\eqref{eq:rare_half} directly.

\subsection*{Proof of Proposition~\ref{prop:order2}}

\begin{proof}
Our goal is to prove that $J_2(\delta_{h(y)}) = F_\lambda(y)$ and that $\log J_2(\mu)$ is bounded above by $\int \log J_2(\delta_h)\,d\mu(h)$ with strict inequality for non-point-mass profiles. The key device is a Cauchy representation that decouples the maximum of two independent losses into a product of exponential transforms, enabling Jensen's inequality.

\emph{Step 1 (Point-mass evaluation).} Let $D, D'$ be independent copies of $D_\mu$. By Fubini's theorem, integrating $e^{-v}$ over $v \ge \max(D, D')$ yields
\[
  J_2(\mu) = \int_{\R} e^{-v}\,\Prob(D \le v)\Prob(D' \le v)\,dv = \E\bigl[e^{-\max(D, D')}\bigr],
\]
with $e^{-\infty} = 0$. Fix an interior atom $\mu = \delta_h$ ($0 < h < \infty$, $y = \tanh(h/2)$), so $D = h(P_+ - P_-)$ where the ratio of the two Poisson means is $(1+y)/(1-y) = e^h$. Interchanging the roles of $P_+$ and $P_-$ gives the reflection identity $\Prob(-D \in dx) = e^{-x}\Prob(D \in dx)$. Consequently, on the event $\{D > D'\}$, tilting $D$ by $e^{-D}$ replaces $D$ by $-D$:
\[
  \E\bigl[e^{-D}\1_{\{D > D'\}}\bigr] = \Prob(-D > D') = \Prob(D + D' < 0).
\]
By symmetry, $\E[e^{-D'}\1_{\{D' > D\}}] = \Prob(D + D' < 0)$ as well, while on $\{D = D'\}$ the reflection identity gives $\E[e^{-D}\1_{\{D=D'\}}] = \Prob(-D = D') = \Prob(D + D' = 0)$. Summing the three disjoint events yields
\[
  J_2(\delta_h) = 2\Prob(D + D' < 0) + \Prob(D + D' = 0).
\]
Because $D + D'$ is $h$ times the difference of two independent Poisson variables with doubled means $\lambda(1\pm y)/J(y)$, this matches the definition of $F_\lambda(y)$. At the endpoints, $J_2(\delta_\infty) = b_\lambda^2 = F_\lambda(1)$, while at $h = 0$ the Gaussian evaluation above gives $J_2(\delta_0) = 2\E[\Phi(G - \sqrt{8\lambda})] = 2\Prob(G' \le G - \sqrt{8\lambda}) = 2\Phi(-2\sqrt{\lambda}) = F_\lambda(0)$, where $G'$ is an independent standard normal.

\emph{Step 2 (Cauchy factorization).} Let $C$ be a standard Cauchy random variable independent of $(D, D')$. Using the characteristic function $\E_C[e^{iuC}] = e^{-|u|}$ together with the identity $2\max(x, x') = x + x' + |x - x'|$, we rewrite
\[
  e^{-\max(D, D')} = e^{-(D + D')/2} e^{-|D - D'|/2} = \E_C\!\left[e^{(-1+iC)D/2}\, e^{(-1-iC)D'/2}\right].
\]
Taking expectations over $(D, D')$ and applying Fubini's theorem (justified below) gives
\[
  J_2(\mu) = \E_C\bigl[|M_\mu(C)|^2\bigr], \qquad M_\mu(c) = \E\bigl[e^{(-1+ic)D/2}\bigr],
\]
with the integrand taken to be $0$ on $\{D = \infty\}$. For $0 < h < \infty$ and $y = \tanh(h/2)$, define
\[
  K_h(c) = \frac{1 - \sqrt{1-y^2}\cos(ch/2)}{J(y)},
\]
which extends continuously to $[0,\infty]$ via $K_0(c) = 1 + c^2$ and $K_\infty(c) = 1/\log 2$. Using the identity $(1\pm y)e^{\mp h/2} = \sqrt{1-y^2}$, a direct Poisson moment-generating calculation shows that an interior atom of mass $d$ at $h$ has transform $\exp(-\lambda d K_h(c))$; the Gaussian atom at $h = 0$ and the killing atom at $h = \infty$ satisfy the same formula. By independence of atoms, every finite atomic profile satisfies
\[
  M_\mu(c) = \exp\!\left(-\lambda \int_{[0,\infty]} K_h(c)\,d\mu(h)\right).
\]
For every finite atomic profile, $\E[e^{-D}] \le 1$ (since $\E[e^{-D}] = 1$ for interior and Gaussian atoms by reflection and the Gaussian Laplace transform, and $\E[e^{-D}] = e^{-\lambda d/\log 2} \le 1$ for killing). Hence $\E|e^{(-1+ic)D/2}|^2 = \E[e^{-D}] \le 1$, which gives uniform integrability and justifies both Fubini's theorem above and the passage to weak limits for general profiles $\mu$ (since $h \mapsto K_h(c)$ is continuous on the compact interval $[0,\infty]$).

\emph{Step 3 (Jensen's inequality and equality characterization).} For each $h \in [0,\infty]$, define the normalized kernel $g_h(c) = e^{-2\lambda K_h(c)} / J_2(\delta_h)$. Then $g_h(c) > 0$ is continuous in $c$ and satisfies $\E_C[g_h(C)] = J_2(\delta_h)/J_2(\delta_h) = 1$. Since $|M_\mu(c)|^2 = \exp\bigl(-2\lambda \int K_h(c)\,d\mu(h)\bigr)$, dividing by $\exp\bigl(\int \log J_2(\delta_h)\,d\mu(h)\bigr)$ and applying Jensen's inequality to the convex exponential function yields
\[
  \frac{J_2(\mu)}{\exp\!\bigl(\int \log J_2(\delta_h)\,d\mu(h)\bigr)}
  = \E_C\!\left[\exp\!\left(\int \log g_h(C)\,d\mu(h)\right)\right]
  \le \E_C\!\left[\int g_h(C)\,d\mu(h)\right] = 1.
\]
Taking negative logarithms proves~\eqref{eq:single_bias} at $q = 2$ (recall $L_2(\mu) = -\log J_2(\mu)$).

Because $\exp$ is strictly convex, equality holds if and only if $g_h(c)$ is constant in $h$ on $\supp(\mu)$ for Cauchy-almost every $c$, i.e., $g_h(c) = g_{h'}(c)$ for $(\mu\otimes\mu)$-almost every $(h,h')$ and almost every $c$. By continuity in $c$, taking logarithms shows that $K_h(c) - K_{h'}(c)$ must be constant on $\R$ for such pairs. However, $K_0(c) = 1+c^2$ is unbounded, $K_\infty(c) = 1/\log 2$ is constant, and for $0 < h < \infty$ the functions $K_h(c)$ are nonconstant cosines with distinct positive frequencies $h/2$; hence $K_h - K_{h'}$ is constant only when $h = h'$. Therefore two independent draws from $\mu$ coincide almost surely, which forces $\mu$ to be a point mass. The converse is immediate.
\end{proof}

%======================================================================
\section{Dispersion and Gaussian Comparison}
\label{app:dispersion}
%======================================================================

\begin{proof}[Proof of Proposition~\ref{prop:disp_const}]
Let $U, V$ be independent draws from $M$, and set $h = h(M)$. Because $M$ is compactly supported, for all sufficiently small $s > 0$ we have $s^2 U^2, s^2 V^2 \le 1$ almost surely, so $\max\{1, s^2 U^2, s^2 V^2\} = 1$ and the dispersion simplifies to $D(M^{[s]}) = s^2 \E|U^2 - V^2|$. By definition of $h(M)$, $U, V \ge h$ almost surely; moreover, since $M$ is not a point mass, $\Prob(U > h) > 0$, which implies $\Prob(\min(U^2, V^2) > h^2) = \Prob(U > h)^2 > 0$. Using $|u - v| = u + v - 2\min(u,v)$, we obtain
\[
  \E|U^2 - V^2| = 2\E[U^2] - 2\E[\min(U^2, V^2)] < 2\bigl(\E[U^2] - h^2\bigr).
\]
Dividing the assumed expansion~\eqref{eq:small_scale_gap} by $D(M^{[s]})/s^2 = \E|U^2 - V^2|$ therefore gives
\[
  \lim_{s \downarrow 0} \frac{\Delta_q(M^{[s]})}{D(M^{[s]})}
  = \frac{G_q}{24}\cdot\frac{\E[U^2] - h^2}{\E|U^2 - V^2|} > \frac{G_q}{48},
\]
proving strict inequality in~\eqref{eq:dispersion} for $M^{[s]}$ when $s > 0$ is sufficiently small.

To show that no constant larger than $G_q/48$ works uniformly over two-point profiles, consider $M = (1-u)\delta_1 + u\delta_2$ with $0 < u < 1$. Here $h(M) = 1$, $\E[U^2] - 1 = 3u$, and $\E|U^2 - V^2| = 2u(1-u)(4-1) = 6u(1-u)$, so the limiting ratio above equals $G_q / [48(1-u)]$. Letting $u \downarrow 0$ yields the sharp upper bound $G_q/48$.
\end{proof}

\begin{proof}[Proof of Proposition~\ref{prop:transfer}]
The proof has two parts: we first show that the cutoff hypothesis $H_X(b) \ge H_G(b)$ for all $b \ge 0$ implies $\int_0^\infty F(v_X(x))\,dx \ge \int_0^\infty F(v_G(x))\,dx$ for every continuous increasing concave $F$ with $F(0)=0$, and we then construct an explicit $F$ connecting $\Xi_{1/2}$ to $\Xi_q$ for $0 < q \le 1/2$.

\emph{Step 1 (From cutoffs to concave functionals).} Put $v_X(x) = \chi(\Prob(X > x))$ for $x \ge 0$, where $\chi(u) = \sqrt{u} + \sqrt{1-u} - 1$. By symmetry of $X$, $\Prob(X > x) \in [0, 1/2]$ for all $x \ge 0$. Because $\chi$ is strictly increasing on $[0, 1/2]$ with $\chi(0) = 0$ and $\chi(1/2) = \sqrt{2}-1$, the function $v_X$ is nonincreasing, takes values in $[0, \sqrt{2}-1]$, and tends to $0$ as $x \to \infty$. We claim that for every truncation level $z \in (0, \sqrt{2}-1]$,
\[
  \int_0^\infty \min\{v_X(x),\, z\}\,dx = \inf_{b\ge 0} \bigl\{bz + H_X(b)\bigr\}.
\]
Indeed, for any $b \ge 0$, bounding the integrand by $z$ on $[0,b]$ and by $v_X(x)$ on $[b,\infty)$ gives $\int_0^\infty \min\{v_X(x), z\}\,dx \le bz + \int_b^\infty v_X(x)\,dx = bz + H_X(b)$. Equality is attained by choosing $b = \inf\{x \ge 0 : v_X(x) \le z\}$, since $v_X(x) \ge z$ on $[0,b)$ and $v_X(x) \le z$ on $(b,\infty)$ (including when $v_X$ jumps across $z$ at $b$).

Because $H_X(b) \ge H_G(b)$ for every $b \ge 0$, taking infima gives
\[
  \int_0^\infty \min\{v_X(x),\, z\}\,dx \ge \int_0^\infty \min\{v_G(x),\, z\}\,dx \qquad \text{for all } z \in (0, \sqrt{2}-1].
\] Every increasing concave piecewise-linear function on $[0, \sqrt{2}-1]$ vanishing at $0$ is a finite nonnegative linear combination of the functions $v \mapsto \min\{v, z\}$; by linearity, the integral inequality holds for all such functions. Approximating an arbitrary continuous increasing concave $F$ (with $F(0)=0$) from below by piecewise-linear interpolants on nested dyadic grids and applying monotone convergence yields
\[
  \int_0^\infty F\bigl(v_X(x)\bigr)\,dx \ge \int_0^\infty F\bigl(v_G(x)\bigr)\,dx.
\]

\emph{Step 2 (Change of variable to order $q$).} Define $\chi_q(u) = u^q + (1-u)^q - 1$. By symmetry of $X$, pairing $x > 0$ with $-x < 0$ (where $F_X(-x) = \Prob(X > x)$ outside countably many atoms) gives $\Xi_q(X) = \int_0^\infty \chi_q(\Prob(X > x))\,dx$. Restrict $\chi^{-1}$ to the increasing inverse branch mapping $[0, \sqrt{2}-1]$ onto $[0, 1/2]$, and set
\[
  F(v) = \chi_q\bigl(\chi^{-1}(v)\bigr) - c_q v, \qquad c_q = 4q(1-q)2^{1/2-q}.
\]
Clearly $F(0) = 0$. To verify that $F'$ is nonnegative and nonincreasing, parametrize $u \in (0, 1/2)$ by $y = \frac{1}{2}\log((1-u)/u) \in (0,\infty)$, so that $u = e^{-y}/(2\cosh y)$ and $1-u = e^{y}/(2\cosh y)$. By the chain rule, $F'(v) = \chi_q'(u)/\chi'(u) - c_q$, where
\[
  \frac{\chi_q'(u)}{\chi'(u)}
  = \frac{q\bigl(u^{q-1} - (1-u)^{q-1}\bigr)}{\frac{1}{2}\bigl(u^{-1/2} - (1-u)^{-1/2}\bigr)}
  = 2q (2\cosh y)^{1/2 - q}\frac{\sinh((1-q)y)}{\sinh(y/2)}.
\]
The logarithmic derivative of $\sinh((1-q)y)/\sinh(y/2)$ with respect to $y$ equals
\[
  \frac{1}{y}\Bigl[(1-q)y\coth\bigl((1-q)y\bigr) - \tfrac{1}{2}y\coth(y/2)\Bigr] \ge 0,
\]
because $1 - q \ge 1/2$ and $z \mapsto z\coth z$ is increasing on $(0,\infty)$ (its derivative is $(\sinh(2z) - 2z)/(2\sinh^2 z) > 0$). Since $(2\cosh y)^{1/2-q}$ is also nondecreasing for $q \le 1/2$, the ratio $\chi_q'(u)/\chi'(u)$ is nondecreasing in $y$ and attains its infimum as $y \downarrow 0$, where it converges to $2q \cdot 2^{1/2-q} \cdot 2(1-q) = c_q$. Because $y$ decreases as $v = \chi(u)$ increases, $F'(v)$ is nonnegative and nonincreasing on $(0, \sqrt{2}-1)$. Applying Step~1 to $F$ gives $\Xi_q(X) - c_q \Xi_{1/2}(X) \ge G_q - c_q G_{1/2}$, and rearranging completes the proof (including when $\Xi_q(X) = \infty$).
\end{proof}

%======================================================================
\section{Comparison of Posterior Moments Across Orders}
\label{app:orders}
%======================================================================

\begin{proof}[Proof of Proposition~\ref{prop:three_bits}]
We first show by coordinate sorting that every maximizer is monotone increasing up to sign reflections, and then classify all balanced increasing functions on three bits.

Fix a coordinate $s \in \{-1,1\}$ and write $f(x,s) = m(x) + s h(x)$, where $x$ denotes the remaining coordinates. Replacing $h(x)$ by $|h(x)|$ sorts the pair $\{f(x,-1), f(x,+1)\}$ in increasing order of $s$ and preserves the overall mean $\E[f] = \E[m]$. Let $T = T_\rho$ act on the remaining coordinates $x$. Before sorting, the noise operator produces $(T_\rho f)(x, \pm 1) = Tm(x) \pm \rho Th(x)$; after sorting, it produces $Tm(x) \pm \rho T|h|(x)$. For each fixed $x$, both pairs have the same mean $Tm(x)$, and by the triangle inequality $|Th(x)| \le T|h|(x)$. If $h$ takes both positive and negative values, then strict positivity of the noise kernel $T_\rho$ (since $0 < \rho < 1$) makes $|Th(x)| < T|h|(x)$ hold strictly at every $x$. Because $\rho > 0$ and $\Psi$ is strictly convex, spreading the two values further apart around the same midpoint strictly increases $\frac{1}{2}\bigl(\Psi(Tm + \rho T|h|) + \Psi(Tm - \rho T|h|)\bigr)$. Hence any maximizer has $h$ of constant sign along every coordinate, so after reflecting coordinates it is monotone increasing.

On $\{1,2,3\}$, a balanced increasing indicator corresponds to an upper set of four subsets of $\{1,2,3\}$. If the family contains any singleton $\{i\}$, upward closure forces it to contain all four supersets of $\{i\}$ (a dictator in $\mathcal{D}$); otherwise it contains no singleton and must consist of the three pairs together with $\{1,2,3\}$ (the three-bit majority in $\mathcal{H}$).

To deduce Conjecture~\ref{conj:13} for $n = 3$, observe that for $2 \le q \le 10$, every $f \in \mathcal{D} \cup \mathcal{H}$ satisfies $U_q - M_q(f) = U_q - M_q(\mathcal{C}) \ge R_q(f)$ by definition of $R_q$. For the finitely many balanced indicators $f \notin \mathcal{D} \cup \mathcal{H}$ on three bits, strict optimality of $\mathcal{D} \cup \mathcal{H}$ and compactness of $[2,10] \times K$ ensure that $U_q - M_q(f)$ has a strictly positive minimum, whereas $R_q(f) \le 2$; this gives the lower bound in~\eqref{eq:bal_env}. For the upper bound (valid in every dimension), let $h \in \mathcal{C}$ attain $\dist(f,\mathcal{C})$; since $z \mapsto z^q$ has Lipschitz constant $q \le 10$ on $[0,1]$ and $T_\rho$ is an $L^1$ contraction,
\begin{align*}
  U_q - M_q(f)
  &= \bigl(U_q - M_q(\mathcal{C})\bigr) + \bigl(M_q(h) - M_q(f)\bigr) \\
  &\le U_q - M_q(\mathcal{C}) + 10\,\E|Z_h - Z_f|
   \le 10\bigl(U_q - M_q(\mathcal{C}) + \Prob(f \neq h)\bigr),
\end{align*}
giving $U_q - M_q(f) \le 10 R_q(f)$.
\end{proof}

\begin{proof}[Proof of Proposition~\ref{prop:across_orders}]
We represent $\E P_q(U) - \E P_q(V)$ as an integral against the convex-order tail difference $C(v)$ and use a secant-line argument to show that the set of orders where the integral is nonpositive is an interval containing $2$.

\emph{Step 1 (Integral representation).} Since $\E U = \E V = 1/2$, replacing $P_q$ by $\Phi_q$ from Section~\ref{sec:tsallis} (which differs from $P_q$ by an affine function and a positive scaling factor) preserves both the inequality $\E P_q(U) \le \E P_q(V)$ and its equality cases. Define
\[
  C(v) = \E[(U - v)_+] - \E[(V - v)_+], \qquad v \in [0,1].
\]
Because $V$ is supported on $\{\varepsilon, 1-\varepsilon\}$ with $\E V = 1/2$, outside $[\varepsilon, 1-\varepsilon]$ we have $\E[(V-v)_+] = (\E V - v)_+ = (\E U - v)_+$, so $C(v) \ge 0$ by Jensen's inequality. Inside $[\varepsilon, 1-\varepsilon]$, $\E[(V-v)_+] = \frac{1}{2}(1-\varepsilon-v)$ is affine in $v$, while $\E[(U-v)_+]$ is convex; hence $C$ is convex on $[\varepsilon, 1-\varepsilon]$.

Since both $U$ and $V$ have finite support strictly inside $(0,1)$, integrating $\Phi_q''(v) = q v^{q-2}$ twice by parts from a point below both supports yields
\[
  \E\Phi_q(U) - \E\Phi_q(V) = q \int_0^1 v^{q-2} C(v)\,dv,
\]
where the constant and linear boundary terms cancel because $\E U = \E V$ and $C(v) = 0$ near $v = 0$. At $q = 2$, this equals $-\delta/4 < 0$: indeed, $\delta = 0$ would force $W_j(g) = 0$ for all $j \ge 2$ (making $g = 2f-1$ linear), and expanding $g(X)^2 = 1$ would then force $\widehat{g}(\{i\})\widehat{g}(\{j\}) = 0$ for all $i \neq j$, contradicting $f \notin \mathcal{D}$. Because $C \ge 0$ outside $(\varepsilon, 1-\varepsilon)$, $C$ is convex on $[\varepsilon, 1-\varepsilon]$, and $\int_0^1 C(v)\,dv < 0$, the negative set $\{v \in [0,1] : C(v) < 0\}$ must be a single nonempty open interval $(a, b) \subseteq (\varepsilon, 1-\varepsilon)$.

\emph{Step 2 (Convexity of the admissible set of orders).} Suppose $\E\Phi_{q_1}(U) \le \E\Phi_{q_1}(V)$ and $\E\Phi_{q_2}(U) \le \E\Phi_{q_2}(V)$ for $0 < q_1 < q_2$, and take any $q \in (q_1, q_2)$. Set $x(v) = v^{q_2-q_1}$ and $\theta = (q - q_1)/(q_2 - q_1) \in (0,1)$. Let $A + B x$ be the secant line to the strictly concave function $x \mapsto x^\theta$ passing through the two points $x(a)$ and $x(b)$ (then $A, B > 0$). Strict concavity implies
\[
  x(v)^\theta > A + B x(v) \quad \text{for } v \in (a,b), \qquad
  x(v)^\theta \le A + B x(v) \quad \text{for } v \notin (a,b).
\]
Multiplying both inequalities by $C(v) v^{q_1-2}$—which is strictly negative on $(a,b)$ and nonnegative outside $(a,b)$—reverses the inequality on $(a,b)$ and preserves it outside, yielding the uniform bound
\[
  C(v) v^{q-2} \le C(v)\bigl(A v^{q_1-2} + B v^{q_2-2}\bigr) \qquad \text{for all } v \in (0,1),
\]
with strict inequality throughout $(a,b)$. Integrating over $[0,1]$ gives
\[
  \int_0^1 C(v) v^{q-2}\,dv < A\int_0^1 C(v) v^{q_1-2}\,dv + B\int_0^1 C(v) v^{q_2-2}\,dv \le 0.
\]
Thus every $q \in (q_1, q_2)$ satisfies strict inequality $\E\Phi_q(U) < \E\Phi_q(V)$. Together with continuity at $q = 2$ (where the integral is strictly negative), this proves that the admissible set of orders is an interval containing $2$ in its interior.

\emph{Step 3 (Characterization of the upper endpoint).} If $\max U \le 1 - \varepsilon$, then $C(v) = 0$ for all $v \ge 1 - \varepsilon$; since $C(a) = C(1-\varepsilon) = 0$ and $C$ is convex on $[\varepsilon, 1-\varepsilon]$, we have $C(v) \le 0$ on $[a, 1-\varepsilon]$ and $C(v) \ge 0$ on $[0,a]$. For every $q > 2$, $v^{q-2}$ is increasing, so $C(v) v^{q-2} \le a^{q-2} C(v)$ everywhere on $[0,1]$, giving $\int_0^1 C(v) v^{q-2}\,dv \le a^{q-2}\int_0^1 C(v)\,dv < 0$; hence the upper endpoint is $+\infty$. Conversely, if $\max U > 1 - \varepsilon$, then $\E[U^q] \ge \Prob(U = \max U)(\max U)^q > (1-\varepsilon)^q \ge \E[V^q]$ for all sufficiently large $q$, so the upper endpoint is finite. Continuity and the strictness proved in Step~2 imply that this finite endpoint is the unique equality order above $2$.
\end{proof}

%======================================================================
\section{Boundary Costs and Entropy Reduction}
\label{app:partitions}
%======================================================================

\subsection*{Small-Noise Boundary Inequality for Four Cells}

Fix a set $A \subset \{-1,1\}^n$ and let $\varepsilon \downarrow 0$. For an exterior vertex $x \notin A$, a single bit flip enters $A$ with probability $\varepsilon(1-\varepsilon)^{n-1} d_A(x)$, while multiple flips occur with probability $O_n(\varepsilon^2)$. Hence $(T_{1-2\varepsilon}\1_A)(x) = \varepsilon\, d_A(x) + O_n(\varepsilon^2)$, and taking square roots gives $\sqrt{(T_{1-2\varepsilon}\1_A)(x)} = \sqrt{\varepsilon\, d_A(x)} + O_n(\varepsilon)$ (which also holds when $d_A(x) = 0$, since then $(T_{1-2\varepsilon}\1_A)(x) = O_n(\varepsilon^2)$). For an interior vertex $x \in A$, $(T_{1-2\varepsilon}\1_A)(x) = 1 - O_n(\varepsilon)$, so its square root is $1 + O_n(\varepsilon)$. Averaging over $x \in \{-1,1\}^n$ and summing over all cells $A_i$ of a partition $\mathcal{A}$ (using $\sum_i |A_i| = 2^n$) yields
\[
  S_{\varepsilon,1/2}(\mathcal{A}) = 1 + 2^{-n}\sqrt{\varepsilon}\sum_{i=1}^M \mathcal{E}_n(A_i) + O_{\mathcal{A}}(\varepsilon).
\]
In Conjecture~\ref{conj:28} ($M = 4$), subtracting $1$ from both sides (noting $(\sqrt{\varepsilon} + \sqrt{1-\varepsilon})^2 = 1 + 2\sqrt{\varepsilon} + O(\varepsilon)$), dividing by $\sqrt{\varepsilon}$, and sending $\varepsilon \downarrow 0$ yields $2^{-n}\sum_{i=1}^4 \mathcal{E}_n(A_i) \ge 2$, i.e., $\sum_{i=1}^4 \mathcal{E}_n(A_i) \ge 2^{n+1}$. Four codimension-$2$ subcubes attain equality because each has $2^{n-1}$ exterior neighbors of degree one, contributing $4 \cdot 2^{n-1} = 2^{n+1}$.

\subsection*{Proof of Proposition~\ref{prop:entropy_comp}}

\begin{proof}
We rewrite $I_q(f)$ in terms of an even convex function $H_q$ of $W = T_\rho(2f-1)$, prove that $F = H_q \circ H_a^{-1}$ is concave on $[0, H_a(1)]$, and apply Jensen's inequality together with the decreasing-increments property of concave functions.

Set $W = T_\rho(2f-1)$, $m = \E W$, and define
\[
  H_q(v) = \frac{(1+v)^q + (1-v)^q - 2}{q(q-1)} \qquad (q \neq 1),
\]
extended continuously at $q = 1$ by $H_1(v) = (1+v)\log(1+v) + (1-v)\log(1-v)$. Direct substitution of $Z_f = (1+W)/2$ shows that $(2^q/q) I_q(f) = \E[H_q(W)] - H_q(m)$, which reduces to $H_q(\rho)$ for a dictator (since $m = 0$ and $|W| = \rho$).

Both $H_q$ and $H_a$ are strictly increasing on $[0,1]$ with $H_q(0) = H_a(0) = 0$ and $H_q'(0) = H_a'(0) = 0$. To prove that $F = H_q \circ H_a^{-1}$ is concave, it suffices to show that $F'(H_a(v)) = H_q'(v)/H_a'(v)$ is nonincreasing on $(0,1)$. Note that $H_q''(v) = (1+v)^{q-2} + (1-v)^{q-2}$. Put $b = 2 - a \in [1, 3/2]$ and $s = q - 2$; the hypothesis $a \le q \le 5 - a$ translates to $-b \le s \le b + 1$. Substituting $v = \tanh z$ ($z \ge 0$) gives
\[
  H_q''(\tanh z) = 2 (\cosh z)^{-s} \cosh(sz), \qquad
  H_a''(\tanh z) = 2 (\cosh z)^{b} \cosh(bz),
\]
and differentiating the logarithm of their ratio yields
\[
  \frac{d}{dz}\log\frac{H_q''(\tanh z)}{H_a''(\tanh z)} = s\tanh(sz) - b\tanh(bz) - (s+b)\tanh z.
\]
We verify that this derivative is nonpositive for all $z \ge 0$ in two cases:
\begin{itemize}
  \item If $|s| \le b$, then $s\tanh(sz) \le b\tanh(bz)$ (because $u \mapsto u\tanh(uz)$ is even and increasing on $[0,\infty)$) and $(s+b)\tanh z \ge 0$, so the right-hand side is $\le 0$.
  \item If $b \le s \le b + 1$, then $s - b \in [0, 1]$, so the hyperbolic tangent addition formula gives $\tanh(sz) \le \tanh(bz) + \tanh((s-b)z) \le \tanh(bz) + \tanh z$, and concavity of $\tanh$ on $[0,\infty)$ gives $\tanh(bz) \le b\tanh z$. Hence
  \[
    s\tanh(sz) - b\tanh(bz) - (s+b)\tanh z
    \le (s-b)\tanh(bz) - b\tanh z
    \le b(s - b - 1)\tanh z \le 0.
  \]
\end{itemize}
Thus $H_q''/H_a''$ is nonincreasing on $(0,1)$. Because $H_q'(0) = H_a'(0) = 0$, we may write
\[
  \frac{H_q'(v)}{H_a'(v)} = \frac{\int_0^v \bigl(H_q''(x)/H_a''(x)\bigr)\, H_a''(x)\,dx}{\int_0^v H_a''(x)\,dx},
\]
which is a weighted average of a nonincreasing function with positive weight $H_a''(x)$ and is therefore nonincreasing in $v$. Consequently, $F = H_q \circ H_a^{-1}$ is strictly increasing and concave on $[0, H_a(1)]$ with $F(0) = 0$.

Finally, by evenness of $H_q$ and $H_a$, the identity $H_q = F \circ H_a$ holds on all of $[-1,1]$. Set $u = \E[H_a(W)]$ and $w = H_a(m)$; convexity of $H_a$ gives $u \ge w \ge 0$. Applying Jensen's inequality to the concave function $F$, then using the subadditivity $F(u) - F(w) \le F(u - w)$ (which holds for every concave $F$ with $F(0) = 0$ and $u \ge w \ge 0$), and finally applying the hypothesis $u - w = (2^a/a)I_a(f) \le (2^a/a)I_a(d) = H_a(\rho)$ together with monotonicity of $F$, we obtain
\[
  \E[H_q(W)] - H_q(m)
  = \E\bigl[F(H_a(W))\bigr] - F(w)
  \le F(u) - F(w)
  \le F(u - w)
  \le F\bigl(H_a(\rho)\bigr) = H_q(\rho).
\]
Multiplying by $q/2^q$ gives $I_q(f) \le I_q(d)$, and strictness in the hypothesis is preserved because $F$ is strictly increasing.
\end{proof}

%======================================================================
\section*{Acknowledgment}
%======================================================================

OpenAI's ChatGPT was used to explore conjectures, develop and check arguments, prepare code and numerical tests, review references, and draft and edit the manuscript.

%======================================================================
\bibliographystyle{unsrt}
\bibliography{Thirty_Conjectures_References}

\end{document}